\pdfoutput=1
\documentclass{article}

\usepackage{arxiv}

\usepackage[utf8]{inputenc}
\usepackage[T1]{fontenc}
\usepackage{microtype}
\usepackage{graphicx}
\usepackage{authblk}

\usepackage{amsmath,amssymb,amsthm,mathtools}
\usepackage{enumitem}  
\usepackage{float} 
\usepackage[colorlinks=true,allcolors=blue]{hyperref}

\numberwithin{equation}{section}

\newtheorem{theorem}{Theorem}[section]
\newtheorem{lemma}[theorem]{Lemma}
\newtheorem{proposition}[theorem]{Proposition}
\newtheorem{corollary}[theorem]{Corollary}
\theoremstyle{definition}
\newtheorem{definition}[theorem]{Definition}
\newtheorem{remark}[theorem]{Remark}
 
\newcommand{\R}{\mathbb{R}}
\newcommand{\N}{\mathbb{N}}
\newcommand{\Dk}{D_t^{(k)}}
\newcommand{\SF}{\mathcal{SF}}
\newcommand{\cS}{\mathcal{S}}
\newcommand{\cG}{\mathcal{G}}
\newcommand{\cT}{\mathcal{T}}

\newcommand{\Cn}[1]{\|#1\|_{C}}
\newcommand{\dd}{\,\mathrm{d}}

\title{Forward Analysis and Identification of  Reaction Coefficients in Multidimensional Generalized Subdiffusion Equations}
\renewcommand{\shorttitle}{Forward Analysis and Identification of  Reaction Coefficients}
\date{}

\author[1,2]{Durdiev D.K.\thanks{\texttt{durdievdd@gmail.com}}}
\author[1,2]{Rahmonov A.A.\thanks{\texttt{araxmonov@mail.ru}}}
\author[1,2]{Turdiev H.H.\thanks{\texttt{hturdiev@mail.ru}}}
\author[3]{Durdiev D.D.\thanks{\texttt{dilshod.durdiev15@gmail.com}}}
\affil[1]{V.I.Romanovskiy Institute  of Mathematics,  Uzbekistan Academy of Sciences, Tashkent, 100174 Uzbekistan}
\affil[2]{Bukhara State University, M. Ikbol str. 11, Bukhara, 200100,  Uzbekistan}
\affil[3]{Technical University of Darmstadt, Otto-Berndt-Str. 3, Darmstadt, 64287, Germany}

\begin{document}

\maketitle

\begin{abstract}
We consider the multidimensional generalized subdiffusion equation $D_t^{(k)}u-\Delta u+q(t)u=F(x,t)$ in a bounded domain $\Omega\subset\mathbb{R}^d$ with homogeneous Dirichlet boundary conditions, where $D_t^{(k)}$ is a convolutional time derivative whose memory kernel $k$ has a Stieltjes Laplace transform (equivalently, $k=k_0\delta+k_1$ with completely monotone $k_1$ and either $k_0>0$ or $k_1(0+)=+\infty$). This class includes the classical, Caputo, multi-term, distributed-order, tempered, mobile/immobile, and Jeffreys-type models. We study the inverse problem of recovering the reaction coefficient $q(t)$ and the solution $u$ from either the pointwise observation $u(x_0,t)=h(t)$, $x_0\in\Omega$, or the integral observation $\int_\Omega \omega(x)u(x,t)\,dx=h(t)$. Both cases are treated in a unified framework via a linear functional defined by its values on the Dirichlet eigenfunctions. Using completely monotone relaxation functions and the Sonine kernel, we reduce the problem to a nonlinear integral equation and establish local existence, global uniqueness, and a conditional Lipschitz stability estimate for $q$. The existence time depends on the kernel only through the primitive of the Sonine kernel. Solvability requires $u(\cdot,t)\in D(A^\gamma)$ with $\gamma>1+d/4$ for the pointwise problem, whereas $L^2(\Omega)$ suffices for the integral problem when $\omega\in H^2(\Omega)\cap H^1_0(\Omega)$; when $\omega$ is an eigenfunction, $q(t)$ is recovered explicitly on the whole time interval.

For $d=1$ and the kernel $k=k_0\delta+a\,t^{-\alpha}/\Gamma(1-\alpha)$ we develop a numerical method based on an implicit L1 finite-difference scheme, in which $q$ is recovered by minimizing a Tikhonov-regularized least-squares functional. Its exact gradient is computed by a discrete adjoint method at the cost of one forward and one backward solve. Numerical examples for the Caputo, classical, and mobile/immobile models show accurate reconstructions of $q$ from exact data and illustrate the stabilizing role of the second-order ($H^2$) penalty for noisy data.
\end{abstract}



\section{Introduction}

Transport and heat conduction in heterogeneous media (such as fractured aquifers, porous soils, viscoelastic polymers, and crowded biological tissues) rarely follow the memoryless laws of classical Fickian diffusion. Microscopic trapping, transient immobilization, and multi-scale relaxation imprint the entire past history of the process onto its present evolution, producing anomalous subdiffusion. Rather than analyzing each physical regime in isolation, general fractional calculus unifies a wide class of these nonlocal dynamics through the convolutional time derivative
\begin{equation}\label{eq:Dk}
(\Dk f)(t)=\frac{d}{dt}\int_0^t k(t-\tau)\bigl(f(\tau)-f(0)\bigr)\dd\tau,\qquad t>0,
\end{equation}
introduced by Kochubei \cite{Kochubei2011} (see also \cite{LuchkoYamamoto2020,Bazhlekova2021}). Following \cite{Kochubei2011}, we assume that the Laplace transform $\hat k$ of the memory kernel exists for $s>0$ and satisfies
\begin{equation}\tag{K}\label{K}
\hat k\in\SF,\qquad \lim_{s\to+\infty}s\hat k(s)=+\infty,
\end{equation}
where $\SF$ is the class of Stieltjes functions (Definition~\ref{def:SF}). As established in Proposition~\ref{prop:Kchar}, condition \eqref{K} holds if and only if $k=k_0\delta+k_1$, where $k_0\ge0$, $\delta$ is the Dirac measure concentrated at $t=0$ (so that $\delta*f=f$ and $D_t^{(\delta)}f=f'$), $k_1\in L^1_{\rm loc}[0,\infty)$ is completely monotone, and either $k_0>0$ or $k_1(0+)=+\infty$. This single framework encompasses classical parabolic diffusion ($k=\delta$, $\hat k(s)=1$), the Caputo derivative of order $\alpha\in(0,1)$ ($k(t)=t^{-\alpha}/\Gamma(1-\alpha)$, $\hat k(s)=s^{\alpha-1}$), multi-term \cite{Luchko2011}, distributed-order \cite{Kochubei2008}, and tempered \cite{SabzikarMeerschaertChen2015} Caputo-type derivatives, the fractional mobile/immobile solute transport model $u_t+a\,{}^C\!D_t^\alpha u$ \cite{Schumer2003}, and the fractional Jeffreys-type heat conduction model \cite{BazhlekovaBazhlekov2020}.

In many real-world reactive-transport, thermal-control, and biophysical processes, however, specifying the memory kernel alone does not fully determine the system: the medium also experiences time-varying absorption, decay, or reaction governed by a coefficient $q(t)$ that cannot be measured directly. Consequently, $q(t)$ must be inferred indirectly from macroscopic measurements of the state $u(x,t)$. To model this setting in arbitrary spatial dimension, let $\Omega\subset\R^d$, $d\ge1$, be a bounded domain with smooth boundary $\partial\Omega$, let $T>0$, and consider the generalized subdiffusion problem
\begin{align}
&\Dk u(x,t)-\Delta u(x,t)+q(t)\,u(x,t)=F(x,t), && x\in\Omega,\ 0<t\le T,\label{eq:main}\\
&u(x,t)=0, && x\in\partial\Omega,\ 0<t\le T,\label{eq:bc}\\
&u(x,0)=\varphi(x), && x\in\Omega.\label{eq:ic}
\end{align}
The inverse problem studied in this paper consists in determining the pair $(u,q)$ simultaneously from \eqref{eq:main}-\eqref{eq:ic} together with one of two physically natural overdetermination conditions:
\begin{align}
&\text{IP1 (pointwise observation):} && u(x_0,t)=h(t), \quad 0\le t\le T,\label{eq:obs-point}\\
&\text{IP2 (integral observation):} && \int_\Omega\omega(x)u(x,t)\dd x=h(t),\quad 0\le t\le T,\label{eq:obs-int}
\end{align}
where $x_0\in\Omega$ is a fixed interior sensor location, $\omega(x)$ is a known spatial weight representing a distributed or averaging detector, and $h(t)$ is the measured time history.

Unlike linear inverse source problems, where the unknown enters additively and the parameter-to-data map is linear, recovering the reaction coefficient $q(t)$ is an inherently \emph{nonlinear} inverse problem, because the unknown $q(t)$ multiplies the unknown state $u(x,t)$ and couples the recovery to a nonlinear Volterra integral equation \eqref{eq:volterra}. Furthermore, treating \eqref{eq:main}-\eqref{eq:obs-int} at the generality of class \eqref{K} introduces three compounding difficulties. First, once one moves beyond the single-term Caputo kernel, explicit Mittag-Leffler calculus is lost: for general Stieltjes kernels especially multi-term, distributed-order, tempered, or singular-part kernels $k_0\delta+k_1$ even the associated Sonine kernel $l$ may have no closed-form expression. Second, pointwise and integral measurements sit on opposite sides of a sharp functional-analytic divide: in arbitrary dimension $d\ge1$, point evaluation $u\mapsto u(x_0)$ is unbounded on $L^2(\Omega)$ and demands high spatial regularity, whereas an integral sensor permits a flexible regularity trade-off between $\omega$ and $u$. Third, because $q(t)$ depends on the observed trace through the nonlocal derivative $\Dk h(t)$, the inverse problem is severely ill-posed in $C[0,T]$, so even modest measurement noise can cause large oscillations unless properly regularized.

Over the past several decades, extensive research has been devoted to the identification of time-dependent reaction coefficients in parabolic and fractional diffusion models. For the classical heat equation ($k=\delta$), the determination of $q(t)$ from \eqref{eq:obs-point} or \eqref{eq:obs-int} is well established \cite{CannonLinWang1991,Ivanchov2003,Prilepko2000}. Motivated by anomalous diffusion, these investigations were subsequently extended to the single-term Caputo subdiffusion equation; see \cite{SakamotoYamamoto2011,JinRundell2015} for foundational theory and surveys, and the monographs \cite{DD25,Zh24} for systematic treatments. In particular, Fujishiro and Kian \cite{FujishiroKian2016} proved stability for recovering a time-dependent factor of a zeroth-order coefficient from single-point interior data; Durdiev and Durdiev \cite{DurdievDurdiev2023} reduced the problem to a Volterra integral equation; Jin, Shin, and Zhou \cite{JinShinZhou2023} established conditional Lipschitz stability and a numerical scheme for a semilinear subdiffusion equation with integral measurements; and Durdiev, Turdiev, and Rahmonov \cite{DTR2026} studied an abstract superdiffusion equation $\partial_t^\alpha u+A^\beta u+q(t)u=f$ ($1<\alpha<2$) with a bounded linear observation functional $\Phi[u(t)]=\mu(t)$. Closest to IP1 in the Caputo setting is the work of Cen, Shin, and Zhou \cite{CenShinZhou2024}, who recovered a time-dependent potential $\rho(t)$ in $\partial_t^\alpha u-\Delta u+\rho(t)u=f$ with homogeneous Neumann conditions in a convex polyhedral domain $\Omega\subset\R^d$ ($d\le3$) from a single point $x_0\in\overline\Omega$. Under a priori bounds $0\le\rho\le\bar c_\rho$ and positivity/regularity assumptions on the data, they derived the conditional Lipschitz estimate $\|\rho_1-\rho_2\|_{L^p(0,T)}\le c\,\|\partial_t^\alpha(u_1-u_2)(x_0,\cdot)\|_{L^p(0,T)}$, quantifying the loss of $\alpha$ derivatives, and developed a fully discrete scheme with a rigorous error analysis.

For generalized subdiffusion equations with Sonine-type kernels, however, existing inverse-problem studies have focused overwhelmingly on \emph{linear} source identification or \emph{space-dependent} parameters from final-time data. For example, Bazhlekova \cite{Bazhlekova2021} investigated the linear inverse problem of recovering a space-dependent source term from final-time observations for a one-dimensional generalized subdiffusion equation with nonclassical boundary conditions; related linear source and space-dependent coefficient problems have been studied in \cite{Bazhlekova2018,KinashJanno2019a,KinashJanno2019b,BazhlekovBazhlekova2021,JannoKasemetsKinash2022,Janno2020}. By contrast, the nonlinear inverse problem of identifying a \emph{time-dependent} reaction coefficient for generalized memory kernels has received far less attention. The work closest to ours is that of Ma and Sun \cite{MaSun2023}, who recovered a time-dependent potential $c(t)$ in a semilinear multidimensional equation with the generalized Caputo derivative $k*\partial_t u$ from the unweighted integral observation $\int_\Omega u\dd x=m(t)$ for single-term, multi-term, and distributed-order kernels via Rothe's method and Tikhonov regularization. More recently, Altybay \cite{Altybay2025} analyzed a fully implicit graded-mesh scheme for recovering $q(t)$ in a one-dimensional Caputo equation from a weighted integral constraint, while Feng, Yao, and Zhang \cite{FengYaoZhang2024} addressed a time-dependent potential in a generalized \emph{superdiffusion} equation from nonlocal integral data.

Nevertheless, a clear gap remains in the literature. First, no unified analytical theory currently handles \emph{both} unbounded pointwise observations (IP1) and general weighted integral observations (IP2) in arbitrary dimension $d\ge1$ for an \emph{arbitrary} kernel of class \eqref{K} including tempered kernels and operators with a singular component $k_0\delta$ such as the mobile/immobile and Jeffreys-type models. Second, existing pointwise analyses in the Caputo case \cite{CenShinZhou2024} rely on a priori bounds and sign conditions on the unknown coefficient, leaving open global uniqueness on the entire interval $[0,T]$ without smallness or sign assumptions, as well as explicit kernel-dependent existence times. Third, from a computational standpoint, a single noise-resilient numerical framework capable of seamlessly treating both pointwise and integral sensors across classical, pure Caputo, and composite mobile/immobile kernels, without directly applying $\Dk$ to noisy data, has not been developed.

Therefore, the objective of the present paper is to bridge this gap by establishing both a unified well-posedness theory in arbitrary dimension and a practical discrete-adjoint reconstruction algorithm. Specifically, our main contributions and methodological ideas are as follows:
\begin{enumerate}[label=(\roman*)]
\item \emph{A unified functional-analytic treatment of IP1 and IP2.} Both observations \eqref{eq:obs-point} and \eqref{eq:obs-int} are encoded as a single linear functional $\Psi v=\sum_{n=1}^\infty\psi_n v_n$ defined by its values on the Dirichlet eigenfunctions $\{X_n\}$, requiring only the summability condition $\sum_{n=1}^\infty\lambda_n^{2-2\gamma}\psi_n^2<\infty$ (condition \eqref{eq:cPsi}). This single condition covers unbounded pointwise observations in arbitrary dimension ($\gamma>1+d/4$, Theorem~\ref{thm:point}) as well as the entire regularity spectrum of integral observations: $\gamma=0$ ($u\in C([0,T];L^2(\Omega))$) for $\omega\in H^2(\Omega)\cap H_0^1(\Omega)$, $\gamma=\frac12$ for $\omega\in H_0^1(\Omega)$ (Theorem~\ref{thm:int}), and $\gamma=1$ for general $\omega\in L^2(\Omega)$, which includes the total-heat observation $\omega\equiv1$ of \cite{MaSun2023} (Proposition~\ref{prop:weightL2}). Moreover, whenever $\omega=X_m$ is a Dirichlet eigenfunction, the nonlinear coupling disappears and $q(t)$ is given by an explicit formula on the entire interval $[0,T]$ (Corollary~\ref{cor:explicit}).

\item \emph{Minimal kernel hypotheses and explicit existence times.} The entire analysis in Sections~\ref{sec:direct3}--\ref{sec:integral6} relies exclusively on two universal properties of class \eqref{K}: the complete monotonicity (hence nonnegativity) of the relaxation functions $S(t;\lambda)$ and $G(t;\lambda)$ defined by \eqref{relfunc2.5}, and the uniform bound $0\le G(t;\lambda)\le l(t)$ in terms of the associated Sonine kernel $l$ satisfying $k*l\equiv1$ (see \eqref{eq:sonine} and Lemma~\ref{lem:SG}). Reducing (IP) to the equivalent nonlinear Volterra equation \eqref{eq:volterra} yields local existence on $[0,T^*]$ via contraction mapping (Theorem~\ref{thm:main}(i)), where $T^*$ depends on $k$ solely through the primitive $L(t)=(1*l)(t)$ and admits explicit closed-form lower bounds via the universal estimate $L(t)\le e\,t/\hat k(1/t)$ (Lemma~\ref{lem:Lbound}, Table~\ref{tab:kernels}).

\item \emph{Global uniqueness without smallness or sign conditions, and conditional Lipschitz stability.} By means of a Sonine-kernel Gronwall inequality (Lemma~\ref{lem:gronwall}), we prove uniqueness on the \emph{entire} interval $[0,T]$ without smallness, a priori bounds, or sign restrictions on $q$, together with a conditional Lipschitz stability estimate for $(u,q)$ in $Y_\gamma(T')\times C[0,T']$ (Theorem~\ref{thm:main}(ii)--(iii)). The stability bound explicitly reveals the unavoidable loss of regularity through $\|\Dk(h-\tilde h)\|_{C[0,T']}$ (Remark~\ref{rem:loss}). Compared with \cite{CenShinZhou2024}, we treat Dirichlet boundary conditions in arbitrary dimension for the full kernel class \eqref{K} without sign or bound constraints on $q$; on the other hand, our numerical section focuses on unified regularized reconstruction rather than a full discrete convergence error analysis.

\item \emph{A unified discrete-adjoint solver for noisy measurements.} Because the analytical inversion formulas \eqref{eq:q-point} and \eqref{eq:q-int} act on $h$ via $\Dk h$ and thus amplify noise, we reformulate the one-dimensional inverse problem for the composite kernel $k=k_0\delta+a\,t^{-\alpha}/\Gamma(1-\alpha)$ covering pure Caputo, classical, and mobile/immobile models as a Tikhonov-regularized least-squares minimization problem (Section~\ref{sec:numerics8}). Using an implicit L1 finite-difference discretization, both IP1 and IP2 take the identical discrete form $\mathbf{c}^T\mathbf{u}^n\approx h(t_n)$. We derive the exact gradient of the discrete objective via a Lagrange-multiplier (adjoint) method at the cost of one forward and one backward solve, parametrize $q$ on a coarse time grid, and demonstrate accurate reconstructions on exact data.
\end{enumerate}

Finally, the remainder of the paper is organized as follows. Section~\ref{sec:prelim2} introduces the convolution notation, recalls Stieltjes functions, and establishes the core properties of the memory kernel, relaxation functions, Sonine-kernel Gronwall inequality, and Dirichlet Laplacian solution operators. Section~\ref{sec:direct3} proves well-posedness of the direct problem in the scale $D(A^\gamma)$. Section~\ref{ssec:IP4} presents the unified inverse problem formulation, its reduction to a nonlinear Volterra equation, and the main theorem (Theorem~\ref{thm:main}). Sections~\ref{sec:numerics5} and~\ref{sec:integral6} specialize the theory to the pointwise observation (IP1) and the weighted integral observation (IP2), respectively. Section~\ref{sec:examples7} characterizes class \eqref{K} in terms of $k$, derives bounds for $l$ and $L$, and provides explicit existence times for the main models. Section~\ref{sec:numerics8} develops the finite-difference and discrete-adjoint algorithm and presents numerical experiments comparing the Caputo, classical, and mobile/immobile operators as well as both observation types. Concluding remarks are given in Section~\ref{sec:concl10}.

\section{Preliminaries}\label{sec:prelim2}
    
\subsection{Convolutions}\label{ssec:conv}
Throughout the paper, $*$ denotes the Laplace convolution on the half-line: for $f,g\in L^1_{\rm loc}[0,\infty)$ we put
\[
(f*g)(t)=\int_0^t f(t-\tau)\,g(\tau)\,d\tau,\qquad t\ge 0;
\]
in particular, $(1*f)(t)=\int_0^t f(\tau)\,d\tau$. If $m\in L^1(0,T)$ and $g\in C[0,T]$, then $(m*g)(t)\in C[0,T]$, $(m*g)(0)=0$, and we have
\begin{equation}\label{eq:young}
|(m*g)(t)|\le \bigl(|m|*|g|\bigr)(t)\le \|m\|_{L^1(0,t)}\max_{[0,t]}|g|,\qquad 0\le t\le T.
\end{equation}
For a kernel of the form $k=k_0\delta+k_1$, where $k_0\ge0$, $\delta$ is the Dirac function  at $0$ and $k_1\in L^1_{\rm loc}[0,\infty)$, we set $k*f=k_0f+k_1*f$. The same symbol $*$ is used for convolutions of operator-valued functions with vector-valued functions (Subsection~\ref{ssec:laplacian}). We write $\Cn{\cdot}=\|\cdot\|_{C[0,T]}$,  and $\hat f(s)=\int_0^\infty e^{-st}f(t)\dd t$ for the Laplace transform; then $\widehat{f*g}=\hat f\hat g$.

\subsection{Stieltjes functions and the memory kernel}

\begin{definition}[\cite{SchillingSongVondracek2010}]\label{def:SF}
(a) A function $f\colon(0,\infty)\to\R$ is called \emph{completely monotone,} if $f\in C^\infty(0,\infty)$ and $(-1)^jf^{(j)}(t)\ge0$ for all $t>0$ and $j=0,1,2,\dots$ In particular, a completely monotone function is nonnegative and nonincreasing.

(b) A function $f\colon(0,\infty)\to[0,\infty)$ is called a \emph{Stieltjes function,} if it admits the representation
\begin{equation}\label{eq:SF}
f(s)=\frac{a}{s}+b+\int_0^{\infty}\frac{\sigma(\dd\tau)}{s+\tau},\qquad s>0,
\end{equation}
where $a,b\ge0$ and $\sigma$ is a Borel measure on $(0,\infty)$ such that $\int_0^{\infty}(1+\tau)^{-1}\sigma(\dd\tau)<\infty$. The class of Stieltjes functions is denoted by $\SF$.
\end{definition}

Since $a/s$ and $(s+\tau)^{-1}$ are the Laplace transforms of $a$ and $e^{-\tau t}$, every $f\in\SF$ is the Laplace transform of the measure $b\delta+m$, where
\begin{equation}\label{eq:SFdensity}
m(t)=a+\int_0^{\infty}e^{-\tau t}\sigma(\dd\tau),\qquad t>0,
\end{equation}
is completely monotone and locally integrable: $\int_0^1m\dd t=a+\int_0^{\infty}\tau^{-1}(1-e^{-\tau})\sigma(\dd\tau)<\infty$. Moreover, $b=\lim_{s\to\infty}f(s)$.

\begin{proposition}[{\cite[Sect.~2]{Bazhlekova2021}, \cite{SchillingSongVondracek2010,Pruss1993,GripenbergLondenStaffans1990}}]\label{prop:kernel}
Assume \eqref{K}. Then
\begin{enumerate}[label=(\alph*)]
\item $k=k_0\delta+k_1$, where $k_0=\lim_{s\to\infty}\hat k(s)\ge0$ and $k_1\in L^1_{\rm loc}[0,\infty)$ is completely monotone;
\item there exists a \emph{Sonine kernel} $l\in L^1_{\rm loc}[0,\infty)$, which is completely monotone (in particular, nonnegative and nonincreasing) and satisfies
\begin{equation}\label{eq:sonine}
(k*l)(t)=1,\quad t>0,\qquad\text{equivalently}\qquad \hat k(s)\,\hat l(s)=\frac1s.
\end{equation}
\end{enumerate}
\end{proposition}

\begin{proof}
(a) According to condition (K), $\hat{k} \in\SF$.  Therefore, according to the definition (\ref{eq:SF}) of a Stieltjes function, $\hat{k}$ can be written in the following form  $\hat{k}(s) = \frac{a}{s} + b + \int_{0}^{\infty} \frac{\sigma(d\tau)}{s+\tau}, \,\, s > 0,$
where $a, b \geq 0$ and $\sigma$ is the corresponding Borel measure.
We write the three terms on the right side of the equality above by replacing them with a Laplace transformation $\hat{k}(s) = a\hat{1}(s) + b\hat{\delta}(s) + \hat{R}(s)$,
where $R(t)=\int_{0}^{\infty} e^{-\tau t}\sigma(\,\mathrm{d}\tau).$ 
Hence, $\hat{k}$ is the Laplace transform of the following measure $k = b\,\delta + m$, where the function $m (t)$ is defined by (\ref{eq:SFdensity}) and $m(t)$ is completely monotone and locally integrable.

 Setting $k_0 := b$ and $k_1 := m$, we obtain
$k = k_0\delta + k_1,$ $k_0 \ge 0,$ $k_1 \in L^1_{\mathrm{loc}}([0,\infty))$ is completely monotone.
From this, condition (a) is proven.

(b)  Since $\hat{k} \in \SF$ with $\hat{k} \not\equiv 0$, it follows from the reciprocal relation between the classes of Stieltjes functions and complete Bernstein functions \cite[Chapters 6--7]{SchillingSongVondracek2010} that $1/\hat{k}$ is a complete Bernstein function (i.e., $1/\hat{k} \in \mathcal{CBF}$). Moreover, for every complete Bernstein function $g$, we have $g(s)/s \in \SF$ \cite[Chapters 6--7]{SchillingSongVondracek2010}.  We use the integral representation of a complete Bernstein function $g(s) = a + bs + \int_{0}^{\infty} \frac{s}{s + \tau}\,\sigma(d\tau).$  Dividing it by $s$, we obtain:
$\frac{g(s)}{s} = \frac{a}{s} + b + \int_{0}^{\infty} \frac{\sigma(d\tau)}{s + \tau}.$ That is, $\frac{g(s)}{s}$ is a Stieltjes function with the same measure $\sigma$.  Hence, $g(s)/s \in \mathcal{SF}$. In our case $g = 1/\hat{k}$, and therefore $\frac{1}{s\hat{k}(s)} \in \mathcal{SF}$  and by \eqref{eq:SFdensity}  every Stieltjes function is the Laplace transform of a measure $b'\delta + l$, where $l(t) = a' + \int_{0}^{\infty} e^{-\tau t}\sigma(d\tau), \, t > 0$ is completely monotone and $l \in L_{\mathrm{loc}}^{1}([0,\infty))$, and $b' = \lim_{s \to +\infty} \frac{1}{s\hat{k}(s)}.$
Therefore, 
$$
\frac{1}{s\hat{k}(s)} = \mathcal{L}\{b'\delta + l\}(s) = b' + \hat{l}(s), \qquad s > 0,
$$
where $l$ is completely monotone, in particular non-negative and non-increasing.
The second part of condition \eqref{K}: $b'=\lim_{s\to\infty}1/(s\hat k(s))=0$, so \eqref{eq:sonine} holds.
\end{proof}

\begin{remark}\label{remarkth2.3}
Conversely, every kernel $k=k_0\delta+k_1$ with a completely monotone $k_1$ and $k_0>0$ or $k_1(0+)=+\infty$ satisfies \eqref{K} (Proposition~\ref{prop:Kchar}).
\end{remark}

We set
\[
L(t)=(1*l)(t)=\int_0^tl(s)\dd s,\qquad t\ge0;
\]
$L$ is continuous, nondecreasing and $L(0)=0$.

\begin{remark}\label{rem2.3}
Let $f\in C[0,T]$ be such that $k*(f-f(0))\in C^1[0,T]$. Then
$D_t^{(k)}f\in C[0,T],$ where $D_t^{(k)}$ is defined by \eqref{eq:Dk}, i.e.
\[
D_t^{(k)}f=\frac{d}{dt}\bigl(k*(f-f(0))\bigr).
\] 
\end{remark}

Recall that $k=k_0\delta+k_1$ with $k_0\ge0$ and a completely monotone
$k_1\in L^1_{\rm loc}[0,\infty)$ (Proposition~\ref{prop:kernel}(a)).
If $f\in C^1[0,T]$, then
$k*(f-f(0))=k_0\bigl(f-f(0)\bigr)+k_1*\bigl(f-f(0)\bigr)\in C^1[0,T]$
and $D_t^{(k)}f=k_0f'+k_1*f'$. For $k=\delta$ (i.e.\ $k_0=1$, $k_1=0$,
$\hat k=1$) we get $D_t^{(k)}f=f'$, and for
$k(t)=t^{-\alpha}/\Gamma(1-\alpha)$ (i.e.\ $k_0=0$, $\hat k(s)=s^{\alpha-1}$)
we get the Caputo derivative ${}^C\!D_t^\alpha f$.

\subsection{Relaxation functions}

For $\lambda\ge0$ let $S(t;\lambda)$ and $G(t;\lambda)$ be the functions
whose Laplace transforms are
\begin{equation}\label{relfunc2.5}
\hat S(s;\lambda)=\frac{\hat k(s)}{s\hat k(s)+\lambda},\qquad
\hat G(s;\lambda)=\frac{1}{s\hat k(s)+\lambda},\qquad s>0.
\end{equation}
Their existence is guaranteed by Proposition~\ref{prop:SG} below.

\begin{remark}\label{rem2.x}
For the classical derivative ($k=\delta$, $\hat k=1$) we have
$S(t;\lambda)=G(t;\lambda)=e^{-\lambda t}$, and for the Caputo
derivative of order $\alpha\in(0,1)$ ($\hat k(s)=s^{\alpha-1}$)
\[
S(t;\lambda)=E_\alpha(-\lambda t^\alpha),\qquad
G(t;\lambda)=t^{\alpha-1}E_{\alpha,\alpha}(-\lambda t^\alpha),
\]
where $E_{\alpha,\beta}(z)=\sum_{j\ge0}z^j/\Gamma(\alpha j+\beta)$ is the
Mittag-Leffler function and $E_\alpha=E_{\alpha,1}$. In general,
$y(t)=S(t;\lambda)$ solves the relaxation equation
$D_t^{(k)}y+\lambda y=0$, $y(0)=1$, and $G(\cdot;\lambda)$ is the
corresponding resolvent kernel.
\end{remark}

\begin{proposition}[{\cite[Proposition 1]{Bazhlekova2021}, \cite{Bazhlekova2018,BazhlekovBazhlekova2021}}]\label{prop:SG}
Assume \eqref{K} and $\lambda\ge0$. Then $S(\cdot;\lambda)$ and $G(\cdot;\lambda)$ are locally integrable and completely monotone on $(0,\infty)$; in particular they are nonnegative. Moreover, $S(t;0)\equiv1$ and $G(t;0)=l(t)$.
\end{proposition}

\begin{lemma}\label{lem:SG}
Assume \eqref{K} and $\lambda\ge0$. Then for $t>0$, we have
\begin{enumerate}[label=(\alph*)]
\item $G(\cdot;\lambda)=l-\lambda\, l*G(\cdot;\lambda)$ and $0\le G(t;\lambda)\le l(t)$;
\item $S(t;\lambda)=1-\lambda\,(1*G(\cdot;\lambda))(t)$; hence $S(\cdot;\lambda)$ extends to a continuous function on $[0,\infty)$ with $S(0;\lambda)=1$ and $0\le S(t;\lambda)\le1$.
\end{enumerate}
\end{lemma}

\begin{proof}
(a) In the proof of the part (a) of Lemma \ref{lem:SG}, we first formulate the expression $\hat{l} - \lambda\,\hat{l}\,\hat{G}$. By (\ref{eq:sonine}) and the definition of $\hat{G}$, we get:
$$
\hat{l} - \lambda\,\hat{l}\,\hat{G} = \frac{1}{s\hat{k}}\left(1 - \frac{\lambda}{s\hat{k} + \lambda}\right).
$$
Carrying out a series of simplifications, we arrive at $\hat{l} - \lambda\,\hat{l}\,\hat{G} =  \frac{1}{s\hat{k} + \lambda}=\hat{G}.$  
Thus, we obtain the identity $\hat{l} - \lambda\,\hat{l}\,\hat{G} = \hat{G}$ with respect to the Laplace transformation.  
By the uniqueness of the Laplace transform, $G=l-\lambda\,l*G$ a.e.\ on
$(0,\infty)$, and in fact everywhere, since both sides are continuous on
$(0,\infty)$. Since $\lambda\ge0$ and $l,G\ge0$, we have $l*G\ge0$,
and therefore $G\le l$.

(b) The Laplace transform of $1-\lambda(1*G)$ equals $\frac1s-\frac{\lambda}{s(s\hat k+\lambda)}=\frac{\hat k}{s\hat k+\lambda}=\hat S$. By the uniqueness property of the Laplace transform, if the Laplace transforms of two locally integrable functions coincide at $s > 0$, then these functions are equal almost everywhere. Therefore, $S(t;\lambda) = 1 - \lambda(1 * G(\cdot;\lambda))(t) \quad \text{a.e. in } (0,\infty).$

From part (a) of the Lemma and Proposition \ref{prop:SG}, it is known that $G(\cdot;\lambda) \in L_{\mathrm{loc}}^{1}([0,\infty))$. The integral of such a function, $(1 * G)(t;\lambda) = \int_{0}^{t} G(\tau;\lambda)\,d\tau$, is an absolutely continuous function. Consequently, it is continuous on $[0,\infty)$.  Since both sides are continuous on $(0,\infty)$, equality $S(t;\lambda) = 1 - \lambda(1 * G(\cdot;\lambda))(t)$ holds for all $t > 0$. According to the equality $S(t;\lambda) = 1 - \lambda(1 * G(\cdot;\lambda))(t)$, the value of the function $S(t;\lambda)$ at the initial point is $S(0;\lambda)=1$.
Therefore, the function $S(t;\lambda)$ can be continuously extended to $t = 0$. Thus the identity holds a.e., and the right-hand side is continuous on $[0,\infty)$ and equals $1$ at $t=0$. Finally, $S\ge0$ by Proposition~\ref{prop:SG} and $S\le1$ because $G\ge0$.
\end{proof}

\subsection{A Gronwall inequality with the Sonine kernel}
For $\sigma\ge0,$ we set
\begin{equation}\label{eq:Lsigma}
L_\sigma(T)=\int_0^Te^{-\sigma s}l(s)\dd s.
\end{equation}
By the dominated convergence theorem, $L_\sigma(T)\downarrow0$ as $\sigma\to\infty$.
\begin{lemma}\label{lem:gronwall}
Let $\eta\ge0$ be bounded and measurable on $[0,T]$, $a,b\ge0$, and
$\eta(t)\le a+b\,(l*\eta)(t)$ for $t\in[0,T]$. If $\sigma\ge0$ is such
that $bL_\sigma(T)\le\frac12$, then $\eta(t)\le2ae^{\sigma t}$ on $[0,T]$.
In particular, the case $a=0$ implies $\eta\equiv0$. The same holds if $l$ is
replaced by any nonnegative $m\in L^1(0,T)$ and $L_\sigma(T)$ by
$\int_0^Te^{-\sigma s}m(s)\dd s$.
\end{lemma}

\begin{proof}  We begin the proof of  Lemma \ref{lem:gronwall} by introducing the function $e^{-\sigma t} \eta(t)$. Since $\eta$ is bounded on $[0, T]$, the function $e^{-\sigma t} \eta(t)$ is also bounded on this interval. Consequently, we can denote its supremum by $N = \sup_{t \in [0, T]} e^{-\sigma t} \eta(t).$

Multiplying both sides of the inequality $\eta(t)\le a+b\,(l*\eta)(t)$ by $e^{-\sigma t}$, we obtain the following inequality
$$
e^{-\sigma t}\eta(t) \le ae^{-\sigma t} + be^{-\sigma t}(l * \eta)(t).
$$
$e^{-\sigma t} = e^{-\sigma (t - \tau) }e^{-\sigma\tau}$ and by the definition of convolution, we obtain
\begin{equation}\label{sumnr1}
e^{-\sigma t}\eta(t) \le ae^{-\sigma t} + b \int_0^t e^{-\sigma(t - \tau)}l(t - \tau)e^{-\sigma\tau}\eta(\tau)\,d\tau.    
\end{equation}  
Based on the notation $N=\sup_{[0,T]}e^{-\sigma t}\eta(t)$ and the inequality $bL_\sigma (T) \le\frac12$ in Lemma \ref{lem:gronwall}, from inequality (\ref{sumnr1}) we have
$$
e^{-\sigma t}\eta(t)\le a+b\int_0^te^{-\sigma(t-\tau)}l(t-\tau)\,
e^{-\sigma\tau}\eta(\tau)\dd\tau\le a+bL_\sigma(T)N\le a+\tfrac12N,
$$
Taking the supremum with respect to $t$ on both sides, since the supremum of $e^{-\sigma t}\eta (t) $ is $N$, we obtain the inequality $N \leq 2a$. By the definition of $N$,  for all $t \in [0, T]$ we obtain $e^{-\sigma t}\eta(t) \leq 2a.$ Multiplying both sides by $e^{\sigma t}$, we obtain $\eta (t) \le 2a e^{\sigma t}, \,\, t \in [0, T]$ in Lemma \ref{lem:gronwall}.



The case of an arbitrary nonnegative kernel $m\in L^1(0,T)$ is treated in exactly the same way, with $l$ replaced by $m$ and $L_\sigma(T)$ replaced by $\int_0^T e^{-\sigma s}m(s)\,ds$.  
\end{proof}

\subsection{The scalar relaxation equation}

\begin{lemma}\label{lem:scalar}
Let \eqref{K}, $\lambda\ge0$, $a\in\R$ and $r\in C[0,T]$. The function
\begin{equation}\label{eq:scalar-sol}
y(t)=S(t;\lambda)\,a+\bigl(G(\cdot;\lambda)*r\bigr)(t)
\end{equation}
belongs to $C[0,T]$, satisfies $y(0)=a$, $k*(y-a)\in C^1[0,T]$ and
\begin{equation}\label{eq:scalar}
\Dk y(t)+\lambda y(t)=r(t),\qquad 0\le t\le T.
\end{equation}
Equivalently, $y$ satisfies the integrated identity
\begin{equation}\label{eq:scalar-int}
k*(y-a)+\lambda\,(1*y)=1*r\qquad\text{on }[0,T].
\end{equation}
Conversely, \eqref{eq:scalar-sol} is the only function $y\in C[0,T]$ with $y(0)=a$ satisfying \eqref{eq:scalar-int}, and hence the only function $y\in C[0,T]$ with $y(0)=a$, $k*(y-a)\in C^1[0,T]$ satisfying \eqref{eq:scalar}.
\end{lemma}

\begin{proof} We begin the proof of the lemma by proving that $y\in C[0,T]$ and $y(0)= a.$  We see that the function given by formula (\ref{eq:scalar-sol}) is the sum of two terms. To prove its continuity and initial value, we analyze each term separately.

According to Lemma~\ref{lem:SG} and Proposition~\ref{prop:SG} for relaxation functions we have regularity $S (\cdot;\lambda) \in C[0,\infty),\,\, S (0;\lambda) =1$. The first term of \eqref{eq:scalar-sol} $S (t;\lambda) a$ is continuous at $[0,T]$ and takes the value $a$ at $t=0$.

By Lemma~\ref{lem:SG} and Proposition~\ref{prop:SG}, $G(\cdot; \lambda) \in L^1_{\mathrm{loc}}[0, \infty)$, and in particular, it satisfies $0 \le G(\cdot; \lambda) \le l(\cdot) \in L^1(0, T)$ on $[0, T]$. For the second term of \eqref{eq:scalar-sol}, when $G (\cdot;\lambda) \in L^1 (0,T) $ and $r\in C[0,T]$, using the estimate of the convolution \eqref{eq:young} we obtain that $G (\cdot;\lambda) *r\in C[0,T]$ and  from this we obtain that the convolution is zero at $t=0$.  
Consequently, the function $y(t)$, defined by formula \eqref{eq:scalar-sol}, is continuous on interval $[0, T]$ and satisfies the initial condition $y(0)= a.$

Next, we proceed to the proof of \eqref{eq:scalar-int}. We now verify the existence of Laplace transforms for all the functions under consideration. For this purpose, we extend $r(t)$ to $t > T$ by the constant value $r(T)$. According to Proposition~\ref{prop:kernel}(b), the Sonine kernel $l$ and the function $k_1$ are nonincreasing. Therefore, their integrals $L(t) = (1 * l)(t) = \int_0^t l(s)\,ds$ and $(1 * k)(t)$ exhibit at most linear growth. This ensures that the Laplace transforms of all functions involved exist for $s > 0$ (as their growth is slower than exponential). Using the Laplace transformation in equation \eqref{eq:scalar-sol} and by \eqref{relfunc2.5}, we obtain $\hat y=(\hat k a+\hat r)/(s\hat k+\lambda)$, and therefore
$$
\hat{k}(s)\bigl(\hat{y}(s)-\frac{a}{s}\bigr)+\frac{\lambda}{s}\,\hat{y}(s) =\frac{\hat{r}(s)}{s}.
$$ 

Both sides of the above equation are continuous, so
\eqref{eq:scalar-int} holds by Lerch's theorem \cite{LthM1903}. Since
$k*(y-a)=1*(r-\lambda y)$ is the primitive of a continuous function,
$k*(y-a)\in C^1[0,T]$, and differentiation gives \eqref{eq:scalar}.
Conversely, integrating \eqref{eq:scalar} gives \eqref{eq:scalar-int},
because $\bigl(k*(y-a)\bigr)(0)=k_0\bigl(y(0)-a\bigr)=0$ by \eqref{eq:young}.

For uniqueness, suppose that $y_1, y_2 \in C[0, T]$ satisfy the initial condition $y_1(0) = y_2(0) = a$ along with $k * (y_i - a) \in C^1[0, T]$ ($i = 1, 2$), and that both functions satisfy the following differential equation:
$$
D_t^{(k)} y_i(t) + \lambda y_i(t) = r(t), \quad 0 \leq t \leq T.
$$
Set $z = y_1 - y_2 \in C[0, T]$. Then $z(0) = 0$ and $k * z = k * (y_1 - a) - k * (y_2 - a) \in C^1[0, T]$ with $(k * z)(0) = 0$. Subtracting the equations for $y_1$ and $y_2$ gives $D_t^{(k)} z(t) + \lambda z(t) = 0$, that is, $\frac{d}{dt}(k * z)(t) + \lambda z(t) = 0$ on $[0, T]$. 

Both terms in this equation $D_t^{(k)} z(t) + \lambda z(t) = 0$ are continuous on $[0,T]$. Integrating both sides from $0$ to $t$ yields 
\[
(k*z)(t)-(k*z)(0)+\lambda\int_0^tz(\tau)\,\dd\tau=0 .
\]
By $(k*z)(0)=0$, we have $k*z+\lambda\,(1*z)=0\,\,\text{on }\,\,[0,T].$ The convolution of locally integrable functions (and of the measure $k_0\delta$) is commutative and associative; since $l,k_1\in L^1(0,T)$ and $z$ is bounded, the change of the order of integration is justified by Fubini's theorem. Using \eqref{eq:sonine}, i.e. $k*l=1$, we obtain for the first term $l*(k*z)=(l*k)*z=(k*l)*z=1*z.$
For the second term, $l*\bigl(\lambda(1*z)\bigr)=\lambda\,(l*1)*z=\lambda\,1*(l*z).$
Hence $1*z+\lambda\,1*(l*z)=0,\,\,\text{i.e.}\,\, 1*\bigl(z+\lambda\,l*z\bigr)=0\,\,\text{on }\,\,[0,T].$

 The function $z+\lambda\,l*z$ is continuous on $[0,T]$: $z\in C[0,T]$, and $l*z\in C[0,T]$ by \eqref{eq:young}, since $l\in L^1(0,T)$. Therefore
$\bigl(1*(z+\lambda\,l*z)\bigr)(t)=\int_0^t\bigl(z(\tau)+\lambda\,(l*z)(\tau)\bigr)\,\dd\tau$ is continuously differentiable on $[0,T]$, and its derivative equals $z(t)+\lambda\,(l*z)(t)$. Differentiating the identity $1*(z+\lambda\,l*z)\equiv0$ gives $z+\lambda\,l*z\equiv0$ on $[0,T]$, that is,
\begin{equation}\label{eq:z-volterra}
z(t)=-\lambda\,(l*z)(t),\,\, 0\le t\le T .
\end{equation}
The function $|z(t)|$ is continuous, hence bounded and measurable on $[0,T]$, and $|z(t)|\geq 0$.  Since $l\ge0$ and $\lambda\ge0$, \eqref{eq:z-volterra} gives
$$
|z(t)|=\lambda\Bigl|\int_0^tl(t-\tau)z(\tau)\,\dd\tau\Bigr|
\le\lambda\int_0^tl(t-\tau)\,|z(\tau)|\,\dd\tau=\lambda\,(l*|z|)(t),\,\, 0\le t\le T.
$$
This is the inequality of Lemma~\ref{lem:gronwall} with $a=0$ and $b=\lambda$. Since $L_\sigma(T)\to0$ as $\sigma\to\infty$, there exists $\sigma\ge0$ with $\lambda L_\sigma(T)\le\frac12$. Lemma~\ref{lem:gronwall} then yields $|z(t)|=0$, i.e. $z\equiv0$ on $[0,T]$. Hence $y_1\equiv y_2$ on $[0,T]$, which proves the uniqueness. 
\end{proof}

\begin{remark}\label{rem:ic-hidden}
In \eqref{eq:scalar-int} the condition $y(0)=a$ is not lost. Indeed, if $y\in C[0,T]$ satisfies \eqref{eq:scalar-int} for some $a\in\R$, then convolving with $l$ gives $y-a=l*(r-\lambda y)$, and the right-hand side vanishes at $t=0$ by \eqref{eq:young}.
\end{remark}

\subsection{The Dirichlet Laplacian and the solution operators}\label{ssec:laplacian}
Let $A=-\Delta$ with $D(A)=H^2(\Omega)\cap H^1_0(\Omega)$, and let $0<\lambda_1<\lambda_2\le\lambda_3\le\dots\to\infty$ be its eigenvalues and $\{X_n\}$ the corresponding orthonormal basis of eigenfunctions in $L^2(\Omega)$. For $v\in L^2(\Omega)$ write $v_n=\langle v,X_n\rangle$. For $\gamma\ge0$ let
\[
D(A^\gamma)=\Bigl\{v\in L^2(\Omega):\ \|v\|_\gamma^2:=\sum_{n=1}^\infty\lambda_n^{2\gamma}v_n^2<\infty\Bigr\},
\]
and let $Y_\gamma(T)=C([0,T];D(A^\gamma))$ with the norm $|u|_{\gamma,T}=\max_{0\le t\le T}\|u(t)\|_\gamma$.

As usual, a function $u(x,t)$ is identified with the vector-valued function
$t\mapsto u(t):=u(\cdot,t)$, and similarly $F(t)=F(\cdot,t)$; thus
$u_n(t)=\langle u(t),X_n\rangle=\int_\Omega u(x,t)X_n(x)\dd x$.

For $t\ge0$ define the operators $\cS(t)$ and, for $t>0$, $\cG(t)$ on $L^2(\Omega)$ by
\[
\cS(t)v=\sum_{n=1}^\infty S(t;\lambda_n)v_nX_n,\qquad \cG(t)v=\sum_{n=1}^\infty G(t;\lambda_n)v_nX_n.
\]
By Lemma~\ref{lem:SG}, $\|\cS(t)v\|_\gamma\le\|v\|_\gamma$ and $\|\cG(t)v\|_\gamma\le l(t)\|v\|_\gamma$. For $g\in Y_\gamma(T)$ the convolution $\cG*g$ is understood coefficientwise,
\[
(\cG*g)(t)=\int_0^t\cG(t-\tau)g(\tau)\dd\tau:=\sum_{n=1}^\infty\bigl(G(\cdot;\lambda_n)*g_n\bigr)(t)\,X_n,
\]
which agrees with the Bochner integral.

\begin{lemma}\label{lem:SGop}
Let $\gamma\ge0$, $v\in D(A^\gamma)$, $g\in Y_\gamma(T)$. Then $\cS(\cdot)v\in Y_\gamma(T)$, $\cG*g\in Y_\gamma(T)$, and for $t\in[0,T]$ we have estimates
\[
\|\cS(t)v\|_\gamma\le\|v\|_\gamma,\qquad \|(\cG*g)(t)\|_\gamma\le\bigl(l*\|g(\cdot)\|_\gamma\bigr)(t)\le L(t)\,|g|_{\gamma,t}.
\]
\end{lemma}

\begin{proof} The proof of the lemma is shown in two steps. Throughout, for $w\in D(A^\gamma)$ we write $w_n=(w,X_n)$, so that
$\|w\|_\gamma^2=\sum_{n\ge1}\lambda_n^{2\gamma}w_n^2$. Since $0<\lambda_1\le\lambda_n$, we have $|w_n|=\lambda_n^{-\gamma}\,\lambda_n^{\gamma}|w_n|\le\lambda_1^{-\gamma}\|w\|_\gamma ,
\,\, n\ge1 .$

\textit{Step 1.}
The bound for $\cS(t)v$ follows from $0\le S(t;\lambda_n)\le1$ , and its
continuity from the continuity of each $S(\cdot;\lambda_n)$ and dominated
convergence,
\[
\|\cS(t)v\|_\gamma^2=\sum_{n\ge1}\lambda_n^{2\gamma}S(t;\lambda_n)^2v_n^2
\le\sum_{n\ge1}\lambda_n^{2\gamma}v_n^2=\|v\|_\gamma^2,
\]
which gives the first estimate and shows that $\cS(t)v\in D(A^\gamma)$ for every $t\in[0,T]$.

To prove continuity, fix $t_0\in[0,T]$ and let $t\to t_0$. Then
\[
\|\cS(t)v-\cS(t_0)v\|_\gamma^2
=\sum_{n\ge1}\lambda_n^{2\gamma}\bigl(S(t;\lambda_n)-S(t_0;\lambda_n)\bigr)^2v_n^2 .
\]
Each term tends to zero, because every function $S(\cdot;\lambda_n)$ is continuous on $[0,T]$.
Moreover, since $|S(t;\lambda_n)-S(t_0;\lambda_n)|\le|S(t;\lambda_n)|+|S(t_0;\lambda_n)|\le2$, the $n$-th term is
bounded by $4\lambda_n^{2\gamma}v_n^2$, independently of $t$, and $\sum_n4\lambda_n^{2\gamma}v_n^2=4\|v\|_\gamma^2<\infty$.
By the dominated convergence theorem (for series), the sum tends to zero.
Hence $\cS(\cdot)v\in C([0,T];D(A^\gamma))=Y_\gamma(T)$.

 Let $c_n(t)=\bigl(G(\cdot;\lambda_n)*g_n\bigr)(t)=\int_0^tG(t-\tau;\lambda_n)\,g_n(\tau)\dd\tau ,
\,\, g_n(\tau)=(g(\tau),X_n),$
so that, formally, $(\cG*g)(t)=\sum_{n}c_n(t)X_n$. Since $0\le G(\cdot;\lambda_n)\le l$, we get
\begin{equation}\label{eq:cn}
\lambda_n^{\gamma}|c_n(t)|\le\int_0^t l(t-\tau)\,\lambda_n^{\gamma}|g_n(\tau)|\dd\tau ,
\qquad n\ge1 .
\end{equation}
For each set of indices $J\subset\mathbb N$ and for each $t\in[0,T]$, according to the Minkowski's integral inequality in $\ell^2$
\begin{equation}\label{eqminorc1}
\Bigl(\sum_{n\in J}\lambda_n^{2\gamma}c_n(t)^2\Bigr)^{1/2}
\le\int_0^t l(t-\tau)\Bigl(\sum_{n\in J}\lambda_n^{2\gamma}g_n(\tau)^2\Bigr)^{1/2}\dd\tau .
\end{equation}
In fact, let $J$ be finite. Consider the vector function $F (\tau) =\bigl (l (t-\tau) \lambda_n^{\gamma}|g_n (\tau) |\bigr) _{n\in J}$ in the space $\mathbb R^{|J|}$ with the norm $|\cdot|_2$.  
By \eqref{eq:cn} and Minkowski's integral inequality, we obtain
$$
\Bigl(\sum_{n\in J}\lambda_n^{2\gamma}c_n(t)^2\Bigr)^{1/2}
\le\Bigl|\int_0^tF(\tau)\dd\tau\Bigr|_2
\le\int_0^t|F(\tau)|_2\dd\tau
=\int_0^t l(t-\tau)\Bigl(\sum_{n\in J}\lambda_n^{2\gamma}g_n(\tau)^2\Bigr)^{1/2}\dd\tau.
$$
If $J$ is infinite, we apply \eqref{eqminorc1} to the finite sets
$J\cap\{1,\dots,M\}$; their right-hand sides do not exceed the right-hand side of \eqref{eqminorc1} for $J$,
and letting $M\to\infty$ on the left-hand side we obtain \eqref{eqminorc1} for $J$.

Taking $J=\mathbb N$ in \eqref{eqminorc1} we obtain
\begin{equation}\label{eq:mink}
\Bigl(\sum_{n\ge1}\lambda_n^{2\gamma}c_n(t)^2\Bigr)^{1/2}
\le\int_0^tl(t-\tau)\|g(\tau)\|_\gamma\dd\tau=\bigl(l*\|g(\cdot)\|_\gamma\bigr)(t)<\infty .
\end{equation}
Hence the series $\sum_nc_n(t)X_n$ converges in $D(A^\gamma)$, i.e.\ $(\cG*g)(t)\in D(A^\gamma)$ for every
$t\in[0,T]$, and $\|(\cG*g)(t)\|_\gamma\le(l*\|g(\cdot)\|_\gamma)(t)$. Finally, since $l\ge0$ and
$\|g(\tau)\|_\gamma\le|g|_{\gamma,t}$ for $\tau\in[0,t]$,
\[
\bigl(l*\|g(\cdot)\|_\gamma\bigr)(t)\le|g|_{\gamma,t}\int_0^tl(t-\tau)\dd\tau
=|g|_{\gamma,t}\int_0^tl(s)\dd s=L(t)\,|g|_{\gamma,t}.
\]
From this, we have proven the second estimate of Lemma \ref{lem:SGop}.

\textit{Step 2.}  Now we show that $\cG*g$ is continuous at $[0,T]$ with values at $D (A^\gamma)$. For $N\in\mathbb N$ introduce the partial sums
$$
P_N (t) = \sum_{n=1}^{N}c_n (t) X_n,\,\,\,
\rho_N (\tau) =\sum_{n>N}\lambda_n^{2\gamma}g_n (\tau) ^2.
$$
According to $|w_n| \leq \lambda_1^{-\gamma}\|w\|_\gamma ,
\,\, n\ge1$, we obtain $|g_n (\tau) -g_n (\sigma) |\le\lambda_1^{-\gamma}\|g (\tau) -g (\sigma) \|_\gamma$. Since $g \in Y_\gamma(T)$, every $g_n$ is continuous on $[0,T]$.  The kernel $G(\cdot;\lambda_n)$ is integrable, since
$0\le G(\cdot;\lambda_n)\le l\in L^1(0,T)$. By \eqref{eq:young}, $c_n(t)\in C[0,T]$. Therefore, $P_N(t)$ is a finite sum of continuous scalar functions multiplied by fixed elements $X_n (x)$ in the space $D (A^\gamma)$, and it also belongs to the space $Y_\gamma (T)$.

Next, we check the function $\rho_N (\tau)$ for uniform convergence. We rewrite the function $\rho_N (\tau) $ as follows:
$$
\rho_N(\tau)=\|g(\tau)\|_\gamma^2-\sum_{n=1}^{N}\lambda_n^{2\gamma}g_n(\tau)^2.
$$
The function $\rho_N$ is continuous on $[0,T]$. Furthermore, $\rho_{N+1}(\tau)\le\rho_N(\tau)$, since $\rho_N-\rho_{N+1} =\lambda_{N+1}^{2\gamma}g_{N+1}^2\ge0$ and $\rho_N(\tau)\to0$ as $N\to\infty$ for every fixed $\tau$, being the remainder of the convergent series $\sum_n\lambda_n^{2\gamma}g_n(\tau)^2=\|g(\tau)\|_\gamma^2$.
Thus $\{\rho_N\}$ is a nonincreasing sequence of continuous functions on the compact interval $[0,T]$
converging pointwise to the continuous function $0$. By Dini's theorem the convergence is uniform $\varepsilon_N:=\max\limits_{0\le\tau\le T}\rho_N(\tau)\longrightarrow0$ for $N\to\infty$.

For every $t\in[0,T]$, inequality \eqref{eq:mink} with $J=\{n:\ n>N\}$ gives
\begin{equation}\label{eqththo1}
\|(\cG*g)(t)-P_N(t)\|_\gamma
=\Bigl(\sum_{n>N}\lambda_n^{2\gamma}c_n(t)^2\Bigr)^{1/2}
\le\int_0^tl(t-\tau)\,\rho_N(\tau)^{1/2}\dd\tau
\le L(t)\,\varepsilon_N^{1/2}\le L(T)\,\varepsilon_N^{1/2},
\end{equation}
where we used that $L$ is nondecreasing (because $l\ge0$). Therefore
\[
\max_{0\le t\le T}\|(\cG*g)(t)-P_N(t)\|_\gamma\le L(T)\,\varepsilon_N^{1/2}\longrightarrow0
\qquad(N\to\infty),
\]
that is, $P_N\to\cG*g$ uniformly on $[0,T]$ in the norm of $D(A^\gamma)$.

Let $t,s\in[0,T]$ and $N\in\mathbb N$. By the triangle inequality,
\[
\|(\cG*g)(t)-(\cG*g)(s)\|_\gamma
\le2\max_{0\le\tau\le T}\|(\cG*g)(\tau)-P_N(\tau)\|_\gamma+\|P_N(t)-P_N(s)\|_\gamma .
\]
Given $\varepsilon>0$, by (\ref{eqththo1})  we choose $N$ such that the first term is less than $\varepsilon/2$;
for this fixed $N$,  there exists such $\delta>0$ , that when $|t-s|<\delta$   the second term is less than $\varepsilon/2$. Hence $\cG*g$ is continuous on $[0,T]$ with values in $D(A^\gamma)$, i.e.\ $\cG*g\in Y_\gamma(T)$. Lemma \ref{lem:SGop} is proved. 
\end{proof}
\section{The direct problem}\label{sec:direct3}

Taking formally the inner product of \eqref{eq:main} with $X_n$ and using Green's formula together with \eqref{eq:bc}, we get $\langle-\Delta u,X_n\rangle=\lambda_nu_n$, while $\langle q(t)u,X_n\rangle=q(t)u_n$ because $q$ does not depend on $x$. This leads to the following definition.

\begin{definition}\label{def:sol}
Let $\gamma\ge0$, $q\in C[0,T]$, $\varphi\in D(A^\gamma)$ and $F\in Y_\gamma(T)$. A function $u\in Y_\gamma(T)$ is called a \emph{mild solution} of \eqref{eq:main}--\eqref{eq:ic} if for every $n\in\N$ its Fourier coefficient $u_n(t)=\langle u(t),X_n\rangle$ satisfies $k*(u_n-\varphi_n)\in C^1[0,T]$ and
\begin{equation}\label{eq:coef} 
\Dk u_n(t)+\lambda_nu_n(t)+q(t)\,u_n(t)=F_n(t),\quad 0\le t\le T,\qquad u_n(0)=\varphi_n,
\end{equation}
where $\varphi_n=\langle\varphi,X_n\rangle$, $F_n(t)=\langle F(t),X_n\rangle$, and $\Dk$ is defined by \eqref{eq:Dk}.
\end{definition}

\begin{remark}\label{rem:def}
(a) By Lemma~\ref{lem:scalar} with $\lambda=\lambda_n$, $a=\varphi_n$ and $r=F_n-qu_n\in C[0,T]$, condition \eqref{eq:coef} is equivalent to the integrated identity
\begin{equation}\label{eq:coef-int}
k*(u_n-\varphi_n)+\lambda_n\,(1*u_n)=1*(F_n-q\,u_n)\qquad\text{on }[0,T],
\end{equation}
which are convolutions of continuous functions with $k$ and with $1$; the requirement $k*(u_n-\varphi_n)\in C^1[0,T]$ is then automatic, and the initial condition $u_n(0)=\varphi_n$ follows from \eqref{eq:coef-int} by Remark~\ref{rem:ic-hidden}. The boundary condition \eqref{eq:bc} is embedded in the choice of the basis $\{X_n\}$.

(b) Definition~\ref{def:sol} is of the same type as the definition of a solution in \cite[Definition 1.1]{DurdievRahmonov2026}, where the Fourier coefficients of the solution are required to satisfy the scalar fractional equations. Unlike \cite{DurdievRahmonov2026}, which deals with the superdiffusion case $1<\alpha<2$, we do not require $u\in C([0,T];D(A))$ or $u\in C^1([0,T];L^2(\Omega))$: in the subdiffusive case the latter fails in general near $t=0$ (already $E_\alpha(-\lambda t^\alpha)$ has the derivative of order $t^{\alpha-1}$), and for $\gamma<1$ equation \eqref{eq:main} cannot be understood in $L^2(\Omega)$, but only coefficientwise. This is essential for the integral observation, which is treated in $Y_0(T)=C([0,T];L^2(\Omega))$ (Theorem~\ref{thm:int}).

(c) If $\gamma\ge1$, then \eqref{eq:coef-int} for all $n$ is equivalent to the identity $k*(u-\varphi)+1*(Au)=1*(F-qu)$ in $C([0,T];L^2(\Omega))$; if moreover $k*(u-\varphi)\in C^1([0,T];L^2(\Omega))$, then $u$ satisfies \eqref{eq:main} in $L^2(\Omega)$ for every $t\in[0,T]$, while \eqref{eq:bc} holds in the sense $u(t)\in H^1_0(\Omega)$.
\end{remark}

\begin{lemma}\label{lem:direct-repr}
A function $u\in Y_\gamma(T)$ is a solution of \eqref{eq:main}--\eqref{eq:ic} if and only if it satisfies  the equation
\begin{equation}\label{eq:direct-repr}
u(t)=\cS(t)\varphi+\bigl(\cG*(F-qu)\bigr)(t),\qquad 0\le t\le T.
\end{equation}
\end{lemma}

\begin{proof}
Let $u\in Y_\gamma(T)$ and put $g=F-qu$. Since $q$ does not depend on $x$,
for every $t\in[0,T]$ the element $q(t)u(t)$ belongs to $D(A^\gamma)$ and
$\|q(t)u(t)\|_\gamma=|q(t)|\,\|u(t)\|_\gamma$. Moreover, for $t,t_0\in[0,T]$,
$$
\|q(t)u(t)-q(t_0)u(t_0)\|_\gamma\le |q(t)-q(t_0)|\,\|u(t)\|_\gamma+|q(t_0)|\,\|u(t)-u(t_0)\|_\gamma,
$$
and the right-hand side tends to zero as $t\to t_0$, because $q\in C[0,T]$, $u\in Y_\gamma(T)$ and $\|u(t)\|_\gamma\le|u|_{\gamma,T}$. Hence $qu\in Y_\gamma(T)$ and $g\in Y_\gamma(T)$. Its Fourier
coefficients are $g_n(t)=\langle F(t),X_n\rangle-q(t)\langle u(t),X_n\rangle=F_n(t)-q(t)u_n(t).$ For every $w\in D(A^\gamma)$ we have
$|w_n|\le\lambda_1^{-\gamma}\|w\|_\gamma$, therefore
$$
|g_n(t)-g_n(t_0)|\le\lambda_1^{-\gamma}\|g(t)-g(t_0)\|_\gamma\to0\qquad (t\to t_0),
$$
i.e.\ $g_n\in C[0,T]$ for every $n\in\mathbb N$. In the same way, we get $u_n\in C[0,T]$.

We introduce the notation $w(t)=\cS(t)\varphi+(\cG*g)(t)$. By Lemma~\ref{lem:SGop}  we have $\cS(\cdot)\varphi\in Y_\gamma(T)$ and $\cG*g\in Y_\gamma(T)$, hence $w\in Y_\gamma(T)$. The series defining $\cS (t) \varphi$ and $ (\cG*g) (t) $ converges in $L^2 (\Omega) $; therefore, the inner product with $X_n$ can be obtained term by term; by orthonormality of $\{X_n\}$,
\begin{equation}\label{eq:w-n}
w_n(t)=\langle w(t),X_n\rangle=S(t;\lambda_n)\varphi_n+\bigl(G(\cdot;\lambda_n)*g_n\bigr)(t),
\qquad 0\le t\le T,\quad n\in\mathbb N .
\end{equation}
For every fixed $t\in[0,T]$ both $u(t)$ and $w(t)$
belong to $L^2(\Omega)$, and $\{X_n\}$ is an orthonormal basis of $L^2(\Omega)$. By Parseval's identity,
$$
\|u(t)-w(t)\|_{L^2(\Omega)}^2=\sum_{n=1}^\infty |u_n(t)-w_n(t)|^2
$$
so $u(t)=w(t)$ if and only if $u_n(t)=w_n(t)$ for all $n$. By \eqref{eq:w-n}, equation \eqref{eq:direct-repr} is therefore equivalent to the system of equations
\begin{equation}\label{eqthth1}
u_n(t)=S(t;\lambda_n)\varphi_n+\bigl(G(\cdot;\lambda_n)*g_n\bigr)(t),\qquad 0\le t\le T,\quad n\in\mathbb N.
\end{equation}    

On the other hand, by Definition~\ref{def:sol} the function $u$ is a solution of \eqref{eq:main}--\eqref{eq:ic} if and only if, for every $n$, $u_n$ satisfies $u_n(0)=\varphi_n$, $k*(u_n-\varphi_n)\in C^1[0,T]$ and
\begin{equation}\label{eq:coef-g}
D_t^{(k)}u_n+\lambda_nu_n=g_n\qquad\text{on }[0,T],
\end{equation}
which is \eqref{eq:coef} rewritten with $g_n=F_n-qu_n$. Thus it suffices to prove that, for each fixed $n$, the scalar relations \eqref{eqthth1} and \eqref{eq:coef-g} are equivalent.

Fix $n\in\mathbb N$ and apply Lemma~\ref{lem:scalar} with $\lambda=\lambda_n\ge0$, $a=\varphi_n$ and $r=g_n\in C[0,T]$. We note that here $r=g_n=F_n-qu_n$ is regarded as a \emph{given} continuous function: the unknown $u$ is fixed throughout the proof, so the dependence of $g_n$ on $u_n$ does not affect the application of Lemma~\ref{lem:scalar}, which is a statement about the linear equation $D_t^{(k)}y+\lambda_ny=r$ with a known right-hand side. By $y_n (t) =S (t;\lambda_n) \varphi_n+\bigl (G (\cdot;\lambda_n) *g_n\bigr) (t) $, we denote the function \eqref{eq:scalar-sol} corresponding to these data.

\emph{Necessity.} If $u$ is a solution, then $y=u_n\in C[0,T]$ satisfies $y(0)=\varphi_n$,
$k*(y-\varphi_n)\in C^1[0,T]$ and $D_t^{(k)}y+\lambda_ny=g_n$ by \eqref{eq:coef}. By the uniqueness part of
Lemma~\ref{lem:scalar}, $y$ is given by \eqref{eq:scalar-sol}, which is \eqref{eqthth1}.

\emph{Sufficiency.} If \eqref{eqthth1} holds, then $u_n$ is the function \eqref{eq:scalar-sol} with $a=\varphi_n$,
$r=g_n$, and by the first part of Lemma~\ref{lem:scalar} it satisfies $u_n(0)=\varphi_n$,
$k*(u_n-\varphi_n)\in C^1[0,T]$ and $D_t^{(k)}u_n+\lambda_nu_n=F_n-qu_n$, i.e.\ \eqref{eq:coef}.
Since $n$ is arbitrary, $u$ is a solution of problem \eqref{eq:main}--\eqref{eq:ic}.
\end{proof}




\begin{remark}\label{rem:Caputo}
For the Caputo derivative ($\hat k(s)=s^{\alpha-1}$, $0<\alpha<1$), Remark~\ref{rem2.x}
shows that \eqref{eq:direct-repr} becomes
\[
u(x,t)=\sum_{n=1}^{\infty}\Bigl[E_\alpha(-\lambda_n t^\alpha)\varphi_n
+\int_0^t (t-\tau)^{\alpha-1}E_{\alpha,\alpha}\bigl(-\lambda_n(t-\tau)^\alpha\bigr)
\bigl(F_n(\tau)-q(\tau)u_n(\tau)\bigr)d\tau\Bigr]X_n(x),
\]
which is the integral equation used for this problem in \cite{DurdievDurdiev2023} (see\ \cite{SakamotoYamamoto2011});
for $k=\delta$ it is the Duhamel formula with $S=G=e^{-\lambda_n t}$.
\end{remark}

\begin{theorem}\label{thm:direct}
Let $\gamma\ge0$, $q\in C[0,T]$, $\varphi\in D(A^\gamma)$, $F\in Y_\gamma(T)$. Then problem \eqref{eq:main}--\eqref{eq:ic} has a unique solution $u\in Y_\gamma(T)$, and the estimate 
\begin{equation}\label{eq:direct-est}
|u|_{\gamma,T}\le2e^{\sigma T}\bigl(\|\varphi\|_\gamma+L(T)|F|_{\gamma,T}\bigr)
\end{equation}
is true, for every $\sigma\ge0$ with $\Cn{q}L_\sigma(T)\le\frac12$.
\end{theorem}

\begin{proof}  
Define the solution operator $\mathcal T$ by $(\mathcal T u)(t)=\cS(t)\varphi+\bigl(\cG*(F-qu)\bigr)(t)$, $0\le t\le T$. By Lemma \ref{lem:direct-repr}, $u \in Y_\gamma(T)$ is a solution of \eqref{eq:main}--\eqref{eq:ic} if and only if $u=\mathcal Tu$. Hence it suffices to show that $\mathcal T$ has exactly one fixed point in $Y_\gamma(T)$ and to estimate it.

Since $0 \le e^{-\sigma s} l(s) \le l(s)$ with $l \in L^1(0,T)$, and $e^{-\sigma s} l(s) \to 0$ as $\sigma \to \infty$ for every $s > 0$, the Dominated Convergence Theorem yields $L_\sigma(T) \to 0$ as $\sigma \to \infty$. Moreover, $\sigma\mapsto L_\sigma(T)$ is nonincreasing. 
Hence, the set $\sigma\ge0$ with $\|q\|_{C[0,T]} L_\sigma (T) \le\frac12$ is not empty.

In the space $Y_\gamma(T)=C([0,T];D(A^\gamma))$, we introduce the norm $|u|_\sigma:=\max\limits_{0\le t\le T}e^{-\sigma t}\|u(t)\|_\gamma.$
Since $e^{-\sigma T}\le e^{-\sigma t}\le1$ for $t\in[0,T]$,
\begin{equation}\label{eq:equiv}
e^{-\sigma T}|u|_{\gamma,T}\le|u|_\sigma\le|u|_{\gamma,T},
\end{equation}
so $|\cdot|_\sigma$ is a norm equivalent to $|\cdot|_{\gamma,T}$. 
The space $D (A^\gamma)$ is a Hilbert space, the mapping $v \mapsto (\lambda_n^\gamma v_n) _{n \ge 1}$ is an isometry in $\ell^2$, and the space $(Y_\gamma (T), |\cdot|_{\gamma,T}) $ is a Banach space. Consequently, in view of \eqref{eq:equiv}, $(Y_\gamma(T), |\cdot|_\sigma)$ is also a Banach space.

Next, we check that the operator $\mathcal T$ maps the space $Y_\gamma (T) $ to itself.  For the difference $q(t)u(t)-q(s)u(s)$, we obtain the estimate
$$
\|q(t)u(t)-q(s)u(s)\|_\gamma\le|q(t)-q(s)|\,\|u(t)\|_\gamma+|q(s)|\,\|u(t)-u(s)\|_\gamma\to0 \,\,\,\, \text{for}\,\,\,\,t\to s.
$$
From this, we obtain $F-qu\in Y_\gamma(T)$. By Lemma \ref{lem:SGop}, $S(\cdot)\varphi\in Y_\gamma(T)$ and $G*(F-qu)\in Y_\gamma(T)$; thus $\mathcal Tu\in Y_\gamma(T)$.

We now establish that the operator $\mathcal T$ is a contraction on $(Y_\gamma(T), |\cdot|_\sigma)$. Let $u,w\in Y_\gamma(T)$. By Lemma \ref{lem:SGop}, we obtain
$$
\|(\mathcal Tu-\mathcal Tw)(t)\|_\gamma\le\int_0^t l(t-\tau)\,|q(\tau)|\,\|u(\tau)-w(\tau)\|_\gamma\,d\tau
\le\|q\|_{C[0,T]}\int_0^t l(t-\tau)\,\|u(\tau)-w(\tau)\|_\gamma\,d\tau.
$$
Multiplying by $e^{-\sigma t}$ the above inequality  and substituting $s=t-\tau$, we obtain
$$
e^{-\sigma t}\|(\mathcal Tu-\mathcal Tw)(t)\|_\gamma
\leq \|q\|_{C[0,T]}\,|u-w|_\sigma\int_0^t e^{-\sigma s}l(s)\,ds
\le\|q\|_{C[0,T]} L_\sigma(T)\,|u-w|_\sigma,
$$
where we used $l\ge0$ to extend the last integral to $[0,T]$. Taking the maximum over $t\in[0,T]$ and using the choice of $\sigma$, we have
\begin{equation}\label{eq:contr}
|\mathcal Tu-\mathcal Tw|_\sigma\le\tfrac12\,|u-w|_\sigma .
\end{equation}

Hence $\cT$ is a contraction, by the Banach fixed point theorem, $\mathcal T$ has a unique fixed point $u\in Y_\gamma(T)$. According to Lemma \ref{lem:direct-repr}, there exists a unique solution to the problem \eqref{eq:main}--\eqref{eq:ic}.

From Lemma~\ref{lem:SGop} and $\|\cS(t)\varphi\|_\gamma\le\|\varphi\|_\gamma$ we get
$$
\|u(t)\|_\gamma\le\|\varphi\|_\gamma+L(t)\,|F|_{\gamma,t}+\|(G*(qu))(t)\|_\gamma.
$$
We multiply the above inequality by $e^{-\sigma t}$, and since $L$ is nondecreasing, we obtain $e^{-\sigma t}L (t) |F|_{\gamma,t}\le L(T) |F|_{\gamma,T}$. Similarly,  for $\|(G*(qu))(t)\|_\gamma$ we get  
$$
e^{-\sigma t}\|(\cG*(qu))(t)\|_\gamma\le\Cn{q}\int_0^te^{-\sigma(t-\tau)}l(t-\tau)\,e^{-\sigma\tau}\|u(\tau)\|_\gamma\dd\tau\le\Cn{q}L_\sigma(T)|u|_\sigma\le\tfrac12|u|_\sigma.
$$
Combining the above estimates results in the following inequality 
$$
|u|_\sigma\le\|\varphi\|_\gamma+L(T)|F|_{\gamma,T}+\tfrac12|u|_\sigma.
$$ 
In conclusion, from the above, we get \eqref{eq:direct-est}.
\end{proof}

\section{Inverse problem (IP) with a general observation.}\label{ssec:IP4}

\subsection{Observation functionals}
Let $\gamma\ge0$ and let $\psi=\{\psi_n\}_{n\ge1}$ be a real sequence such that
\begin{equation}\label{eq:cPsi}
c_\Psi:=\Bigl(\sum_{n=1}^\infty\lambda_n^{2-2\gamma}\psi_n^2\Bigr)^{1/2}<\infty.
\end{equation}
For $v\in D(A^\gamma)$ define  
\begin{equation}\label{eq:Psi}
\Psi v=\sum_{n=1}^\infty\psi_nv_n,\qquad \Psi_1v=\sum_{n=1}^\infty\lambda_n\psi_nv_n.
\end{equation}
By the Cauchy--Schwarz inequality the series converge absolutely and
\begin{equation}\label{eq:Psi-bound}
|\Psi_1v|\le c_\Psi\|v\|_\gamma,\qquad |\Psi v|\le\lambda_1^{-1}c_\Psi\|v\|_\gamma.
\end{equation}
Formally, $\Psi v$ is the observation of $v$ and $\Psi_1v=\Psi(Av)=-\Psi(\Delta v)$.
In Sections~\ref{sec:numerics5}--\ref{sec:integral6} we show that $\psi_n=X_n(x_0)$
corresponds to \eqref{eq:obs-point} and $\psi_n=\langle\omega,X_n\rangle$ to
\eqref{eq:obs-int}.

By the Riesz representation theorem, \eqref{eq:cPsi} means exactly that $\Psi_1$ is a linear
functional bounded on $D(A^\gamma)$ with norm $c_\Psi$: every such functional has the form
$\Psi_1v=\langle v,w\rangle_\gamma$ with $w\in D(A^\gamma)$ and $\psi_n=\lambda_n^{2\gamma-1}w_n$.
Then $\Psi$ is also bounded on $D(A^\gamma)$, by \eqref{eq:Psi-bound}. If $\gamma\le1$, then
$(\psi_n)\in\ell^2$, and by the Riesz--Fischer theorem
$\omega=\sum_n\psi_nX_n\in D(A^{1-\gamma})$ and $\Psi v=\int_\Omega\omega v\,dx$; thus for
$\gamma\le1$ every admissible observation is an integral one. For  pointwise
observation $(X_n(x_0))\notin\ell^2$, $\Psi$ is unbounded on $L^2(\Omega)$, and $\gamma>1$
is required.

\smallskip\noindent\textbf{Inverse problem (IP).}
Given $\varphi$, $F$, $h$ and $\psi$, find $(u,q)\in Y_\gamma(T)\times C[0,T]$ such that $u$ is the solution of \eqref{eq:main}--\eqref{eq:ic} with the coefficient $q$ and
\begin{equation}\label{eq:obs-abs}
\Psi u(t)=h(t),\qquad 0\le t\le T.
\end{equation}

\smallskip\noindent\textbf{Assumptions.}
\begin{enumerate}[label=(H\arabic*)]
\item The kernel $k$ satisfies \eqref{K}.
\item $\gamma\ge0$ and $\psi$ satisfies \eqref{eq:cPsi}.
\item $\varphi\in D(A^\gamma)$ and $F\in Y_\gamma(T)$.
\item $h\in C[0,T]$, $k*(h-h(0))\in C^1[0,T]$, the compatibility condition $h(0)=\Psi\varphi$ holds, and $|h(t)|\ge h_0>0$ on $[0,T]$.
\end{enumerate}
Under (H1)--(H4) put
\begin{equation}\label{eq:r}
r(t)=\Psi F(t)-\Dk h(t)\in C[0,T].
\end{equation}

\subsection{Reduction to an integral equation}

\begin{lemma}\label{lem:obs-eq}
Let (H1)--(H3) hold, $q\in C[0,T]$, and let $u\in Y_\gamma(T)$ be the solution of \eqref{eq:main}--\eqref{eq:ic}. Then $v(t)=\Psi u(t)$ belongs to $C[0,T]$ and
\begin{equation}\label{eq:obs-eq}
k*(v-\Psi\varphi)=1*\bigl(\Psi F-qv-\Psi_1u\bigr)\,\, \text{on}\,\, [0,T].
\end{equation}
\end{lemma}

\begin{proof}
We multiply both sides of equation \eqref{eq:coef-int} by $\psi_n$. Convolution is a linear operation, so we can include $\psi_n$ within the integral
\begin{equation}\label{sumthth1}
k * (\psi_n u_n - \psi_n \varphi_n) + \lambda_n \bigl(1 * (\psi_n u_n)\bigr) = 1 * \bigl(\psi_n F_n - q(\psi_n u_n)\bigr).     
\end{equation} 
Summing equation (\ref{sumthth1}) over all $n = 1, 2, \dots$, we obtain
\begin{equation}\label{sumthth2}
\sum_{n=1}^{\infty} k * (\psi_n u_n - \psi_n \varphi_n) + \sum_{n=1}^{\infty} \lambda_n \bigl(1 * (\psi_n u_n)\bigr) = \sum_{n=1}^{\infty} 1 * (\psi_n F_n - q\psi_n u_n). 
\end{equation} 
In order to integrate term-by-term and take the convolution of the infinite series in (\ref{sumthth2}), we must show that they converge uniformly on $[0,T]$.  By conditions of Lemma \ref{lem:obs-eq}, $u \in Y_{\gamma}(T)$. This space ensures the smoothness of the function $u$ and a sufficiently fast decay of its Fourier coefficients. As shown in the proof of Lemma~\ref{lem:SGop}, the following estimates hold for the remainder of a series for $N \to \infty$
$$\sup_{t \in [0,T]} \left|\sum_{n > N} \psi_n u_n(t) \right|\leq \lambda_1^{-1} c_{\Psi} \max_{t \in [0,T]} \rho_N(t)^{1/2} \to 0,
$$$$
\sup_{t \in [0,T]} \left|\sum_{n > N} \lambda_n \psi_n u_n(t) \right|\le c_{\Psi} \max_{t \in [0,T]} \rho_N(t)^{1/2} \to 0,
$$ 
The series is uniformly convergent, so we take it outside the convolution sign. Considering the above, we write equation (\ref{sumthth2}) as follows
$$
k * \left(\sum_{n=1}^{\infty} \psi_n u_n - \sum_{n=1}^{\infty} \psi_n \varphi_n\right) + 1 * \left(\sum_{n=1}^{\infty} \lambda_n \psi_n u_n\right) = 1 * \left(\sum_{n=1}^{\infty} \psi_n F_n - q \sum_{n=1}^{\infty} \psi_n u_n\right).
$$
Considering (\ref{eq:Psi}), we reduce the above equation to the following form
$$
k * (v - \Psi \varphi) + 1 * (\Psi_1 u) = 1 * (\Psi F - qv).
$$
Moving the term $1 * (\Psi_1 u)$ to the right-hand side of the last equation and combining the two terms on the right by the linearity of convolution, we obtain equation (\ref{eq:obs-eq}) in Lemma \ref{lem:obs-eq}. 
\end{proof}

\begin{lemma}\label{lem:reduction}
Let (H1)--(H4) hold. For $u\in Y_\gamma(T)$ put
\begin{equation}\label{eq:Lambda}
\Lambda[u](t)=\frac{r(t)-\Psi_1u(t)}{h(t)},\qquad 0\le t\le T.
\end{equation}
Then $(u,q)\in Y_\gamma(T)\times C[0,T]$ is a solution of (IP) if and only if $q=\Lambda[u]$ and $u$ solves the nonlinear Volterra equation
\begin{equation}\label{eq:volterra}
u(t)=\cS(t)\varphi+\bigl(\cG*(F-\Lambda[u]\,u)\bigr)(t),\qquad 0\le t\le T.
\end{equation}
\end{lemma}

\begin{proof}
\emph{Necessity.}  Suppose that the pair $(u, q)$ is a solution to the inverse problem (IP); that is, for a given $q$, the function $u$ satisfies the direct problem. According to Lemma \ref{lem:obs-eq}, the integral equation (\ref{eq:obs-eq}) holds for $v(t) =\Psi u(t)$. By Lemma~\ref{lem:obs-eq} with $v(t)=h(t)$ and $h(0)=\Psi\varphi$, 
\begin{equation}\label{sumthth3}
k*(h-h(0))=1*(\Psi F-qh-\Psi_1u). 
\end{equation}
According to the conditions of Lemma  \ref{lem:reduction}, both sides of equation (\ref{sumthth3}) belong to $C^1[0,T]$.   Differentiating the integral on the right-hand side with respect to $t$
$$
\frac{d}{dt}\bigl(k * (h - h(0))\bigr) = \Psi F - qh - \Psi_1 u.
$$
By definition, $\frac{d}{dt}\bigl(k * (h - h(0))\bigr) = D_t^{(k)}h(t)$. Therefore, we get $D_t^{(k)}h(t) = \Psi F(t) - q(t)h(t) - \Psi_1 u(t).$
Taking into account the condition $h(t) \neq 0$,  from the relation above, for $q(t)$ we obtain  the following integral equation
$$
q(t) = \frac{\Psi F(t) - D_t^{(k)}h(t) - \Psi_1 u(t)}{h(t)}.
$$
Using the notation $r(t) = \Psi F(t) - D_t^{(k)}h(t)$ from (\ref{eq:r}), we have
$$
q(t) = \frac{r(t) - \Psi_1 u(t)}{h(t)} = \Lambda[u](t).
$$
By Lemma~\ref{lem:direct-repr}, the solution to the direct problem with the coefficient $q(t)$ has the form $u(t) = \cS(t)\varphi + \bigl(\cG * (F - qu)\bigr)(t).$ Substituting $q = \Lambda[u]$ in the above equation, we obtain the nonlinear Volterra equation (\ref{eq:volterra}).


\emph{Sufficiency.}  Suppose that $u \in Y_\gamma(T)$ satisfies the Volterra equation (\ref{eq:volterra}) and $q = \Lambda[u] \in C[0, T]$. 
Setting $q = \Lambda[u]$ in (\ref{eq:volterra}), we obtain $u(t) = \cS(t)\varphi + \bigl(\cG * (F - qu)\bigr)(t).$ According to Lemma~\ref{lem:direct-repr}, any function of this form solves the direct  problem $D_t^{(k)}u - \Delta u + q(t)u = F$ (subject to the boundary and initial conditions). Hence, $u$ is a solution to the direct problem corresponding to $q$.

Next, we show that $v(t) = \Psi u(t)$ equals the given function $h(t)$.   To this end, we introduce the difference function $z(t) = v(t) - h(t)$.
Since $q = \Lambda[u]$, we have $D_t^{(k)} h(t) = \Psi F(t) - q(t)h(t) - \Psi_1 u(t).$ We integrate this equation from $0$ to $t$. The left-hand side has $D_t^{ (k) } h = \frac{d}{dt} (k * (h - h (0))) $, so 
\begin{equation}\label{ekthth1}
k * (h - h (0)) (t) = 1 * (\Psi F - q h - \Psi_1 u) (t).
\end{equation}
On the other hand, by Lemma~\ref{lem:obs-eq}, for $v(t) = \Psi u(t)$ we have 
\begin{equation*}  
k * (v - \Psi \varphi) = 1 * (\Psi F - qv - \Psi_1 u).
\end{equation*}
From the initial condition, we have $v(0) = \Psi u(0) = \Psi \varphi$, and it is known that $h(0) = \Psi \varphi$. Thus, we get $\Psi \varphi$ with $h(0)$ in this equation 
\begin{equation}\label{ekthth3}
k * (v - h(0)) = 1 * (\Psi F - qv - \Psi_1 u).
\end{equation}
We now subtract equation (\ref{ekthth1}) from equation (\ref{ekthth3}) term by term:$$k * (v - h(0)) - k * (h - h(0)) = 1 * (\Psi F - qv - \Psi_1 u) - 1 * (\Psi F - qh - \Psi_1 u).$$
By the linearity of convolution, we get 
$$k * \bigl((v - h(0)) - (h - h(0))\bigr) = 1 * (-qv + qh).$$
Since the terms involving $h(0)$ cancel out and $z = v - h$, we obtain
\begin{equation}\label{ekthth4}
k * (v - h) = -1 * \bigl(q(v - h)\bigr) \implies k * z = -1 * (qz).
\end{equation}
To solve this equation, we use the Sonine kernel $l$, which is the inverse of the kernel $k$. Convolving both sides of equation (\ref{ekthth4}) with $l$ gives $l * (k * z) = l * (-1 * (qz)).$
On the left-hand side, applying the associativity of convolution yields $l * (k * z) = (l * k) * z = (k * l) * z = 1 * z$. On the right-hand side, we have $l * \bigl(1 * (qz)\bigr) = (l * 1) * (qz) = 1 * \bigl(l * (qz)\bigr)$. Consequently, $1 * z = -1 * \bigl(l * (qz)\bigr).$
Differentiating both sides of this equation with respect to $t$ and using $\frac{d}{dt}(1 * z) = z$, we obtain $z(t) = -\bigl(l * (qz)\bigr)(t).$

Now, we estimate the modulus of the function $z(t)$
$$|z(t)| \le \int_0^t l(t-\tau)|q(\tau)||z(\tau)| d\tau \le \|q\|_{C[0,T]}\int_0^t l(t-\tau)|z(\tau)| d\tau = \|q\|_{C[0,T]} (l * |z|)(t).$$
According to Lemma~\ref{lem:gronwall}, we obtain $z\equiv0$. Therefore, $z(t) = v(t) - h(t) \equiv 0 \implies \Psi u(t) = h(t)$.
Consequently, the pair $(u, q = \Lambda[u])$ is a solution to the inverse problem. This completes the proof of the sufficiency part.

\end{proof}

\subsection{Main result}

\begin{theorem}\label{thm:main}
Let (H1)--(H4) hold.
\begin{enumerate}[label=(\roman*)]
\item Let $M_0=\|\varphi\|_\gamma+L(T)|F|_{\gamma,T},$ $M=M_0+1,$ $K_1=\frac{\Cn{r}+2c_\Psi M}{h_0},$
fix $\rho\in(0,1)$ and let $T^*\in(0,T]$ satisfy
\begin{equation}\label{eq:Tstar}
L(T^*)\,K_1M\le1,\qquad L(T^*)\,K_1\le\rho.
\end{equation}
Then (IP) has a solution $(u,q)$ on $[0,T^*]$ with $|u-U_0|_{\gamma,T^*}\le1$, where $U_0=\cS(\cdot)\varphi+\cG*F$; it is the limit of the successive approximations $u^{m+1}=\cS(\cdot)\varphi+\cG*(F-\Lambda[u^m]u^m)$ with $u^0=U_0$, and $q=\Lambda[u]$.
\item  For every $T'\in(0,T]$, (IP) has at most one solution $(u,q)\in Y_\gamma(T')\times C[0,T'].$ 
\item  Let $(\varphi,F,h)$ and $(\tilde\varphi,\tilde F,\tilde h)$ satisfy (H3)--(H4) with the same $\gamma$, $\psi$, $h_0$, and let $(u,q)$, $(\tilde u,\tilde q)$ be the corresponding solutions on $[0,T']$ with $|u|_{\gamma,T'},|\tilde u|_{\gamma,T'}\le\bar M$ and $\|q\|_{C[0,T']},\|\tilde q\|_{C[0,T']}\le\bar Q$. Then
\begin{multline}\label{eq:stab}
\|q-\tilde q\|_{C[0,T']}+|u-\tilde u|_{\gamma,T'}\\
\le C_{\rm st}\Bigl(\|\varphi-\tilde\varphi\|_\gamma+|F-\tilde F|_{\gamma,T'}+\|\Dk(h-\tilde h)\|_{C[0,T']}+\|h-\tilde h\|_{C[0,T']}\Bigr),
\end{multline}
where $C_{\rm st}$ depends only on $\bar M$, $\bar Q$, $h_0$, $c_\Psi$, $\lambda_1$, $L(T)$ and the kernel $l$.
\end{enumerate}
\end{theorem}

\begin{proof}
(i) Let $B_1=\{u\in Y_\gamma(T^*):|u-U_0|_{\gamma,T^*}\le1\}$ and $\cT u=\cS(\cdot)\varphi+\cG*(F-\Lambda[u]u)$. By Lemma~\ref{lem:SGop}, $|U_0|_{\gamma,T}\le M_0$, hence $|u|_{\gamma,T^*}\le M$ for $u\in B_1$. By \eqref{eq:Psi-bound},
\[
|\Lambda[u](t)|\le\frac{\Cn{r}+c_\Psi M}{h_0}\le K_1,\qquad |\Lambda[u](t)-\Lambda[\tilde u](t)|\le\frac{c_\Psi}{h_0}\|u(t)-\tilde u(t)\|_\gamma.
\]
Therefore $\|\Lambda[u]u-\Lambda[\tilde u]\tilde u\|_\gamma\le|\Lambda[u]|\,\|u-\tilde u\|_\gamma+|\Lambda[u]-\Lambda[\tilde u]|\,\|\tilde u\|_\gamma\le K_1\|u-\tilde u\|_\gamma$. Lemma~\ref{lem:SGop} and \eqref{eq:Tstar} give
\[
|\cT u-U_0|_{\gamma,T^*}\le L(T^*)K_1M\le1,\qquad |\cT u-\cT\tilde u|_{\gamma,T^*}\le L(T^*)K_1|u-\tilde u|_{\gamma,T^*}\le\rho\,|u-\tilde u|_{\gamma,T^*}.
\]
By the contraction mapping principle, \eqref{eq:volterra} has a solution in $B_1$, and Lemma~\ref{lem:reduction} completes the proof.

(ii) Let $(u_i,q_i)$, $i=1,2$, be two solutions on $[0,T']$,
$\bar M=\max_i|u_i|_{\gamma,T'}$, $\bar Q=\max_i\|q_i\|_{C[0,T']}$,
$w=u_1-u_2$ and $\eta(t)=\|w(t)\|_\gamma$. By Lemma ~\ref{lem:reduction}, $q_i=\Lambda[u_i]$,
hence $q_1-q_2=-\Psi_1 w/h$, and by (\ref{eq:Psi-bound})
\[
|q_1(t)-q_2(t)|\le \frac{c_\Psi}{h_0}\,\eta(t),\qquad 0\le t\le T'.
\]
According to Lemma ~\ref{lem:direct-repr}, $w=-G*\bigl(q_1w+(q_1-q_2)u_2\bigr)$, and Lemma ~\ref{lem:SGop} together
with the last inequality gives
\[
\eta(t)\le \Bigl(l*\bigl(|q_1|\,\eta+|q_1-q_2|\,\|u_2\|_\gamma\bigr)\Bigr)(t)
\le \Bigl(\bar Q+\frac{c_\Psi\bar M}{h_0}\Bigr)(l*\eta)(t).
\]
By Lemma~\ref{lem:gronwall} with $a=0$ yields $\eta\equiv0$, i.e. $u_1=u_2$, and then
$|q_1-q_2|\le c_\Psi\eta/h_0\equiv0$ gives $q_1=q_2$.

(iii) Let $w=u-\tilde u$ and $\eta(t)=\|w(t)\|_\gamma$, $0\le t\le T'$. Since $T'\le T$ and the functions $L(\cdot)$ and $L_\sigma(\cdot)$ (for fixed $\sigma$) are nondecreasing, we have $L(t)\le L(T)$ and $L_\sigma(T')\le L_\sigma(T)$
for $t\in[0,T']$; hence all constants below may be taken with $T$ in place
of $T'$, and they do not depend on $T'$.
From $qh=r-\Psi_1u$ and $\tilde q\tilde h=\tilde r-\Psi_1\tilde u$ we get
\begin{equation}\label{eqeqeq4.17} 
q-\tilde q=\frac{(r-\tilde r)-\Psi_1w-\tilde q\,(h-\tilde h)}{h},
\end{equation}
so that, for every $t\in[0,T']$,
$$
|q(t)-\tilde q(t)|\le h_0^{-1}\bigl(\|r-\tilde r\|_{C[0,T']}
+c_\Psi\,\eta(t)+\bar Q\,\|h-\tilde h\|_{C[0,T']}\bigr),
$$
where $r-\tilde r=\Psi(F-\tilde F)-D_t^{(k)}(h-\tilde h)$ and, by (\ref{eq:Psi-bound}),
$\|r-\tilde r\|_{C[0,T']}\le\lambda_1^{-1}c_\Psi|F-\tilde F|_{\gamma,T'}
+\|D_t^{(k)}(h-\tilde h)\|_{C[0,T']}$.
Next, $w=\cS(\cdot)(\varphi-\tilde\varphi)+\cG*(F-\tilde F)
-\cG*\bigl(qw+(q-\tilde q)\tilde u\bigr)$, and Lemma ~\ref{lem:SGop} together with the
last bound yields $\eta(t)\le a+b\,(l*\eta)(t)$ on $[0,T']$ with
\[
a=\|\varphi-\tilde\varphi\|_\gamma+L(T)|F-\tilde F|_{\gamma,T'}
+\frac{L(T)\bar M}{h_0}\bigl(\|r-\tilde r\|_{C[0,T']}
+\bar Q\|h-\tilde h\|_{C[0,T']}\bigr),\,\,
b=\bar Q+\frac{c_\Psi\bar M}{h_0}.
\]
Choose $\sigma\ge0$ with $b\,L_\sigma(T)\le\frac12$; then
$b\,L_\sigma(T')\le\frac12$, and Lemma~\ref{lem:gronwall}  on $[0,T']$ gives
$\eta(t)\le2a\,e^{\sigma T'}\le2a\,e^{\sigma T}$.
Inserting this into the bound for $|q-\tilde q|$ we obtain \eqref{eq:stab}, where
$C_{st}$ depends only on $\bar M,\bar Q,h_0,c_\Psi,\lambda_1,L(T)$ and on
$\sigma$, i.e. on $b$, $T$ and the kernel $l$.
\end{proof}

\begin{remark}\label{rem:h0}
For the local result (i) the condition $|h|\ge h_0$ on $[0,T]$ may be replaced by $h(0)\ne0$, i.e. $\Psi\varphi\ne0$: by continuity $|h(t)|\ge|h(0)|/2$ on some $[0,T_1]$, and Theorem~\ref{thm:main} applies with $T$ replaced by $T_1$.
\end{remark}
\begin{remark}\label{rem:loss}
Estimate (\ref{eq:stab}) contains $\|D_t^{(k)}(h-\tilde h)\|_C$ and not only $\|h-\tilde h\|_C$: the data are measured in the norm $\|h\|_C+\|D_t^{(k)}h\|_C$, which is stronger than the norm of $C[0,T]$ (for $k=\delta$ it is the $C^1$-norm). This loss of regularity is unavoidable, since by (\ref{eq:Lambda}) the coefficient $q$ depends on $h$ through
$D_t^{(k)}h$; a perturbation of $h$ that is small in $C[0,T]$ but has a large $D_t^{(k)}$-derivative may change $q$ by an $O(1)$ amount. Thus the inverse problem is ill-posed with respect to the $C[0,T]$-norm of the data, as is the case for the classical heat equation. This is the reason why a regularized minimization is used for noisy data in Section \ref{sec:numerics8}.
\end{remark}

\section{Pointwise observation}\label{sec:numerics5}

In this section $\partial\Omega\in C^\infty$ and $x_0\in\Omega$. We use the following standard facts: for $s\ge0$, $D(A^s)$ is continuously embedded in $H^{2s}(\Omega)$ with $\|v\|_{H^{2s}(\Omega)}\le C\|v\|_s$ \cite{Fujiwara1967,Thomee2006}, and $H^{2s}(\Omega)\hookrightarrow C(\overline\Omega)$ for $2s>d/2$ \cite{AdamsFournier2003}.

\begin{lemma}\label{lem:pointeval}
Let $s>d/4$. Then $D(A^s)\hookrightarrow C(\overline\Omega)$,
\[
\sum_{n=1}^\infty\lambda_n^{-2s}X_n(x_0)^2=\sup_{\|v\|_s\le1}|v(x_0)|^2<\infty,\qquad\text{and}\qquad v(x_0)=\sum_{n=1}^\infty v_nX_n(x_0)\quad\text{for }v\in D(A^s).
\]
\end{lemma}

\begin{proof} We prove Lemma \ref{lem:pointeval}, i.e., we show that the function $v(x_0)$ is continuous and bounded in the space $D(A^s)$.
 By the condition  $s>d/4$ in Lemma \ref{lem:pointeval}, the Sobolev embedding  $H^{2s}(\Omega)\hookrightarrow C(\overline\Omega)$ holds and hence, for any $v\in D (A^s) $, we have
$$
|v(x_0)|\le \|v\|_{C(\overline\Omega)}\le C\|v\|_s.
$$
In particular, the point $x_0 \in \Omega \subset \overline{\Omega}$ yields a well-defined linear functional $\ell(v) := v(x_0), \qquad v \in D(A^s),$ and one obtains
$$
|\ell(v)| = |v(x_0)| \le \|v\|_{C(\overline{\Omega})} \le C \|v\|_s.
$$
Consequently, $\ell$ is a bounded linear functional on the Hilbert space $D(A^s)$.

Now we denote $e_n:=\lambda_n^{-s}X_n$. Then
$A^s e_n = \lambda_n^{-s} A^s X_n = \lambda_n^{-s} \lambda_n^s X_n = X_n$, therefore
$\langle e_m,e_n\rangle_s=\langle A^se_m,A^se_n\rangle_{L^2}
=\langle X_m,X_n\rangle_{L^2}=\delta_{mn}$, i.e. $\{e_n\}_{n\ge1}$ is an
orthonormal system in $D(A^s)$. To prove its completeness, let
$v\in D(A^s)$ with $\langle v,e_n\rangle_s=0$ for all $n\in\mathbb N$. Then
\[
0 = \langle v, e_n \rangle_s = \lambda_n^{-s} \langle A^s v, A^s X_n \rangle_{L^2} = \lambda_n^{-s} \lambda_n^s \langle A^s v, X_n \rangle_{L^2} = \langle A^s v, X_n \rangle_{L^2},\,\, n\in\mathbb N,
\]
so $A^sv\in L^2(\Omega)$ is orthogonal to all $X_n$. By the completeness of
$\{X_n\}$ in $L^2(\Omega)$, $A^sv=0$, and since $A^s$ is injective, $v=0$.
Consequently, $\{e_n\}_{n\ge1}$ is an orthonormal basis of $D(A^s)$.

Since $\ell$ is a bounded linear functional, the Riesz theorem yields a unique $g\in D(A^s)$ with $\ell(v)=\langle v,g\rangle_s$ and $\|\ell\|=\|g\|_s$.  Using the orthonormal basis $\{e_n\}$ and Parseval's identity, we obtain
$$
\|\ell\|^2=\|g\|_s^2=\sum_{n=1}^{\infty}|\langle g,e_n\rangle_s|^2
=\sum_{n=1}^{\infty}\ell(e_n)^2
=\sum_{n=1}^{\infty}\lambda_n^{-2s}X_n(x_0)^2,
$$
On the other hand, by the definition of the norm $\|\ell\|=\sup_{\|v\|_s\le 1}|v (x_0) |$, we have
$$
\sum_{n=1}^{\infty}\lambda_n^{-2s}X_n(x_0)^2
=\sup_{\|v\|_s\le 1}|v(x_0)|^2<\infty.
$$
 
Using the basis $\{e_n\}_{n\ge 1}$, we expand $v\in D(A^s)$
$$
\langle v,e_n\rangle_s=\lambda_n^{-s}\langle A^sv,A^sX_n\rangle_{L^2}
=\lambda_n^s\langle v,X_n\rangle_{L^2}=\lambda_n^s v_n.
$$
We write the linear and continuous functional $\ell$ as follows
$$
\ell(v)=\sum_{n=1}^{\infty}\langle v,e_n\rangle_s\,\ell(e_n)
=\sum_{n=1}^{\infty}\lambda_n^s v_n\cdot\lambda_n^{-s}X_n(x_0)
=\sum_{n=1}^{\infty}v_nX_n(x_0).
$$
Using the Cauchy-Schwarz inequality in the above series, we obtain an absolute convergence of the series
$$
\sum_{n=1}^{\infty}|v_nX_n(x_0)|\le \left(\sum_{n=1}^{\infty}\lambda_n^{-2s}X_n(x_0)^2\right)^{1/2}\|v\|_s <\infty.
$$ 
Lemma \ref{lem:pointeval} is proved. 
\end{proof} 

Let $\gamma>1+d/4$ and $\psi_n=X_n(x_0)$. Lemma~\ref{lem:pointeval} with $s=\gamma-1$ shows that \eqref{eq:cPsi} holds with $c_\Psi=\sup_{\|v\|_{\gamma-1}\le1}|v(x_0)|$. Moreover, for $v\in D(A^\gamma)$ we have $v,Av\in C(\overline\Omega)$ and, by Lemma~\ref{lem:pointeval},
\[
\Psi v=v(x_0),\qquad \Psi_1v=\sum_n\lambda_nv_nX_n(x_0)=(Av)(x_0)=-\Delta v(x_0).
\]
Thus (IP) coincides with IP1, and Lemma~\ref{lem:reduction} gives the explicit expression of the coefficient through the solution.

\begin{theorem}\label{thm:point}
Let $\partial\Omega\in C^\infty$, $x_0\in\Omega$, $\gamma>1+d/4$, let $k$ satisfy \eqref{K}, and let
\begin{enumerate}[label=(\alph*)]
\item $\varphi\in D(A^\gamma)$, $F\in C([0,T];D(A^\gamma))$;
\item $h\in C[0,T]$, $k*(h-h(0))\in C^1[0,T]$, $h(0)=\varphi(x_0)$ and
$|h(t)|\ge h_0>0$ on $[0,T]$.
\end{enumerate}
Then the assertions of Theorem~\ref{thm:main} hold for IP1. The solution satisfies $u\in C([0,T^*];D(A^\gamma))$, $\Delta u\in C(\overline\Omega\times[0,T^*])$, and
\begin{equation}\label{eq:q-point}
q(t)=\frac{F(x_0,t)+\Delta u(x_0,t)-\Dk h(t)}{h(t)},\qquad 0\le t\le T^*.
\end{equation}
\end{theorem}

\begin{proof} According to the considerations preceding the theorem, condition (H2) is satisfied and the general problem (IP) coincides with IP1, that is, the observation functional $\Psi$ is chosen as a point observation functional: for every continuous $v$, $\Psi v = v(x_0)$, and in particular $\Psi \varphi = \varphi(x_0)$.

The condition (a) in Theorem \ref{thm:point} directly gives the condition (H3): $\varphi \in D (A^\gamma) $ and $F \in C ([0,T]; D (A^\gamma)) $. Condition (b) is exactly (H4) with $\Psi\varphi=\varphi(x_0)$; in particular
$D_t^{(k)}h=\frac{d}{dt}\bigl(k*(h-h(0))\bigr)\in C[0,T]$. Indeed, the equality $h(0)=\varphi(x_0)=\Psi\varphi$ is the compatibility condition of (H4), and $|h(t)|\ge h_0>0$ is its nondegeneracy condition. Thus (H4) is fully satisfied. Therefore, all conditions for applying Theorem \ref{thm:main} are satisfied. From this, we obtain the following: there exists some $T^* \in (0, T]$ such that the pair $(u, q)$ exists as a unique solution on $[0, T^*]$, with $q \in C[0, T^*]$, $u \in C([0, T^*]; D(A^\gamma))$, and Lipschitz stability holds with respect to data $q$.

Now, using the condition $u \in C ([0,T^*];D (A^\gamma)) $, we show that $\Delta u$ is continuous in space and time. Since $u (t) \in D (A^\gamma) $ for any $t \in [0,T^*]$, $A^\gamma u (t) $ is defined and continuous.
For the domain of the operator $A$, the embedding $D(A^\gamma) \subset D(A^{\gamma-1})$ holds, so that $A$ is a bounded operator mapping $D(A^\gamma)$ continuously into $D(A^{\gamma-1})$. Hence, $Au \in C([0,T^*]; D(A^{\gamma-1})).$

From the condition $\gamma > 1 + d/4$ assumed in Theorem \ref{thm:point}, it follows that $\gamma - 1 > d/4$. By the point-evaluation  Lemma \ref{lem:pointeval}, whenever $\gamma - 1 > d/4$, the continuous embedding $D(A^{\gamma-1}) \hookrightarrow C(\overline{\Omega})$
holds. The continuity of this Sobolev embedding together with $Au \in C([0,T^*]; D(A^{\gamma-1}))$ immediately yields $Au \in C([0,T^*]; C(\overline{\Omega})) = C(\overline{\Omega} \times [0,T^*]).$

According to the problem formulation, the operator $-\Delta$ with Dirichlet boundary conditions is taken as the operator $A$, that is, $Au = -\Delta u$. Thus, $\Delta u = -Au \in C(\overline{\Omega} \times [0,T^*]).$ This proves the property $\Delta u \in C (\overline{\Omega} \times [0,T^*]) $ that is required in the theorem. In particular, for $x_0 \in \Omega$, $\Delta u (x_0, \cdot) \in C[0,T^*]$ holds. Similarly, the embedding $F \in C ([0,T]; D (A^\gamma)) \hookrightarrow C ([0,T]; C (\overline{\Omega}))$ implies that $F (x_0, \cdot) \in C[0,T^*]$.  Consequently, the expressions under consideration are well-defined.

Now we obtain the formula for $q$. For this, we use Lemma \ref{lem:reduction} from Section 4.
In this lemma, an expression of the form $q = \Lambda[u]$ is obtained, where the operator $\Lambda$ is defined by the functions given in the additional condition. The functions specified in the additional condition in our case, the IP1 problem, are defined as follows: $\Psi F(t) = F(x_0, t)$, since $\Psi$ is a point-evaluation;  $\Psi_1 u(t) = -\Delta u(x_0, t)$, where the functional $\Psi_1$ is taken as the evaluation of the operator $-\Delta$ at the point $x_0$ (which matches the general definition of $\Psi_1$ in the reduction lemma). Furthermore, the overdetermination condition $u(x_0,t) = h(t)$ in IP1 yields $D_t^{(k)} u(x_0,t) = D_t^{(k)} h(t)$, where $D_t^{(k)}h=\frac{d}{dt}\bigl(k*(h-h(0))\bigr)\in C[0,T]$ is well defined
by condition (b), i.e. by (H4).
We write the original equation at the point $x = x_0$
$$
D_t^{(k)}u(x_0, t) - \Delta u(x_0, t) + q(t)\, u(x_0, t) = F(x_0, t).
$$
Using $u(x_0, t) = h(t)$ and $D_t^{(k)}u(x_0, t) = D_t^{(k)}h(t)$, we solve for $q(t)$
$$
q(t)\, h(t) = F(x_0, t) + \Delta u(x_0, t) - D_t^{(k)}h(t).
$$  
From the above equality and the condition $|h (t)| \ge h_0 > 0$, we obtain \eqref{eq:q-point} in Theorem \ref{thm:point}. 
\end{proof}

\begin{remark}\label{rem:H4}
(a) For $h\in C[0,T]$ the condition $k*(h-h(0))\in C^1[0,T]$ holds if and
only if
\[
h=h(0)+l*g\quad\text{for some } g\in C[0,T],
\]
and then $g=D_t^{(k)}h$. Indeed, if $h-h(0)=l*g$, then by (\ref{eq:sonine})
$k*(h-h(0))=(k*l)*g=1*g\in C^1[0,T]$. Conversely, if $k*(h-h(0))\in C^1[0,T]$,
put $g=D_t^{(k)}h$; since $\bigl(k*(h-h(0))\bigr)(0)=0$, we have
$k*(h-h(0))=1*g$, and convolving with $l$ gives $1*(h-h(0))=1*(l*g)$, whence
$h-h(0)=l*g$ after differentiation.

(b) The condition $h\in C^1[0,T]$ is sufficient (Remark \ref{rem2.3}), but it is not
natural for subdiffusion. If $k_0=0$ and $h\in C^1[0,T]$, then
$D_t^{(k)}h(0)=(k_1*h')(0)=0$, and equation (\ref{eq:main}) at $(x_0,0)$ imposes the
additional compatibility condition
$F(x_0,0)+\Delta\varphi(x_0)-q(0)\varphi(x_0)=0$, which fails in general.
Typical traces behave like $h(0)+c_1t^{\alpha}+c_2t^{2\alpha}+\dots$ near
$t=0$ (cf. Remark \ref{rem:def}(b)); for instance, for $\varphi=X_1$, $F=0$ and
$q\equiv q_0$ we have $h(t)=X_1(x_0)\,S(t;\lambda_1+q_0)$, which is not in
$C^1[0,T]$ for the Caputo kernel, but satisfies (H4) with
$D_t^{(k)}h=-(\lambda_1+q_0)h$. For the Caputo derivative, (a) means
$h=h(0)+I^\alpha g$ with $g\in C[0,T]$, where $I^\alpha$ is the
Riemann--Liouville integral.
\end{remark}

\begin{remark}\label{rem:d3}
For $d\le3$ one may take $\gamma=2$; then $D(A^2)=\{v\in H^4(\Omega):v=\Delta v=0\text{ on }\partial\Omega\}$, so the assumptions read $\varphi\in H^4(\Omega)$, $\varphi=\Delta\varphi=0$ on $\partial\Omega$, and similarly for $F(\cdot,t)$. The loss of regularity in \eqref{eq:stab} (the data $h$ enter through $\Dk h$) is the same as for the classical heat equation, where $h'$ appears.
\end{remark}

\section{Integral observation}\label{sec:integral6}

Let $\gamma\in[0,1]$ and $\omega\in D(A^{1-\gamma})$, and set $\psi_n=\omega_n=\langle\omega,X_n\rangle$. Then \eqref{eq:cPsi} holds with $c_\Psi=\|A^{1-\gamma}\omega\|_{L^2(\Omega)}$, and for $v\in D(A^\gamma)$
\[
\Psi v=\int_\Omega\omega v\dd x,\qquad \Psi_1v=\sum_n\lambda_n\omega_nv_n=\langle A^\gamma v,A^{1-\gamma}\omega\rangle.
\]
Two cases are of particular interest:
\begin{itemize}
\item $\gamma=0$, $\omega\in H^2(\Omega)\cap H^1_0(\Omega)$: $\Psi_1v=\langle v,A\omega\rangle=-\int_\Omega v\,\Delta\omega\dd x$;
\item $\gamma=\frac12$, $\omega\in H^1_0(\Omega)$: $\Psi_1v=\int_\Omega\nabla v\cdot\nabla\omega\dd x$ for $v\in H^1_0(\Omega)$.
\end{itemize}

\begin{theorem}\label{thm:int}
Let $k$ satisfy \eqref{K}, $\omega\in H^2(\Omega)\cap H^1_0(\Omega)$, and let
\begin{enumerate}[label=(\alph*)]
\item $\varphi\in L^2(\Omega)$, $F\in C([0,T];L^2(\Omega))$;
\item $h\in C[0,T]$, $k*(h-h(0))\in C^1[0,T]$,
$h(0)=\int_\Omega\omega\varphi\,dx$ and $|h(t)|\ge h_0>0$ on $[0,T]$.
\end{enumerate}
Then the assertions of Theorem~\ref{thm:main} hold for IP2 with $\gamma=0$ and $c_\Psi=\|\Delta\omega\|_{L^2(\Omega)}$; the solution satisfies $u\in C([0,T^*];L^2(\Omega))$ and
\begin{equation}\label{eq:q-int}
q(t)=\frac{1}{h(t)}\Bigl(\int_\Omega F(x,t)\omega(x)\dd x+\int_\Omega u(x,t)\,\Delta\omega(x)\dd x-\Dk h(t)\Bigr).
\end{equation}
If $\omega\in H^1_0(\Omega)$ only, the same holds with $\gamma=\frac12$, $\varphi\in H^1_0(\Omega)$, $F\in C([0,T];H^1_0(\Omega))$ and $\int_\Omega u\,\Delta\omega\dd x$ replaced by $-\int_\Omega\nabla u\cdot\nabla\omega\dd x$.
\end{theorem}

\begin{proof}
Let $\gamma=0$ and $\psi_n=\omega_n=\langle\omega,X_n\rangle$. Since $\omega\in H^2(\Omega)\cap H^1_0(\Omega)=D(A)$, Parseval's identity gives
\[
\sum_{n=1}^\infty\lambda_n^2\omega_n^2=\|A\omega\|_{L^2(\Omega)}^2=\|\Delta\omega\|_{L^2(\Omega)}^2<\infty,
\]
so (H2) holds with $c_\Psi=\|\Delta\omega\|_{L^2(\Omega)}$. For $v\in L^2(\Omega)=D(A^0)$, again by Parseval's identity,
\[
\Psi v=\sum_n\omega_nv_n=\int_\Omega\omega v\dd x,\qquad \Psi_1v=\sum_n\lambda_n\omega_nv_n=\langle v,A\omega\rangle=-\int_\Omega v\,\Delta\omega\dd x.
\]
Hence condition \eqref{eq:obs-abs} is exactly \eqref{eq:obs-int}, and (IP) coincides with IP2. Assumption (a) is (H3) with $\gamma=0$, since $Y_0(T)=C([0,T];L^2(\Omega))$.
Assumption (b) is (H4), since $h(0)=\int_\Omega\omega\varphi\dd x=\Psi\varphi$;
in particular $\Dk h=\frac{d}{dt}\bigl(k*(h-h(0))\bigr)\in C[0,T]$. Thus Theorem~\ref{thm:main} applies, and by Lemma~\ref{lem:reduction}
\[
q(t)=\Lambda[u](t)=\frac{\Psi F(t)-\Dk h(t)-\Psi_1u(t)}{h(t)},
\]
which is \eqref{eq:q-int}.

If $\omega\in H^1_0(\Omega)$ only, take $\gamma=\frac12$. Since $D(A^{1/2})=H^1_0(\Omega)$ and $\|A^{1/2}v\|_{L^2(\Omega)}=\|\nabla v\|_{L^2(\Omega)}$ (the form domain of the Dirichlet Laplacian), we get $\sum_n\lambda_n\omega_n^2=\|\nabla\omega\|_{L^2(\Omega)}^2$, i.e. (H2) holds with $c_\Psi=\|\nabla\omega\|_{L^2(\Omega)}$, and for $v\in H^1_0(\Omega)$
\[
\Psi_1v=\sum_n\lambda_n\omega_nv_n=\langle A^{1/2}v,A^{1/2}\omega\rangle=\int_\Omega\nabla v\cdot\nabla\omega\dd x.
\]
By the Poincar\'e inequality, $\|\cdot\|_{1/2}$ is equivalent to the $H^1(\Omega)$-norm on $H^1_0(\Omega)$, so $Y_{1/2}(T)=C([0,T];H^1_0(\Omega))$, and the assumptions $\varphi\in H^1_0(\Omega)$, $F\in C([0,T];H^1_0(\Omega))$ are (H3). The rest of the argument is the same, with $\int_\Omega u\,\Delta\omega\dd x$ replaced by $-\int_\Omega\nabla u\cdot\nabla\omega\dd x$.
\end{proof}

\begin{remark}\label{rem:boundary}
In Theorem~\ref{thm:int} no smoothness of $\partial\Omega$ is needed beyond that ensuring $D(A)=H^2(\Omega)\cap H^1_0(\Omega)$ (for instance, $\partial\Omega\in C^{1,1}$ or $\Omega$ convex); for $\omega\in H^1_0(\Omega)$ and $\gamma=\frac12$ no smoothness of $\partial\Omega$ is needed at all.
\end{remark}

\begin{proposition}\label{prop:weightL2}
Let $\partial\Omega$ be such that $D(A) = H^2(\Omega)\cap H_0^1(\Omega)$, let $k$ satisfy (K), $\omega \in L^2(\Omega)$, and let
\begin{itemize}
  \item[(a)] $\varphi \in H^2(\Omega)\cap H_0^1(\Omega)$, $F \in C([0,T]; H^2(\Omega)\cap H_0^1(\Omega))$;
  \item[(b)] $h \in C[0,T]$, $k*(h-h(0)) \in C^1[0,T]$, $h(0) = \int_\Omega \omega\varphi\,dx$ and $|h(t)| \ge h_0 > 0$ on $[0,T]$.
\end{itemize}
Then the assertions of Theorem~\ref{thm:main} hold for IP2 with $\gamma = 1$ and $c_\Psi = \|\omega\|_{L^2(\Omega)}$; the solution satisfies $u \in C([0,T^*]; H^2(\Omega)\cap H_0^1(\Omega))$ and
\begin{equation}\label{eq:q_weightL2}
q(t) = \frac{1}{h(t)}\left(\int_\Omega F(x,t)\,\omega(x)\,dx + \int_\Omega \omega(x)\,\Delta u(x,t)\,dx - D_t^{(k)}h(t)\right).
\end{equation}
\end{proposition}
\begin{proof}
Take $\gamma = 1$ and $\psi_n = \omega_n = \langle \omega, X_n\rangle$. By Parseval's identity
\[
\sum_{n=1}^\infty \lambda_n^{2-2\gamma}\psi_n^2 = \sum_{n=1}^\infty \omega_n^2 = \|\omega\|_{L^2(\Omega)}^2 < \infty,
\]
so (H2) holds with $c_\Psi = \|\omega\|_{L^2(\Omega)}$. For $v \in D(A)$, again by Parseval's identity,
\[
\Psi v = \sum_{n=1}^\infty \omega_n v_n = \int_\Omega \omega v\,dx, \qquad
\Psi_1 v = \sum_{n=1}^\infty \lambda_n \omega_n v_n = \langle Av, \omega\rangle = -\int_\Omega \omega\,\Delta v\,dx.
\]
Hence (IP) coincides with IP2. Assumption (a) is (H3) with $\gamma = 1$, and (b) is (H4). Theorem~\ref{thm:main} applies, and \eqref{eq:q_weightL2} is the identity $q = \Lambda[u]$ of Lemma~\ref{lem:reduction}.
\end{proof}
\begin{remark}\label{rem:total_heat}
Proposition~\ref{prop:weightL2} covers the weight $\omega \equiv 1$, i.e.\ the observation of the total heat $\int_\Omega u\,dx = h(t)$ used in \cite{MaSun2023}, which is not covered by Theorem~6.1 because $1 \notin H_0^1(\Omega)$. In this case
\[
\int_\Omega \Delta u\,dx = \int_{\partial\Omega} \frac{\partial u}{\partial\nu}\,dS
\]
is the total flux through the boundary. Thus the regularity required of $\varphi$ and $F$ increases as the regularity of the weight decreases: $\gamma = 0$ for $\omega \in H^2(\Omega)\cap H_0^1(\Omega)$, $\gamma = \frac12$ for $\omega \in H_0^1(\Omega)$, and $\gamma = 1$ for $\omega \in L^2(\Omega)$.
\end{remark}

\begin{corollary}[explicit formula]\label{cor:explicit}
Let the assumptions of Theorem \ref{thm:int} hold with $\omega=X_1$, the first eigenfunction. Then $\Psi_1u=\lambda_1\Psi u=\lambda_1h$, the inverse problem decouples, and
\[
q(t)=\frac{1}{h(t)}\Bigl(\int_\Omega F(x,t)X_1(x)\dd x-\lambda_1h(t)-\Dk h(t)\Bigr),\qquad 0\le t\le T.
\]
In this case IP2 has a unique solution on the whole interval $[0,T]$: $q$ is given by the formula above and $u$ is the solution of the direct problem from Theorem~\ref{thm:direct}. The same holds for any eigenfunction $\omega=X_m$ with $\lambda_1$ replaced by $\lambda_m$.
\end{corollary}

\begin{proof}
For $\omega=X_m$ we have $\psi_n=\delta_{nm}$, hence $\Psi_1v=\lambda_mv_m=\lambda_m\Psi v$. By Lemma~\ref{lem:reduction}, any solution has $q=(r-\lambda_mh)/h$, which is a given continuous function. Conversely, with this $q$, let $u$ be the solution of the direct problem given by Theorem~\ref{thm:direct}; then Lemma~\ref{lem:reduction} (sufficiency part) shows $\Psi u=h$.
\end{proof}

\begin{remark}\label{rem:X1}
Since $X_1>0$ in $\Omega$, the choice $\omega=X_1$ corresponds to a physically natural nonnegative weight. If $\varphi\ge0$, $\varphi\not\equiv0$, then $h(0)=\int_\Omega\varphi X_1\dd x>0$, and by Remark~\ref{rem:h0} the condition $|h|\ge h_0$ is automatically satisfied on a short interval.
\end{remark}

\section{Examples of kernels and explicit existence times}\label{sec:examples7}

\subsection{A characterization of the class (K)}
The following elementary facts allow one to check \eqref{K} for concrete kernels.

\begin{lemma}\label{lem:SFprops}
\begin{enumerate}[label=(\alph*)]
\item $s^{-\beta}\in\SF$ for $\beta\in[0,1]$.
\item $\SF$ is a convex cone. If $\mu\ge0$ is a finite Borel measure on $[0,1]$, then $s\mapsto\int_{[0,1]}s^{-\beta}\mu(\dd\beta)$ belongs to $\SF$.
\item If $f\in\SF$ and $\chi\ge0$, then $f(\cdot+\chi)\in\SF$.
\item If $m\in L^1_{\rm loc}[0,\infty)$ is completely monotone, then $\hat m\in\SF$ and $\lim_{s\to\infty}s\hat m(s)=m(0+)\in(0,+\infty]$ (unless $m\equiv0$).
\end{enumerate}
\end{lemma}

\begin{proof} 
(a)  In \eqref{eq:SF}, the boundary cases $\beta=0$ and $\beta=1$ correspond to $(a,b,\sigma)=(0,1,0)$ and $(a,b,\sigma)=(1,0,0)$, respectively.

Let $\beta\in(0,1)$. For $z>0$ and $s>0$ the substitution
$t\mapsto t/s$ in Euler's integral gives $\int_0^\infty t^{z-1}e^{-st}\,\dd t=\Gamma(z)s^{-z}$. Applying this identity with $z=1-\beta$ in the form $t^{\beta-1}=\Gamma(1-\beta)^{-1}\int_0^\infty\tau^{-\beta}e^{-\tau t}\,\dd\tau$, we obtain by Tonelli's theorem
$$
s^{-\beta}=\frac{1}{\Gamma(\beta)}\int_0^\infty t^{\beta-1}e^{-st}\,\dd t=\frac{1}{\Gamma(\beta)\Gamma(1-\beta)}\int_0^\infty\tau^{-\beta}
\int_0^\infty e^{-(s+\tau)t}\,\dd t\,\dd\tau=c_\beta\int_0^\infty\frac{\tau^{-\beta}}{s+\tau}\,\dd\tau,
$$
where $c_\beta:=\big(\Gamma(\beta)\Gamma(1-\beta)\big)^{-1}=\sin(\pi\beta)/\pi>0$
by Euler's reflection formula. Thus $s^{-\beta}$ has the form (2.2) with
$a=b=0$ and $\sigma(\dd\tau)=c_\beta\tau^{-\beta}\dd\tau$.   Since
$$
\int_0^\infty \frac{\sigma(\dd\tau)}{1+\tau} = \frac{\sin\pi\beta}{\pi}\int_0^\infty \frac{\tau^{-\beta}}{1+\tau}\,\dd\tau  = 1,
$$
the integrability requirement in Definition~\ref{def:SF} is fulfilled, and hence $s^{-\beta}\in\SF$ for all $\beta\in[0,1]$.



\emph{(b)} Let $\mu\ge0$ be a finite Borel measure on $[0,1]$ and set
$F(s):=\int_{[0,1]}s^{-\beta}\mu(\dd\beta)$, $s>0$. Since
$0<s^{-\beta}\le\max\{1,s^{-1}\}$ for $\beta\in[0,1]$, the function $F$ is
well defined and finite. By (a), for every $\beta\in[0,1]$,
\begin{equation}\label{eq:SF-beta}
  s^{-\beta}=\frac{a_\beta}{s}+b_\beta+\int_{(0,\infty)}\frac{\sigma_\beta(\dd\tau)}{s+\tau},
  \qquad s>0,
\end{equation}
where $(a_\beta,b_\beta,\sigma_\beta)=(0,1,0)$ for $\beta=0$,
$(a_\beta,b_\beta,\sigma_\beta)=(1,0,0)$ for $\beta=1$, and
$a_\beta=b_\beta=0$, $\sigma_\beta(\dd\tau)=c_\beta\tau^{-\beta}\dd\tau$ with
$c_\beta=\sin(\pi\beta)/\pi$ for $\beta\in(0,1)$. Evaluating
\eqref{eq:SF-beta} at $s=1$ gives
\begin{equation}\label{eq:SF-beta-one}
  a_\beta+b_\beta+\int_{(0,\infty)}\frac{\sigma_\beta(\dd\tau)}{1+\tau}=1,
  \qquad\beta\in[0,1].
\end{equation}

We integrate \eqref{eq:SF-beta} with respect to $\mu$. To this end, define
\begin{gather*}
  a:=\int_{[0,1]}a_\beta\,\mu(\dd\beta)=\mu(\{1\}),\,\,
  b:=\int_{[0,1]}b_\beta\,\mu(\dd\beta)=\mu(\{0\}),\,\,
  \sigma(B):=\int_{[0,1]}\sigma_\beta(B)\,\mu(\dd\beta)
\end{gather*}
for Borel sets $B\subset(0,\infty)$. For $\beta\in(0,1)$ we have
$\sigma_\beta(B)=c_\beta\int_B\tau^{-\beta}\dd\tau$, so
$\beta\mapsto\sigma_\beta(B)$ is measurable by Tonelli's theorem, and
$\sigma_0=\sigma_1=0$. Countable additivity of $\sigma$ follows from that of
each $\sigma_\beta$ by the monotone convergence theorem; hence $\sigma$ is a
Borel measure on $(0,\infty)$. Moreover, for every measurable
$g\colon(0,\infty)\to[0,\infty]$,
\begin{equation}\label{eq:mixture}
  \int_{(0,\infty)}g\,\dd\sigma
  =\int_{[0,1]}\Big(\int_{(0,\infty)}g\,\dd\sigma_\beta\Big)\mu(\dd\beta).
\end{equation}

Indeed, \eqref{eq:mixture} holds for indicator functions by the definition of
$\sigma$, extends to nonnegative simple functions by linearity, and to
arbitrary nonnegative measurable $g$ by approximation from below and the
monotone convergence theorem (applied on both sides). Since all terms in
\eqref{eq:SF-beta} are nonnegative, integrating \eqref{eq:SF-beta} against
$\mu$ and applying \eqref{eq:mixture} with $g(\tau)=(s+\tau)^{-1}$ yields
\[
  F(s)=\frac{a}{s}+b+\int_{(0,\infty)}\frac{\sigma(\dd\tau)}{s+\tau},
  \qquad s>0,
\]
that is, $F$ is of the form \eqref{eq:SF} with $a,b\ge0$. Finally, applying
\eqref{eq:mixture} with $g(\tau)=(1+\tau)^{-1}$ and integrating
\eqref{eq:SF-beta-one} against $\mu$, we obtain
\[
  a+b+\int_{(0,\infty)}\frac{\sigma(\dd\tau)}{1+\tau}=\mu([0,1])<\infty .
\]
In particular, $\sigma$ satisfies the integrability condition of
Definition~\ref{def:SF}, and therefore $F\in\SF$.


\smallskip
(c) Let $f\in\SF$ be given by \eqref{eq:SF}, that is, $f(s)=\frac{a}{s}+b+\int_0^\infty\frac{\sigma(\dd\tau)}{s+\tau},\, s>0,$
with $a,b\ge0$ and a Borel measure $\sigma$ on $(0,\infty)$ satisfying
$\int_0^\infty(1+\tau)^{-1}\sigma(\dd\tau)<\infty$. For $\chi=0$ there is nothing to prove, so let $\chi>0$. For every $s>0$ we have $s+\chi>0$, and hence
\begin{equation}\label{eq:shift7.4}
f(s+\chi)=\frac{a}{s+\chi}+b+\int_0^\infty\frac{\sigma(\dd\tau)}{s+\chi+\tau},
\qquad s>0.
\end{equation}
We now show that each term on the right-hand side of \eqref{eq:shift7.4} has the
form required by \eqref{eq:SF}.

Since $\chi>0$, the Dirac measure
$\delta_\chi$ is a Borel measure on $(0,\infty)$. Setting
$\sigma_\chi:=a\,\delta_\chi$, we obtain
$$
\frac{a}{s+\chi}=\int_0^\infty\frac{\sigma_\chi( d\tau)}{s+\tau}.
$$

After the shift, the pole of $a/s$ at the origin moves to $s=-\chi$, so this
term is no longer of the form $a/s$ but belongs to the integral part of
\eqref{eq:SF}.  

Let $\sigma^\chi$ be the image of $\sigma$ under the
translation $T_\chi(\tau):=\tau+\chi$, i.e.
$$
\sigma^\chi(E):=\sigma\big(T_\chi^{-1}(E)\big)=\sigma\big(\{\tau>0:\ \tau+\chi\in E\}\big)
$$
for Borel sets $E\subset(0,\infty)$. Then $\sigma^\chi$ is a Borel measure on
$(0,\infty)$ that is concentrated on $(\chi,\infty)$. By the change-of-variables
formula for image measures, applied to the nonnegative Borel function
$\eta\mapsto(s+\eta)^{-1}$,
$$
\int_0^\infty\frac{\sigma(\dd\tau)}{s+\chi+\tau}
=\int_0^\infty\frac{\sigma(\dd\tau)}{s+T_\chi(\tau)}
=\int_0^\infty\frac{\sigma^\chi(\dd\eta)}{s+\eta}.
$$
Substituting both identities into \eqref{eq:shift7.4}, we get
$$
f(s+\chi)=\frac{\tilde a}{s}+\tilde b+\int_0^\infty\frac{\tilde\sigma(\dd\tau)}{s+\tau},
\qquad s>0,
$$
where $\tilde a:=0,\,\, \tilde b:=b\ge0,\,\, \tilde\sigma:=a\,\delta_\chi+\sigma^\chi.$
The measure $\tilde\sigma$ is a nonnegative Borel measure on $(0,\infty)$, and it
satisfies the integrability condition of Definition~\ref{def:SF}: since
$1+\chi+\tau\ge1+\tau$,
$$
\int_0^\infty\frac{\tilde\sigma(\dd\eta)}{1+\eta}
=\frac{a}{1+\chi}+\int_0^\infty\frac{\sigma(\dd\tau)}{1+\chi+\tau}
\le a+\int_0^\infty\frac{\sigma(\dd\tau)}{1+\tau}<\infty.
$$
Finally, $f(s+\chi)\ge0$ on $(0,\infty)$ since $f\ge0$; therefore $f(s+\chi)\in\SF$.


(d)  By Bernstein's theorem, there exists a unique nonnegative Borel measure $\sigma$ on $[0,\infty)$ such that 
\begin{equation}\label{eqthth7.5}
m(t)=\int_{[0,\infty)}e^{-\tau t}\,\sigma(\dd\tau),\, t>0.
\end{equation} 

In particular, the integral $\int_{[0,\infty)}e^{-\tau t}\,\sigma(\dd\tau)$ is finite for every $t>0$, and $m(t)\ge\sigma(\{0\})$ for all $t>0$, so $\sigma(\{0\})<\infty$.
Since $m$ is nonnegative and nonincreasing, we have $0\le m(t)\le m(1)$ for $t\ge1$. Together with $m\in L^1_{\rm loc}[0,\infty)$, this shows that $\hat m(s)=\int_0^\infty e^{-st}m(t)\,\dd t$ is finite for every $s>0$. The integrand is nonnegative; hence, substituting \eqref{eqthth7.5} into the function under the integral and reversing the order of integration, we get:
$$
\hat m(s)=\int_{[0,\infty)}\int_0^\infty e^{-(s+\tau)t}\,\dd t\,\sigma(\dd\tau)
=\int_{[0,\infty)}\frac{\sigma(\dd\tau)}{s+\tau}
=\frac{\sigma(\{0\})}{s}+\int_{(0,\infty)}\frac{\sigma(\dd\tau)}{s+\tau},
\,\, s>0.
$$
This is the representation \eqref{eq:SF} with $a:=\sigma(\{0\})\ge0,\, b:=0,$  and the measure $\sigma|_{(0,\infty)}.$
 Applying Tonelli's theorem once more,
\begin{equation}\label{eqthth7.6}
\int_0^1m(t)\,\dd t=\int_{[0,\infty)}\int_0^1e^{-\tau t}\,\dd t\,\sigma(\dd\tau)
=\sigma(\{0\})+\int_{(0,\infty)}\frac{1-e^{-\tau}}{\tau}\,\sigma(\dd\tau).
\end{equation}  

For $\tau>0$ we have the elementary two-sided estimate
$\frac{1}{1+\tau}\le\frac{1-e^{-\tau}}{\tau}\le\frac{2}{1+\tau}.$
The lower bound follows from $e^{\tau}\ge1+\tau$, i.e.\
$1-e^{-\tau}\ge\tau/(1+\tau)$. The upper bound follows from
$1-e^{-\tau}\le\min\{\tau,1\}$ and $\min\{\tau,1\}(1+\tau)\le2\tau$.
By \eqref{eqthth7.6} and the finiteness of $\sigma(\{0\})$,
$\int_0^1m(t)\,\dd t<\infty
\, \Longleftrightarrow\,
\int_{(0,\infty)}\frac{\sigma(\dd\tau)}{1+\tau}<\infty.$
Since $m\in L^1_{\rm loc}[0,\infty)$, the left-hand side is finite. Hence $\sigma|_{(0,\infty)}$ satisfies the integrability condition of
Definition~\ref{def:SF}. As $\hat m\ge0$, we conclude that $\hat m\in\SF$.

Multiplying the above representation of $\hat m$ by $s$, we obtain
$$
s\hat m(s)=\int_{[0,\infty)}\frac{s}{s+\tau}\,\sigma(\dd\tau),\qquad s>0.
$$
For each fixed $\tau\ge0$, the function $s\mapsto s/(s+\tau)$ is nondecreasing, since its derivative $\tau/(s+\tau)^2$ is nonnegative, and it tends to $1$ as $s\to\infty$.By Lebesgue's monotone convergence theorem, $\lim_{s\to\infty}s\hat m(s)=\sigma([0,\infty)).$ On the other hand, $m$ is nonincreasing, so $m(0+)=\lim_{t\downarrow0}m(t)$
exists in $[0,+\infty]$. Since $e^{-\tau t}\uparrow1$ as $t\downarrow0$ for each $\tau\ge0$, a second application of the monotone convergence theorem to \eqref{eqthth7.5} gives $m(0+)=\sigma([0,\infty))$. Therefore
$\lim_{s\to\infty}s\hat m(s)=\sigma([0,\infty))=m(0+).$ Finally, if $m\not\equiv0$, then $\sigma\neq0$ by \eqref{eqthth7.5}, and so
$m(0+)=\sigma([0,\infty))\in (0,+\infty]$.
Lemma \ref{lem:SFprops}  is proved.
\end{proof}

Combining Lemma~\ref{lem:SFprops}(d) with Proposition~\ref{prop:kernel}(a) we obtain a description of \eqref{K} in terms of the kernel itself.

\begin{proposition}\label{prop:Kchar}
The kernel $k$ satisfies \eqref{K} if and only if $k=k_0\delta+k_1$, where $k_0\ge0$, $k_1\in L^1_{\rm loc}[0,\infty)$ is completely monotone, and
\[
k_0>0\qquad\text{or}\qquad k_1(0+)=+\infty .
\]
\end{proposition}
\begin{proof} 
Here $k=k_0\delta+k_1$ is understood as a measure on $[0,\infty)$, where $k_1$
is identified with the absolutely continuous measure with density $k_1$.
Since $\hat\delta(s)=1$, its Laplace transform is
\begin{equation}\label{eq:khat-split}
\hat k(s)=k_0+\hat k_1(s),\,\, s>0,
\,\,\,\,\,\text{and hence}\,\,\,\,
s\hat k(s)=k_0s+s\hat k_1(s),\,\, s>0.
\end{equation}
Let $k_1\in L^1_{\rm loc}[0,\infty)$ be completely monotone. By
Lemma~\ref{lem:SFprops}(d), $\hat k_1\in\SF$ (trivially if $k_1\equiv0$), and
\begin{equation}\label{eq:sk1}
\lim_{s\to\infty}s\hat k_1(s)=k_1(0+)\in[0,+\infty],
\end{equation}
where $k_1(0+)=0$ if and only if $k_1\equiv0$. Moreover,
$s\hat k_1(s)\ge0$ for all $s>0$.

\emph{Necessity.} Assume that $k$ satisfies \eqref{K}. By
Proposition~\ref{prop:kernel}(a), $k=k_0\delta+k_1$ with
$k_0=\lim_{s\to\infty}\hat k(s)\ge0$ and a completely monotone
$k_1\in L^1_{\rm loc}[0,\infty)$. Now we show that $k_0>0$ or $k_1 (0+) =+\infty$. Suppose to the contrary, that $k_0=0$ and $k_1 (0+) <+\infty$. Then \eqref{eq:khat-split} and \eqref{eq:sk1} give
$$
\lim_{s\to\infty}s\hat k(s)=\lim_{s\to\infty}s\hat k_1(s)=k_1(0+)<+\infty,
$$
which contradicts the second condition in \eqref{K}. Hence $k_0>0$ or
$k_1(0+)=+\infty$.


\emph{Sufficiency.} Let $k=k_0\delta+k_1$, where $k_0\ge0$,
$k_1\in L^1_{\rm loc}[0,\infty)$ is completely monotone, and $k_0>0$ or
$k_1(0+)=+\infty$. By \eqref{eq:khat-split}, the Laplace transform $\hat k$ exists and is finite for $s>0$.

First, we show that $\hat k\in\SF$. The constant function $k_0=k_0s^{0}$
belongs to $\SF$ by Lemma~\ref{lem:SFprops}(a) with $\beta=0$, since $\SF$ is a cone.   We have already seen that $\hat k_1\in\SF$. As $\SF$ is a convex cone (Lemma~\ref{lem:SFprops}(b)), we obtain
$\hat k=k_0+\hat k_1\in\SF$. Then we check that $s\hat k (s) \to+\infty$ for $s\to\infty$. To do this, let us consider two cases:\\
If $k_0>0$, then by \eqref{eq:khat-split} and $s\hat k_1(s)\ge0$,
$s\hat k(s)\ge k_0s\to+\infty\qquad(s\to\infty).$\\
If $k_0=0$, then $k_1(0+)=+\infty$ by assumption, and
\eqref{eq:khat-split}, \eqref{eq:sk1} yield
$\lim_{s\to\infty}s\hat k(s)=\lim_{s\to\infty}s\hat k_1(s)=k_1(0+)=+\infty .$\\
In both cases, $\lim_{s\to\infty}s\hat k(s)=+\infty$. Therefore $k$ satisfies
\eqref{K}. Proposition \ref{prop:Kchar}  is proved.
\end{proof}

In particular, every completely monotone kernel $k_1\in L^1_{\rm loc}$ with a singularity at $t=0$ (for instance, with $0<k_1(t)\le Mt^{-\gamma}$, $0<\gamma<1$, and $k_1(0+)=+\infty$) satisfies \eqref{K}, and so does $\delta+k_1$, i.e. the operator $u_t+D_t^{(k_1)}u$, for an arbitrary locally integrable completely monotone $k_1$. Kernels with $k_0=0$ and bounded $k_1$ are excluded, in agreement with the observation of Hanyga \cite{Hanyga2020} that a generalized fractional derivative cannot have a regular kernel.

\subsection{Bounds for the Sonine kernel}
For the existence time one needs upper bounds for $L$ and $l$. When $l$ is not available in closed form, the following bounds are convenient.

\begin{lemma}\label{lem:Lbound}
Assume \eqref{K}. Then for $t>0$
\begin{equation}\label{eq:Lbound}
\text{(a)}\quad L(t)\le\frac{e\,t}{\hat k(1/t)},\qquad\qquad
\text{(b)}\quad l(t)\le\frac{1}{k_0+(1*k_1)(t)}.
\end{equation}
\end{lemma}
 
\begin{proof}
(a) Since $L$ is nondecreasing and $\hat L(s)=\hat l(s)/s=1/(s^2\hat k(s))$,
\[
\frac{1}{s^2\hat k(s)}=\int_0^\infty e^{-s\tau}L(\tau)\dd\tau\ge L(t)\int_t^\infty e^{-s\tau}\dd\tau=\frac{L(t)e^{-st}}{s};
\]
take $s=1/t$. (b) Since $l$ is nonincreasing, \eqref{eq:sonine} gives $1=k_0l(t)+\int_0^tk_1(t-\tau)l(\tau)\dd\tau\ge l(t)\bigl(k_0+(1*k_1)(t)\bigr)$.
\end{proof}

\subsection{Examples}
Table~\ref{tab:kernels} lists the examples from \cite{Bazhlekova2021} together with the multi-term \cite{Luchko2011}, distributed-order \cite{Kochubei2008} and tempered \cite{SabzikarMeerschaertChen2015,Toaldo2015} Caputo-type kernels. By Proposition~\ref{prop:Kchar} (or directly by Lemma~\ref{lem:SFprops}) all of them satisfy \eqref{K}; the bounds for $L$ in rows 5--6 follow from Lemma~\ref{lem:Lbound}(a).

\begin{table}[h]
\centering
\small
\renewcommand{\arraystretch}{1.8}
\begin{tabular}{@{}lllll@{}}
\hline
& Model & $\hat k(s)$ & $l(t)$ & $L(t)$\\
\hline
1 & classical diffusion & $1$ & $1$ & $t$\\
2 & Caputo, $0<\alpha<1$ & $s^{\alpha-1}$ & $\dfrac{t^{\alpha-1}}{\Gamma(\alpha)}$ & $\dfrac{t^\alpha}{\Gamma(1+\alpha)}$\\
3 & mobile/immobile \cite{Schumer2003} & $1+as^{\alpha-1}$ & $E_{1-\alpha}(-at^{1-\alpha})$ & $\le t$\\
4 & Jeffreys type \cite{BazhlekovaBazhlekov2020} & $\dfrac{1+as^\alpha}{1+bs^\alpha}$ & $1+\Bigl(\dfrac ba-1\Bigr)E_\alpha\Bigl(-\dfrac{t^\alpha}a\Bigr)$ & $\le\dfrac ba\,t$\\
5 & multi-term \cite{Luchko2011} & $\displaystyle\sum_{r=1}^Na_rs^{\alpha_r-1}$ & \text{no closed form} & $\le e\Bigl(\displaystyle\sum_{r=1}^Na_rt^{-\alpha_r}\Bigr)^{-1}$\\
6 & distributed order \cite{Kochubei2008} & $\displaystyle\int_{\alpha_-}^{\alpha_+}\!\mu(\alpha)s^{\alpha-1}\dd\alpha$ & \text{no closed form} & $\le e\Bigl(\displaystyle\int_{\alpha_-}^{\alpha_+}\!\mu(\alpha)t^{-\alpha}\dd\alpha\Bigr)^{-1}$\\
7 & tempered \cite{SabzikarMeerschaertChen2015} & $a(s+\omega)^{\alpha-1}$ & see \eqref{eq:l-temp} & $\le\dfrac{t^\alpha}{a\Gamma(1+\alpha)}\Bigl(1+\dfrac{\omega t}{1+\alpha}\Bigr)$\\
\hline
\end{tabular}
\caption{Examples of kernels satisfying \eqref{K}, the Sonine kernel $l$ and the bound for $L(t)$. Here $0<\alpha<1$, $0<a<b$ in row 4, $a>0$ in rows 3 and 7, $a_r>0$, $0<\alpha_r<1$ in row 5, $0<\alpha_-<\alpha_+<1$, $\mu\in L^1(\alpha_-,\alpha_+)$, $\mu\ge0$, $\mu\not\equiv0$ in row 6, and $\omega>0$ in row 7.}
\label{tab:kernels}
\end{table}

\vspace{0.2cm}

The corresponding kernels and derivatives are as follows.
\begin{itemize}
\item Row 5: $k(t)=\sum_ra_rt^{-\alpha_r}/\Gamma(1-\alpha_r)$ and $\Dk f=\sum_ra_r\,{}^C\!D_t^{\alpha_r}f$; $\hat k\in\SF$ by Lemma~\ref{lem:SFprops}(a),(b), and $s\hat k(s)=\sum_ra_rs^{\alpha_r}\to\infty$.
\item Row 6: $k(t)=\int_{\alpha_-}^{\alpha_+}\mu(\alpha)t^{-\alpha}/\Gamma(1-\alpha)\dd\alpha$ and $\Dk f=\int_{\alpha_-}^{\alpha_+}\mu(\alpha)\,{}^C\!D_t^{\alpha}f\dd\alpha$; $\hat k\in\SF$ by Lemma~\ref{lem:SFprops}(b) with $\beta=1-\alpha$, and $s\hat k(s)\to\infty$ since $\mu\not\equiv0$. For $0<t\le1$ the bound gives $L(t)\le e\,t^{\alpha_-}/\|\mu\|_{L^1}$.
\item Row 7: $k(t)=a\,e^{-\omega t}t^{-\alpha}/\Gamma(1-\alpha)$, a tempered Caputo-type kernel; $\hat k\in\SF$ by Lemma~\ref{lem:SFprops}(a),(c). Here the Sonine kernel is explicit: writing $\hat l(s)=(s+\omega)^{1-\alpha}/(as)=\bigl((s+\omega)^{-\alpha}+\omega(s+\omega)^{-\alpha}/s\bigr)/a$ we get
\begin{equation}\label{eq:l-temp}
l(t)=\frac{1}{a\Gamma(\alpha)}\Bigl(t^{\alpha-1}e^{-\omega t}+\omega^{1-\alpha}\,\gamma(\alpha,\omega t)\Bigr),\qquad \gamma(\alpha,x)=\int_0^xe^{-y}y^{\alpha-1}\dd y,
\end{equation}
and the bound for $L$ follows from $e^{-\omega t}\le1$ and $\gamma(\alpha,x)\le x^\alpha/\alpha$.
\end{itemize}
The bounds in rows 3--4 follow from $0<E_\beta(-x)\le1$ for $x\ge0$, $0<\beta\le1$. Moreover, the operator $u_t+D_t^{(m)}u$ with any of the kernels $m$ of rows 2, 5--7 corresponds to $k=\delta+m$, which satisfies \eqref{K} by Proposition~\ref{prop:Kchar}; in this case $l\le1$ by Lemma~\ref{lem:Lbound}(b), so $L(t)\le t$, as in row 3.

\subsection{Existence times}
If $\bar L$ is a continuous nondecreasing function with $L\le\bar L$ (for instance, the right-hand side in the last column of Table~\ref{tab:kernels}), then \eqref{eq:Tstar} holds for every $T^*\in(0,T]$ with $\bar L(T^*)\le\min\{1/(K_1M),\rho/K_1\}$. For the Caputo derivative this gives
\[
T^*=\min\Bigl\{T,\ \Bigl(\Gamma(1+\alpha)\min\Bigl\{\frac{1}{K_1M},\frac{\rho}{K_1}\Bigr\}\Bigr)^{1/\alpha}\Bigr\},
\]
and for the classical, mobile/immobile and Jeffreys-type models $T^*=\min\{T,c^{-1}\min\{1/(K_1M),\rho/K_1\}\}$ with $c=1$, $c=1$ and $c=b/a$, respectively. For the multi-term kernel one may use $\bar L(t)=e\,t^{\alpha_r}/a_r$ for any fixed $r$, which yields $T^*=\min\{T,(a_re^{-1}\min\{1/(K_1M),\rho/K_1\})^{1/\alpha_r}\}$. In all cases $\Dk h=k_0h'+k_1*h'$ for $h\in C^1[0,T]$; for the Caputo derivative this is ${}^C\!D_t^\alpha h$.

\section{Numerical procedure and examples}\label{sec:numerics8}

Let $\Omega = (0,l)\subset\mathbb{R}$ (for example $l=\pi$) and let $T>0$ be the final time. Consider the nonlocal-in-time heat equation
\begin{align}
D_t^{(k)} u(x,t) - u_{xx}(x,t) + q(t)\,u(x,t) &= F(x,t), & & 0<x<l,\ 0<t\le T, \label{eq:pde}\\
u(0,t) = u(l,t) &= 0, & & 0<t\le T, \label{eq:bc8}\\
u(x,0) &= \varphi(x), & & 0<x<l. \label{eq:ic8}
\end{align}
Here $D_t^{(k)}$ is a time-derivative operator with memory, defined by
\begin{equation}\label{eq:Dtk}
(D_t^{(k)} f)(t) := \frac{d}{dt}\int_0^t k(t-\tau)\bigl(f(\tau)-f(0)\bigr)\,d\tau, \qquad t>0,
\end{equation}
using the memory kernel
\begin{equation}\label{eq:kernel}
k(t) = k_0\,\delta(t) + a\,\frac{t^{-\alpha}}{\Gamma(1-\alpha)}, \qquad k_0\ge 0,\quad a\ge 0,\quad k_0+a>0,\quad 0<\alpha<1.
\end{equation}
Because $\delta*f = f$, whenever $u_t(x,\cdot)$ is continuous on $[0,T]$ the operator \eqref{eq:Dtk} simplifies to
\begin{equation}\label{eq:Dtk_exp}
D_t^{(k)} u(x,t) = k_0\,\frac{\partial u(x,t)}{\partial t} + a\,\partial_{0+,t}^\alpha u(x,t),
\end{equation}
where $\partial_{0+,t}^\alpha u(x,t) = \frac{1}{\Gamma(1-\alpha)}\int_0^t (t-\tau)^{-\alpha} u_\tau(x,\tau)\,d\tau$ is the Caputo fractional derivative of order $\alpha$. This single formula covers three standard models:
\begin{enumerate}
\item  Pure Caputo fractional model ($k_0=0,\ a=1$):  $D_t^{(k)}u = \partial_{0+,t}^\alpha u$.
\item  Classical heat equation ($k_0=1,\ a=0$):  $D_t^{(k)}u = \partial_t u$.
\item  Mobile/immobile fractional model ($k_0=1,\ a=1$):  $D_t^{(k)}u = \partial_t u + \partial_{0+,t}^\alpha u$.
\end{enumerate}

The goal of the inverse problem is to find both the temperature $u(x,t)$ and the unknown time-dependent coefficient $q(t)$ from \eqref{eq:pde}--\eqref{eq:ic8} together with one of two extra measurements:
\begin{align}
\text{IP1 Pointwise sensor:} \qquad & u(x_0, t) = h(t), & & 0 \le t \le T, \label{eq:ip1}\\
\text{IP2 Integral sensor:} \qquad & \int_0^l \omega(x)\,u(x,t)\,dx = h(t), & & 0 \le t \le T. \label{eq:ip2}
\end{align}
In noisy-data experiments, discrete observations are perturbed by $h^\delta(t_n) = h(t_n)(1 + \delta\varepsilon_n)$ with relative noise level $\delta > 0$ and $\varepsilon_n \sim U[-1,1]$. In IP1, $x_0 \in (0,l)$ is a fixed interior sensor location. In IP2, $\omega(x)$ is a known spatial weight function (for example $\omega(x) = 1$ measures the total heat or average temperature across the rod). In both cases, $\varphi$, $F$, $h$, $\omega$ (for IP2), and the kernel numbers $(k_0, a, \alpha)$ are given.

We consider time grid and L1 weights for $D_t^{(k)}$. Split $[0,T]$ into $N_t$ equal time steps of size $\Delta t = T/N_t$, with grid times $t_n = n\Delta t$ ($n=0,1,\dots,N_t$). Let $u^j(x) \approx u(x,t_j)$. On each small time step $[t_{j-1}, t_j]$ ($j=1,\dots,n$), we replace the time derivative $u_\tau(x,\tau)$ by the simple slope $(u^j(x)-u^{j-1}(x))/\Delta t$:
\begin{align}
(D_t^{(k)} u)(x, t_n) &= \int_0^{t_n} k(t_n-\tau)\,u_\tau(x,\tau)\,d\tau \nonumber\\
&\approx \sum_{j=1}^n \frac{u^j(x)-u^{j-1}(x)}{\Delta t}\int_{t_{j-1}}^{t_j} k(t_n-\tau)\,d\tau = \sum_{j=1}^n w_{n-j}\,\bigl(u^j(x)-u^{j-1}(x)\bigr).
\end{align}
Changing variables to $s = t_n - \tau$ turns $[t_{j-1}, t_j]$ into $[(n-j)\Delta t,\,(n-j+1)\Delta t]$, so the memory weights $w_m$ ($m=0,1,\dots,N_t-1$) are simply the average of $k(s)$ over each step:
\begin{equation}\label{eq:wm_gen}
w_m := \frac{1}{\Delta t}\int_{m\Delta t}^{(m+1)\Delta t} k(s)\,ds.
\end{equation}
For the kernel \eqref{eq:kernel}, $\delta(s)$ sits at $s=0$ so it adds $k_0/\Delta t$ to $w_0$ only, while integrating $s^{-\alpha}/\Gamma(1-\alpha)$ gives
\begin{align}
w_0 &= \frac{k_0}{\Delta t} + a\,\frac{\Delta t^{-\alpha}}{\Gamma(2-\alpha)}, \label{eq:w0}\\
w_m &= a\,\frac{\Delta t^{-\alpha}}{\Gamma(2-\alpha)}\Bigl[(m+1)^{1-\alpha} - m^{1-\alpha}\Bigr], \qquad m=1,2,\dots,N_t-1. \label{eq:wm}
\end{align}
This gives three clean special cases:
\begin{itemize}
\item Pure Caputo ($k_0=0,\ a=1$): $w_0 = \frac{\Delta t^{-\alpha}}{\Gamma(2-\alpha)}$ and $w_m = \frac{\Delta t^{-\alpha}}{\Gamma(2-\alpha)}[(m+1)^{1-\alpha}-m^{1-\alpha}]$.
\item Classical heat equation ($k_0=1,\ a=0$): $w_0 = \frac{1}{\Delta t}$ and $w_m = 0$ for all $m\ge 1$.
\item Mobile/immobile ($k_0=1,\ a=1$): both parts add together directly in \eqref{eq:w0}--\eqref{eq:wm}.
\end{itemize}

Next, we build space grid and implicit forward solver.
Split $[0,l]$ into $N_x$ equal space intervals of length $\Delta x = l/N_x$, with nodes $x_i = i\Delta x$ ($i=0,\dots,N_x$). Because $u_0^n = u_{N_x}^n = 0$ by \eqref{eq:bc8}, we only need to store the interior values at time $t_n$ as a vector $\mathbf{u}^n = [u_1^n, \dots, u_{N_x-1}^n]^T \in \mathbb{R}^{N_x-1}$. We approximate $u_{xx}$ using the standard second-order central difference matrix $D_2\in\mathbb{R}^{(N_x-1)\times(N_x-1)}$:
\[
(D_2 \mathbf{u}^n)_i = \frac{u_{i-1}^n - 2u_i^n + u_{i+1}^n}{\Delta x^2}, \qquad i=1,\dots,N_x-1.
\]
Writing \eqref{eq:pde} at time $t_n$ ($n=1,\dots,N_t$) and separating the newest jump $w_0(\mathbf{u}^n-\mathbf{u}^{n-1})$ ($j=n$) from all earlier jumps ($j=1,\dots,n-1$) gives
\[
w_0(\mathbf{u}^n - \mathbf{u}^{n-1}) + \sum_{j=1}^{n-1} w_{n-j}(\mathbf{u}^j - \mathbf{u}^{j-1}) - D_2\mathbf{u}^n + q_n\mathbf{u}^n = \mathbf{F}^n,
\]
where $q_n = q(t_n)$ and $\mathbf{F}^n = [F(x_1,t_n),\dots,F(x_{N_x-1},t_n)]^T$. Keeping the unknown $\mathbf{u}^n$ on the left and moving known terms to the right gives one tridiagonal linear solve per time step:
\begin{equation}\label{eq:fwd_step}
A_n(\mathbf{q})\,\mathbf{u}^n = w_0\,\mathbf{u}^{n-1} - \sum_{j=1}^{n-1} w_{n-j}(\mathbf{u}^j - \mathbf{u}^{j-1}) + \mathbf{F}^n, \qquad n=1,\dots,N_t,
\end{equation}
with symmetric matrix
\begin{equation}\label{eq:An}
A_n(\mathbf{q}) := (w_0 + q_n)I - D_2, \qquad \mathbf{u}^0 = \boldsymbol{\varphi}.
\end{equation}
To make the Lagrange-multiplier algebra easy to follow, we write the $n$-th time step as the equation $\mathbf{G}^n(\mathbf{u},\mathbf{q}) = \mathbf{0}$, where
\begin{equation}\label{eq:Gn}
\mathbf{G}^n(\mathbf{u},\mathbf{q}) := A_n(\mathbf{q})\,\mathbf{u}^n - w_0\,\mathbf{u}^{n-1} + \sum_{j=1}^{n-1} w_{n-j}(\mathbf{u}^j - \mathbf{u}^{j-1}) - \mathbf{F}^n, \qquad n=1,\dots,N_t.
\end{equation}

\subsection{Objective function and Tikhonov regularization}

Both measurements \eqref{eq:ip1} and \eqref{eq:ip2} depend linearly on the temperature profile $\mathbf{u}^n$, so both can be written in the exact same dot-product form $\mathbf{c}^T \mathbf{u}^n \approx h(t_n)$ with a fixed vector $\mathbf{c} \in \mathbb{R}^{N_x-1}$:
\begin{itemize}
\item  For IP1, $u(x_0, t_n) = h(t_n)$. 
If $x_0 = x_{i_0}$ sits on a grid node, then $\mathbf{c} = \mathbf{e}_{i_0}$ (having $1$ in entry $i_0$ and $0$ everywhere else). If $x_0 \in [x_i, x_{i+1}]$ lies between two grid points with $\theta = (x_0 - x_i)/\Delta x$, linear interpolation sets $c_i = 1-\theta$ and $c_{i+1} = \theta$ (ignoring any boundary endpoint where $u=0$).

\item  For IP2, $\int_0^l \omega(x)\,u(x,t_n)\,dx = h(t_n)$. 
Using the trapezoidal rule on the spatial grid $x_0, x_1, \dots, x_{N_x}$ and remembering that $u_0^n = u_{N_x}^n = 0$ on the Dirichlet boundary, we get
\begin{align}\label{eq:trap}
\int_0^l \omega(x)\,u(x,t_n)\,dx
&\approx \Delta x\left[\frac{1}{2}\omega(x_0)u_0^n + \sum_{i=1}^{N_x-1}\omega(x_i)u_i^n + \frac{1}{2}\omega(x_{N_x})u_{N_x}^n\right] \nonumber\\
&= \sum_{i=1}^{N_x-1}\bigl(\Delta x\,\omega(x_i)\bigr)\,u_i^n.
\end{align}
So for IP2 we simply take
\begin{equation}\label{eq:c_ip2}
\mathbf{c} = \Delta x\,\bigl[\omega(x_1),\,\omega(x_2),\,\dots,\,\omega(x_{N_x-1})\bigr]^T \in \mathbb{R}^{N_x-1}.
\end{equation}
\emph{(Remark: if nonzero Neumann or Robin boundary conditions are used instead of $u=0$, then $u_0^n$ and $u_{N_x}^n$ stay in the unknown vector and keep their $\frac{1}{2}\Delta x\,\omega(x_0)$ and $\frac{1}{2}\Delta x\,\omega(x_{N_x})$ trapezoidal weights.)}
\end{itemize}

Because both IP1 and IP2 reduce to $\mathbf{c}^T \mathbf{u}^n$, every derivation below works identically for both problems just by swapping $\mathbf{c}$.

We want $q$ to match the sensor data $h_n := h(t_n)$ while staying smooth when data are noisy. The continuous objective function is
\[
J(q) = \frac{1}{2}\int_0^T \bigl(\mathcal{M}[u(\cdot,t)] - h(t)\bigr)^2 dt + \mathrm{reg}(q),
\]
where $\mathcal{M}[u(\cdot,t)]$ is $u(x_0,t)$ for IP1 or $\int_0^l \omega(x)u(x,t)\,dx$ for IP2. On the time grid $t_n = n\Delta t$, this becomes the discrete objective function
\begin{equation}\label{eq:J}
J(\mathbf{q}) = \frac{1}{2}\sum_{n=0}^{N_t} r_n^2\,\Delta t + \mathrm{reg}(\mathbf{q}), \qquad r_n := \mathbf{c}^T\mathbf{u}^n - h_n.
\end{equation}
Three standard Tikhonov penalty terms $\mathrm{reg}(\mathbf{q})$ with strength $\lambda \ge 0$ are:
\begin{itemize}
\item  $L_2$ penalty (keeps values small): 
$\mathrm{reg}(\mathbf{q}) = \frac{\lambda}{2}\sum_{k=0}^{N_t} q_k^2\,\Delta t$, with derivative $\frac{\partial\,\mathrm{reg}}{\partial q_k} = \lambda\,q_k\,\Delta t$.

\item  $H^1$ penalty (keeps slope $q'$ small): 
\[
\mathrm{reg}(\mathbf{q}) = \frac{\lambda}{2}\sum_{k=0}^{N_t-1}\left(\frac{q_{k+1}-q_k}{\Delta t}\right)^2\Delta t = \frac{\lambda}{2\Delta t}\sum_{k=0}^{N_t-1}(q_{k+1}-q_k)^2,
\]
with derivatives
\begin{align*}
\frac{\partial\,\mathrm{reg}}{\partial q_0} &= -\frac{\lambda}{\Delta t}(q_1-q_0), \qquad
\frac{\partial\,\mathrm{reg}}{\partial q_{N_t}} = \frac{\lambda}{\Delta t}(q_{N_t}-q_{N_t-1}), \\
\frac{\partial\,\mathrm{reg}}{\partial q_k} &= -\frac{\lambda}{\Delta t}(q_{k+1}-2q_k+q_{k-1}), \qquad 1\le k\le N_t-1.
\end{align*}

\item  $H^2$ penalty (keeps curvature $q''$ small, without flattening straight slopes): 
\begin{equation}\label{eq:regH2}
\mathrm{reg}(\mathbf{q}) = \frac{\lambda}{2}\sum_{k=0}^{N_t-2}\left(\frac{q_{k+2}-2q_{k+1}+q_k}{\Delta t^2}\right)^2\Delta t = \frac{\lambda}{2\Delta t^3}\sum_{k=0}^{N_t-2}(q_{k+2}-2q_{k+1}+q_k)^2.
\end{equation}
Writing $d_k := \frac{\lambda}{\Delta t^3}(q_{k+2}-2q_{k+1}+q_k)$ for $k=0,\dots,N_t-2$, differentiating \eqref{eq:regH2} adds $+d_k$ to $\frac{\partial\,\mathrm{reg}}{\partial q_k}$, $-2d_k$ to $\frac{\partial\,\mathrm{reg}}{\partial q_{k+1}}$, and $+d_k$ to $\frac{\partial\,\mathrm{reg}}{\partial q_{k+2}}$.
\end{itemize}

\subsection{Discrete adjoint derivation using Lagrange multipliers}

We want the exact gradient $\nabla_{\mathbf{q}} J(\mathbf{q})$ without computing sensitivities $\frac{\partial \mathbf{u}^k}{\partial q_m}$ for every entry of $\mathbf{q}$. Introduce Lagrange multiplier (adjoint) vectors $\mathbf{p}^1,\dots,\mathbf{p}^{N_t}\in\mathbb{R}^{N_x-1}$ and write the discrete Lagrangian:
\begin{equation}\label{eq:lagrangian}
\mathcal{L}(\mathbf{u}, \mathbf{q}, \mathbf{p}) = \frac{1}{2}\sum_{n=0}^{N_t} \bigl(\mathbf{c}^T\mathbf{u}^n - h_n\bigr)^2\Delta t + \mathrm{reg}(\mathbf{q}) - \sum_{n=1}^{N_t} (\mathbf{p}^n)^T \mathbf{G}^n(\mathbf{u},\mathbf{q}).
\end{equation}
Since the forward solution always satisfies $\mathbf{G}^n(\mathbf{u}(\mathbf{q}),\mathbf{q}) = \mathbf{0}$, the last sum is zero and $J(\mathbf{q}) = \mathcal{L}(\mathbf{u}(\mathbf{q}),\mathbf{q},\mathbf{p})$ for any choice of $\mathbf{p}$. By the chain rule,
\begin{equation}\label{eq:chain}
\frac{dJ}{d\mathbf{q}} = \sum_{k=1}^{N_t} \left(\frac{\partial \mathbf{u}^k}{\partial \mathbf{q}}\right)^T \frac{\partial \mathcal{L}}{\partial \mathbf{u}^k} + \frac{\partial \mathcal{L}}{\partial \mathbf{q}}.
\end{equation}
Notice there is no $k=0$ term because $\mathbf{u}^0 = \boldsymbol{\varphi}$ is fixed and does not depend on $\mathbf{q}$. If we choose $\mathbf{p}^1,\dots,\mathbf{p}^{N_t}$ so that $\frac{\partial \mathcal{L}}{\partial \mathbf{u}^k} = \mathbf{0}$ for every $k=1,\dots,N_t$, the entire sum in \eqref{eq:chain} disappears and we avoid all $\frac{\partial \mathbf{u}^k}{\partial \mathbf{q}}$ terms.

To see clearly how the backward terms appear, expand the constraint sum for $N_t = 3$:
\begin{align*}
\sum_{n=1}^3 (\mathbf{p}^n)^T\mathbf{G}^n &= (\mathbf{p}^1)^T\bigl(A_1\mathbf{u}^1 - w_0\mathbf{u}^0 - \mathbf{F}^1\bigr) \\
&\quad + (\mathbf{p}^2)^T\bigl(A_2\mathbf{u}^2 - w_0\mathbf{u}^1 + w_1(\mathbf{u}^1-\mathbf{u}^0) - \mathbf{F}^2\bigr) \\
&\quad + (\mathbf{p}^3)^T\bigl(A_3\mathbf{u}^3 - w_0\mathbf{u}^2 + w_2(\mathbf{u}^1-\mathbf{u}^0) + w_1(\mathbf{u}^2-\mathbf{u}^1) - \mathbf{F}^3\bigr).
\end{align*}
Now differentiate $\mathcal{L}$ with respect to $\mathbf{u}^3$, $\mathbf{u}^2$, and $\mathbf{u}^1$ in reverse time order and set each derivative to $\mathbf{0}$ (using $\frac{\partial}{\partial \mathbf{u}^k}(\frac{1}{2}r_k^2\Delta t)=\Delta t\,r_k\mathbf{c}$ and $A_k^T = A_k$):
\begin{itemize}
\item  At $k=3$:  $\mathbf{u}^3$ only appears in $\mathbf{G}^3$ with $A_3$, so
\[
\Delta t\,r_3\,\mathbf{c} - A_3\mathbf{p}^3 = \mathbf{0} \implies A_3\mathbf{p}^3 = \Delta t\,r_3\,\mathbf{c}.
\]
\item  At $k=2$:  $\mathbf{u}^2$ appears in $\mathbf{G}^2$ with $A_2$ and in $\mathbf{G}^3$ with $(w_1-w_0)$, so
\[
\Delta t\,r_2\,\mathbf{c} - A_2\mathbf{p}^2 + (w_0-w_1)\mathbf{p}^3 = \mathbf{0} \implies A_2\mathbf{p}^2 = \Delta t\,r_2\,\mathbf{c} + (w_0-w_1)\mathbf{p}^3.
\]
\item  At $k=1$:  $\mathbf{u}^1$ appears in $\mathbf{G}^1$ with $A_1$, in $\mathbf{G}^2$ with $(w_1-w_0)$, and in $\mathbf{G}^3$ with $(w_2-w_1)$, so
\[
A_1\mathbf{p}^1 = \Delta t\,r_1\,\mathbf{c} + (w_0-w_1)\mathbf{p}^2 + (w_1-w_2)\mathbf{p}^3.
\]
\end{itemize}

For any $N_t$, look at where $\mathbf{u}^k$ shows up in any later step $\mathbf{G}^n$ ($n > k$): in the history sum $\sum_{j=1}^{n-1} w_{n-j}(\mathbf{u}^j-\mathbf{u}^{j-1})$, $\mathbf{u}^k$ appears once with $+w_{n-k}$ (when $j=k$) and once with $-w_{n-k-1}$ (when $j=k+1$). Moving that term to the right-hand side flips its sign to $(w_{n-k-1}-w_{n-k})$. Setting $\frac{\partial \mathcal{L}}{\partial \mathbf{u}^k}=\mathbf{0}$ backward from $k=N_t$ down to $k=1$ gives the discrete adjoint equations:
\begin{align}
A_{N_t}(\mathbf{q})\,\mathbf{p}^{N_t} &= \Delta t\,r_{N_t}\,\mathbf{c}, \label{eq:adj_end}\\
A_k(\mathbf{q})\,\mathbf{p}^k &= \Delta t\,r_k\,\mathbf{c} + \sum_{n=k+1}^{N_t} \bigl(w_{n-k-1} - w_{n-k}\bigr)\,\mathbf{p}^n, \qquad k=N_t-1,\dots,1. \label{eq:adj_step}
\end{align}
Once $\mathbf{p}^1,\dots,\mathbf{p}^{N_t}$ solve \eqref{eq:adj_end}--\eqref{eq:adj_step}, \eqref{eq:chain} simplifies to $\frac{dJ}{d\mathbf{q}} = \frac{\partial\mathcal{L}}{\partial\mathbf{q}}$. Since $q_k$ ($k=1,\dots,N_t$) only appears inside $A_k(\mathbf{q}) = (w_0+q_k)I - D_2$ with $\frac{\partial A_k}{\partial q_k} = I$, we get the exact gradient in just two PDE sweeps (one forward, one backward):
\begin{equation}\label{eq:grad}
\frac{dJ}{dq_k} = -(\mathbf{p}^k)^T\mathbf{u}^k + \frac{\partial\,\mathrm{reg}}{\partial q_k} \quad (k=1,\dots,N_t), \qquad
\frac{dJ}{dq_0} = \frac{\partial\,\mathrm{reg}}{\partial q_0}.
\end{equation}

In practice, optimizing all $N_t+1$ values directly can be slow or noisy (and $q_0$ does not enter the forward PDE at all). Instead, we can represent $\mathbf{q}$ on a smaller grid of $K+1$ points ($K \ll N_t$) and interpolate linearly onto the fine grid: $\mathbf{q} = W\,\mathbf{q}_c$, where $W\in\mathbb{R}^{(N_t+1)\times(K+1)}$. By the chain rule, the gradient on the coarse grid is simply
\[
\nabla_{\mathbf{q}_c} J = W^T \nabla_{\mathbf{q}} J_{\text{misfit}} + \nabla_{\mathbf{q}_c}\mathrm{reg}(\mathbf{q}_c),
\]
while each cost-and-gradient call still needs only one forward solve and one backward adjoint solve. We can then pass $(J, \nabla_{\mathbf{q}_c} J)$ directly into conjugate gradient, L-BFGS-B, or Gauss-Newton least squares. All numerical experiments in this section were carried out using our open-source Python package \texttt{invheat}~\cite{invheat2026}, which implements the L1 time discretization, tridiagonal forward solver, discrete adjoint gradient, coarse-grid parameterization, and Tikhonov regularization described above.

\textit{Example 1.} Consider \eqref{eq:pde}--\eqref{eq:ic8} with the interior pointwise measurement at $x_0 = \pi/2$:
\[
u\!\left(\frac{\pi}{2}, t\right) = h(t), \qquad 0 \le t \le 1.
\]
For any kernel parameters $k_0, a \ge 0$ ($k_0 + a > 0$), prescribe the initial, observation, and source data by
\[
\varphi(x) = \sin x, \qquad
h(t) = 1 + k_0 t + a\,t^{1+\alpha}, \qquad
F(x,t) = g(t)\sin x,
\]
where
\[
g(t) = k_0\bigl(k_0 + a(1+\alpha)t^\alpha\bigr) + a\left(k_0\frac{t^{1-\alpha}}{\Gamma(2-\alpha)} + a\,\Gamma(2+\alpha)\,t\right) + \bigl(1 + q(t)\bigr)\bigl(1 + k_0 t + a\,t^{1+\alpha}\bigr).
\] 
The exact solution pair $(u,q)$ is
\[
u(x,t) = \bigl(1 + k_0 t + a\,t^{1+\alpha}\bigr)\sin x, \qquad
q(t) = 1 + 0.4\,k_0 t + a\,\alpha\sin(\pi t).
\]

Direct substitution using $\partial_t(t^{1+\alpha})=(1+\alpha)t^\alpha$, $\partial_{0+,t}^\alpha t=t^{1-\alpha}/\Gamma(2-\alpha)$, $\partial_{0+,t}^\alpha t^{1+\alpha}=\Gamma(2+\alpha)t$, and $-u_{xx}=u$ confirms that $(u,q)$ satisfies \eqref{eq:pde}--\eqref{eq:ic8} and $u(\pi/2,t)=h(t)$.

\begin{figure}[H]
  \centering
  \includegraphics[width=\textwidth]{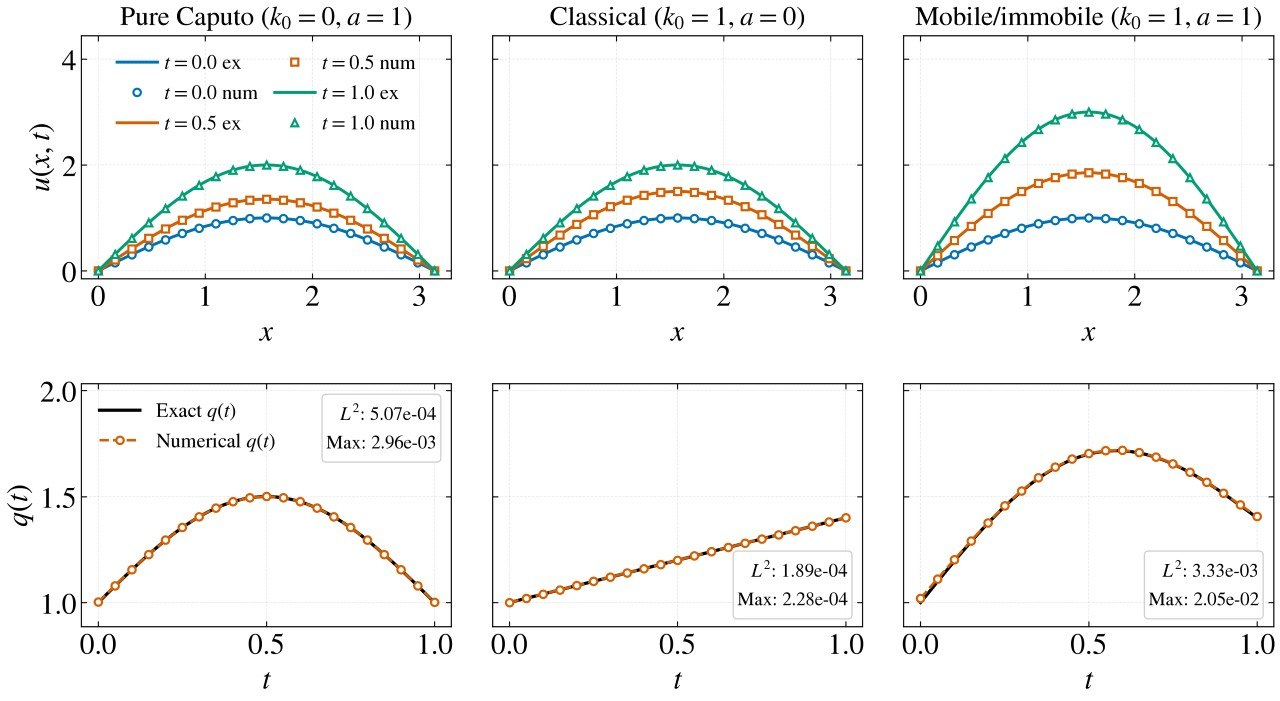}
  \caption{Comparison of exact and numerical temperature profiles $u(x,t)$ at $t = 0.0, 0.5, 1.0$ (top row) and recovered coefficient $q(t)$ (bottom row) for pure Caputo ($k_0=0,a=1$), classical ($k_0=1,a=0$), and mobile/immobile ($k_0=1,a=1$) kernels.}
  \label{fig:ip1}
\end{figure}

Here we set $\alpha = 0.5$, $N_x = 60$, $N_t = 200$, coarse parameterization $K = 20$, and $H^2$ Tikhonov regularization parameter $\lambda = 10^{-7}$. Figure~\ref{fig:ip1} compares the reconstructed temperature profiles $u(x,t)$ at $t \in \{0.0, 0.5, 1.0\}$ (top row) and the recovered coefficient $q(t)$ (bottom row) against the exact analytical solutions across all three kernels. In every regime, the numerical curves closely track the exact ones: the relative $L^2$ and maximum errors in $q(t)$ are $5.07\times 10^{-4}$ and $2.96\times 10^{-3}$ for the pure Caputo case ($k_0=0, a=1$), $1.89\times 10^{-4}$ and $2.28\times 10^{-4}$ for the classical parabolic case ($k_0=1, a=0$), and $3.33\times 10^{-3}$ and $2.05\times 10^{-2}$ for the fractional mobile/immobile case ($k_0=1, a=1$).

\begin{figure}[H]
  \centering
  \includegraphics[width=0.8\textwidth]{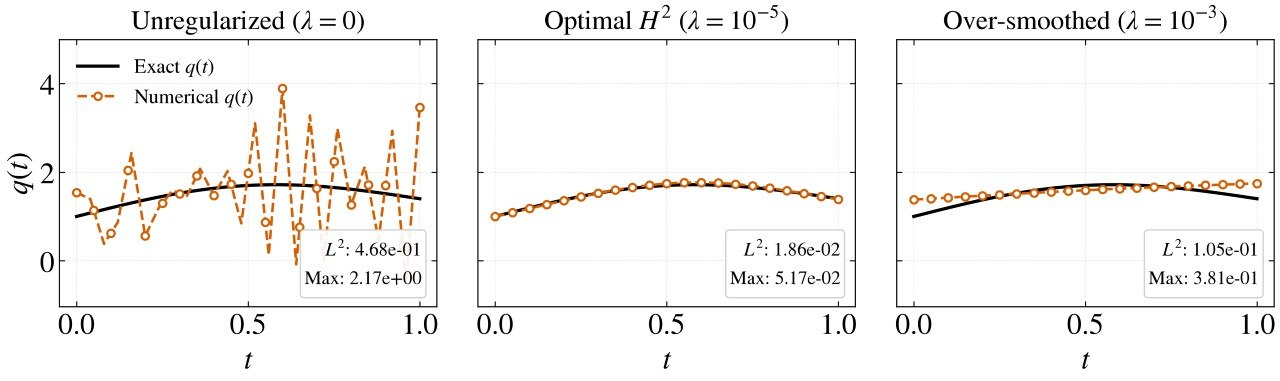}
  \caption{Effect of $H^2$ Tikhonov regularization on the recovery of $q(t)$ for the fractional mobile/immobile case ($k_0 = 1$, $a = 1$, $\alpha = 0.5$) under $5\%$ relative noise ($\delta = 0.05$): unregularized ($\lambda = 0$), optimal regularization ($\lambda = 10^{-5}$), and over-smoothed ($\lambda = 10^{-3}$).}
  \label{fig:tikhonov}
\end{figure}

To illustrate the stabilizing role of $H^2$ Tikhonov regularization, we consider the fractional mobile/immobile case ($k_0 = 1$, $a = 1$, $\alpha = 0.5$) of Example~1 with $K = 25$ and perturb the pointwise measurement $h(t)$ by $5\%$ relative uniform noise ($\delta = 0.05$). Figure~\ref{fig:tikhonov} compares the reconstructed coefficient $q(t)$ for three choices of the regularization parameter $\lambda \in \{0, 10^{-5}, 10^{-3}\}$. Without regularization ($\lambda = 0$), the ill-posedness of the inverse problem amplifies the measurement noise into severe oscillations, resulting in a relative $L^2$ error of $4.68\times 10^{-1}$ and a maximum error of $2.17$. Introducing an appropriate $H^2$ penalty ($\lambda = 10^{-5}$) suppresses the spurious oscillations and restores an accurate, smooth reconstruction with relative $L^2$ error $1.86\times 10^{-2}$ (maximum error $5.17\times 10^{-2}$). Conversely, an overly large penalty ($\lambda = 10^{-3}$) over-smooths the curvature of $q(t)$ toward a linear profile, increasing the relative $L^2$ error to $1.05\times 10^{-1}$ (maximum error $3.81\times 10^{-1}$).

\textit{Example 2.} Consider \eqref{eq:pde}--\eqref{eq:ic8} with the weighted integral observation using $\omega(x) = x(\pi-x)$:
\[
\int_0^\pi x(\pi - x)\,u(x,t)\,dx = h(t), \qquad 0 \le t \le 1.
\]
For any kernel parameters $k_0, a \ge 0$ ($k_0 + a > 0$), prescribe the data uniformly by
\[
\varphi(x) = \sin x + \sin 3x, \qquad
h(t) = 4\bigl(1 + k_0 t + a\,t^{1+\alpha}\bigr) + \frac{4}{27}\bigl(1 + 0.5\,k_0 t^2 + a\,t^{2+\alpha}\bigr),
\]
\[
F(x,t) = g_1(t)\sin x + g_3(t)\sin 3x,
\]
where
$$
g_1(t) = k_0\bigl(k_0 + a(1+\alpha)t^\alpha\bigr) + a\left(k_0\frac{t^{1-\alpha}}{\Gamma(2-\alpha)} + a\,\Gamma(2+\alpha)\,t\right) + \bigl(1 + q(t)\bigr)\bigl(1 + k_0 t + a\,t^{1+\alpha}\bigr),
$$
$$
g_3(t) = k_0\bigl(k_0 t + a(2+\alpha)t^{1+\alpha}\bigr) + a\left(k_0\frac{t^{2-\alpha}}{\Gamma(3-\alpha)} + \frac{a}{2}\,\Gamma(3+\alpha)\,t^2\right) + \bigl(9 + q(t)\bigr)\bigl(1 + 0.5\,k_0 t^2 + a\,t^{2+\alpha}\bigr).
$$
The exact solution pair $(u,q)$ is
\[
u(x,t) = \bigl(1 + k_0 t + a\,t^{1+\alpha}\bigr)\sin x + \bigl(1 + 0.5\,k_0 t^2 + a\,t^{2+\alpha}\bigr)\sin 3x, \qquad
q(t) = 1.4 + 0.5\,k_0 t^2 - 0.4\,a\cos(2\pi t).
\]
Indeed, using $\partial_{0+,t}^\alpha t^2 = 2t^{2-\alpha}/\Gamma(3-\alpha)$, $\partial_{0+,t}^\alpha t^{2+\alpha} = \frac{1}{2}\Gamma(3+\alpha)t^2$, $\int_0^\pi \omega(x)\sin x\,dx = 4$, and $\int_0^\pi \omega(x)\sin 3x\,dx = \frac{4}{27}$, direct substitution verifies that $(u,q)$ satisfies \eqref{eq:pde}--\eqref{eq:ic8} and the integral observation condition.

\begin{figure}[H]
  \centering
  \includegraphics[width=0.8\textwidth]{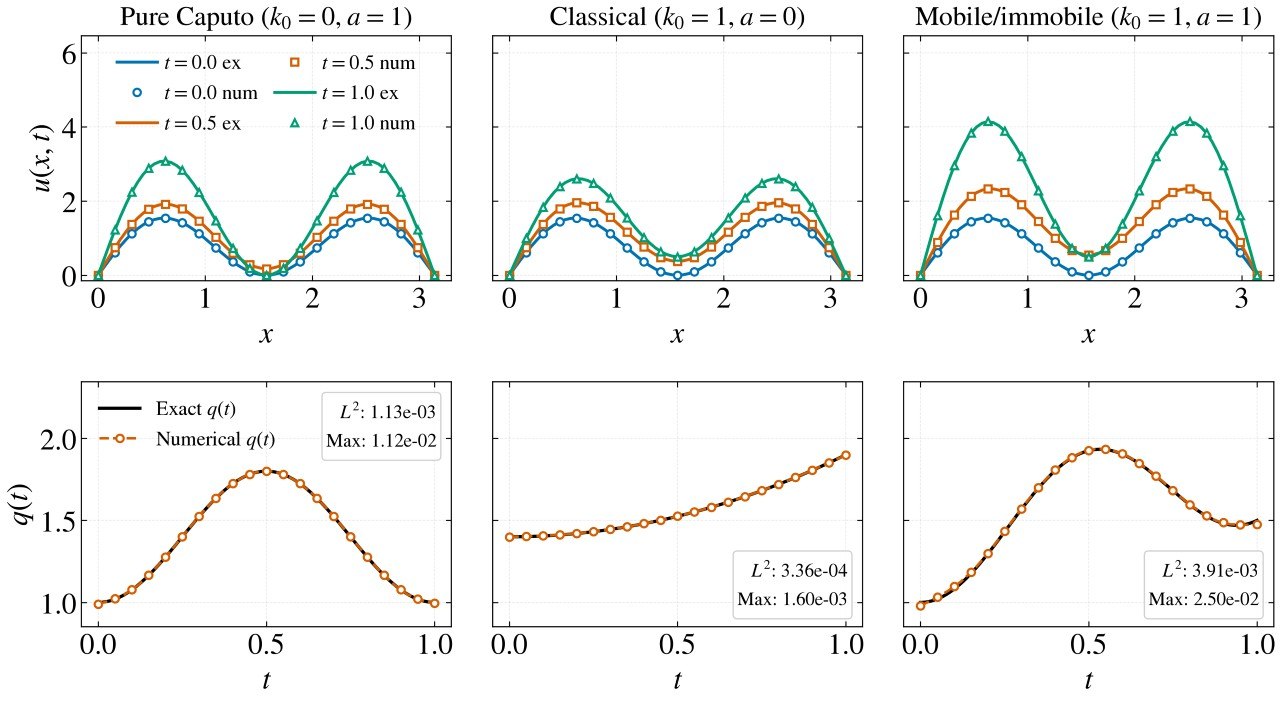}
  \caption{Comparison of exact and numerical temperature profiles $u(x,t)$ at $t = 0.0, 0.5, 1.0$ (top row) and recovered coefficient $q(t)$ (bottom row) for pure Caputo ($k_0=0,a=1$), classical ($k_0=1,a=0$), and mobile/immobile ($k_0=1,a=1$) kernels.}
  \label{fig:ip2}
\end{figure}

We again take $\alpha = 0.5$, $N_x = 60$, $N_t = 200$, $K = 25$, and $\lambda = 10^{-7}$. As shown in Figure~\ref{fig:ip2}, the proposed discrete adjoint solver accurately captures both the two-mode spatial structure of $u(x,t)$ (top row) and the distinct kernel-dependent shapes of $q(t)$ (bottom row): the cosine-bell profile for pure Caputo ($k_0=0, a=1$) with relative $L^2$ error $1.13\times 10^{-3}$ (max error $1.12\times 10^{-2}$), the quadratic profile for the classical case ($k_0=1, a=0$) with relative $L^2$ error $3.36\times 10^{-4}$ (max error $1.60\times 10^{-3}$), and the asymmetric wave for mobile/immobile ($k_0=1, a=1$) with relative $L^2$ error $3.91\times 10^{-3}$ (max error $2.50\times 10^{-2}$).

\begin{figure}[H]
  \centering
  \includegraphics[width=0.93\textwidth]{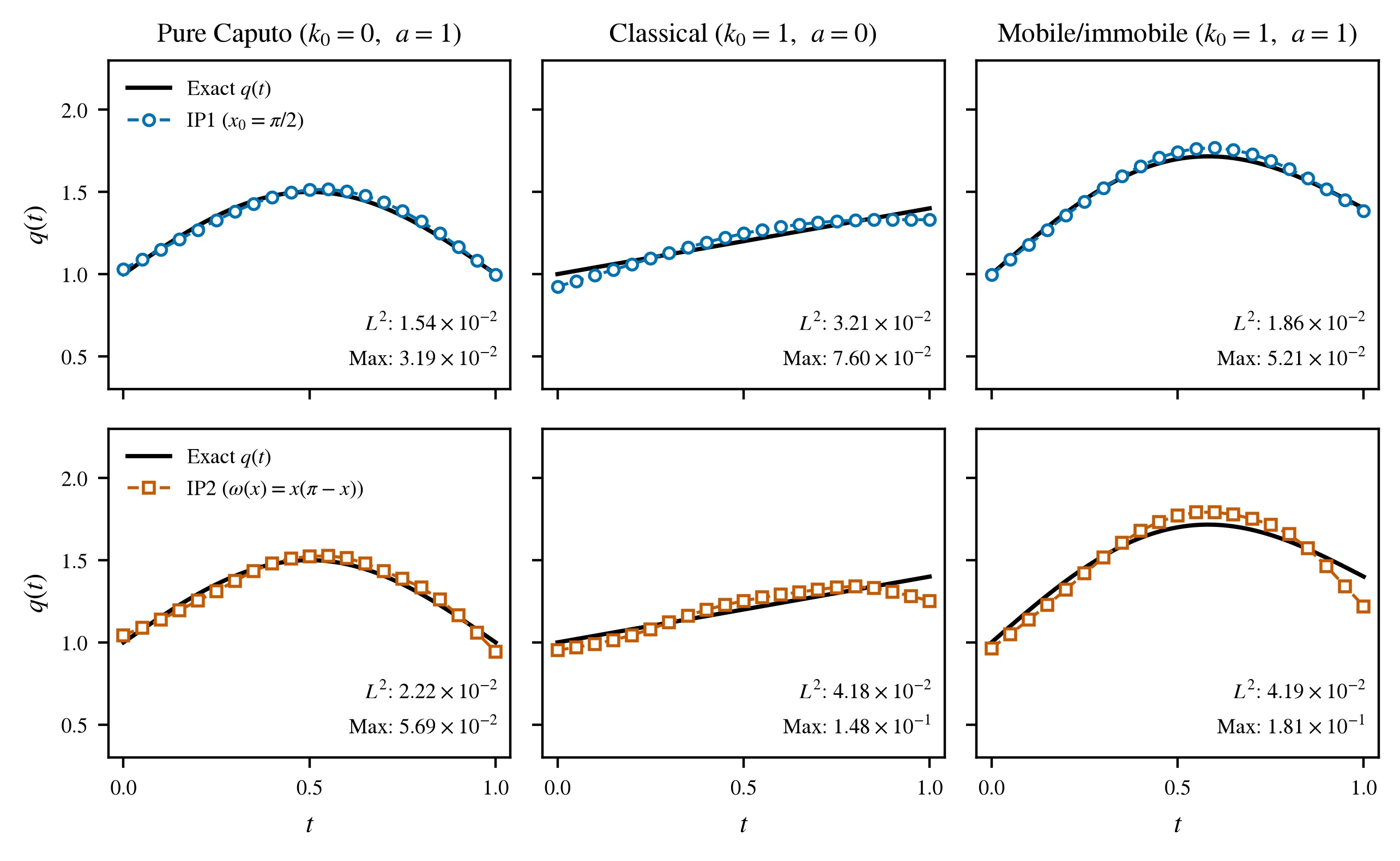}
  \caption{Comparison of recovered $q(t)$ in Example~1 under $5\%$ relative noise ($\delta = 0.05$, $\lambda = 10^{-5}$, $\alpha = 0.5$) for IP1 with $x_0 = \pi/2$ (top row) and IP2 with $\omega(x) = x(\pi-x)$ (bottom row) across pure Caputo, classical, and mobile/immobile kernels.}
  \label{fig:ip1_vs_ip2_noise}
\end{figure}

To compare the sensitivity of the IP1 ($x_0 = \pi/2$) and the IP2 ($\omega(x) = x(\pi-x)$) to measurement noise, we perturb the exact data of Example~1 by the same $5\%$ relative uniform noise sequence ($\delta = 0.05$) and solve both problems with $K = 20$ and fixed $H^2$ regularization parameter $\lambda = 10^{-5}$ across all three kernels ($\alpha = 0.5$). Figure~\ref{fig:ip1_vs_ip2_noise} shows that both formulations stably reconstruct $q(t)$ under $5\%$ noise. Specifically, for IP1 the relative $L^2$ (and maximum) errors are $1.54\times 10^{-2}$ ($3.19\times 10^{-2}$) for pure Caputo, $3.21\times 10^{-2}$ ($7.60\times 10^{-2}$) for classical, and $1.86\times 10^{-2}$ ($5.21\times 10^{-2}$) for mobile/immobile; the corresponding errors for IP2 are $2.22\times 10^{-2}$ ($5.69\times 10^{-2}$), $4.18\times 10^{-2}$ ($1.48\times 10^{-1}$), and $4.19\times 10^{-2}$ ($1.81\times 10^{-1}$). At the same fixed $\lambda$, IP1 exhibits smaller errors: since $\int_0^\pi \omega(x)\sin x\,dx = 4$, the integral data satisfy $h_2(t) = 4\,h_1(t)$, which scales the misfit functional by $16$ and makes $\lambda = 10^{-5}$ effectively $16$ times weaker for IP2. Rescaling $\lambda$ proportionally to $\|h\|_2^2$, i.e.\ taking $\lambda = 1.6\times 10^{-4}$ for IP2, reproduces the IP1 errors to three significant digits. This agreement is expected here, because the solution of Example~1 consists of a single spatial mode and the relative noise is the same for both observations. 

\textit{Example 3.} In Example~1 the solution is a multiple of the single eigenfunction $\sin x$, so that $\Delta u(x_0,t) = -h(t)$ and the pointwise problem decouples. To test IP1 in a situation where $\Delta u(x_0,t)$ is not determined by $h(t)$, we take the functions $\varphi$, $F$ and the exact pair $(u,q)$ of Example~2 and replace the integral observation by the pointwise one at $x_0 = \pi/4$:
\[
h(t) = u\!\left(\frac{\pi}{4},t\right) = \frac{\sqrt2}{2}\Bigl[\bigl(1 + k_0 t + a\,t^{1+\alpha}\bigr) + \bigl(1 + 0.5\,k_0 t^2 + a\,t^{2+\alpha}\bigr)\Bigr], \qquad 0 \le t \le 1.
\]
Here
\[
\Delta u\!\left(\frac{\pi}{4},t\right) = -\frac{\sqrt2}{2}\Bigl[\bigl(1 + k_0 t + a\,t^{1+\alpha}\bigr) + 9\bigl(1 + 0.5\,k_0 t^2 + a\,t^{2+\alpha}\bigr)\Bigr]
\]
is not a multiple of $h(t)$, and $h(t) \ge \sqrt2$ on $[0,1]$.

\begin{figure}[H]
  \centering
  \includegraphics[width=\textwidth]{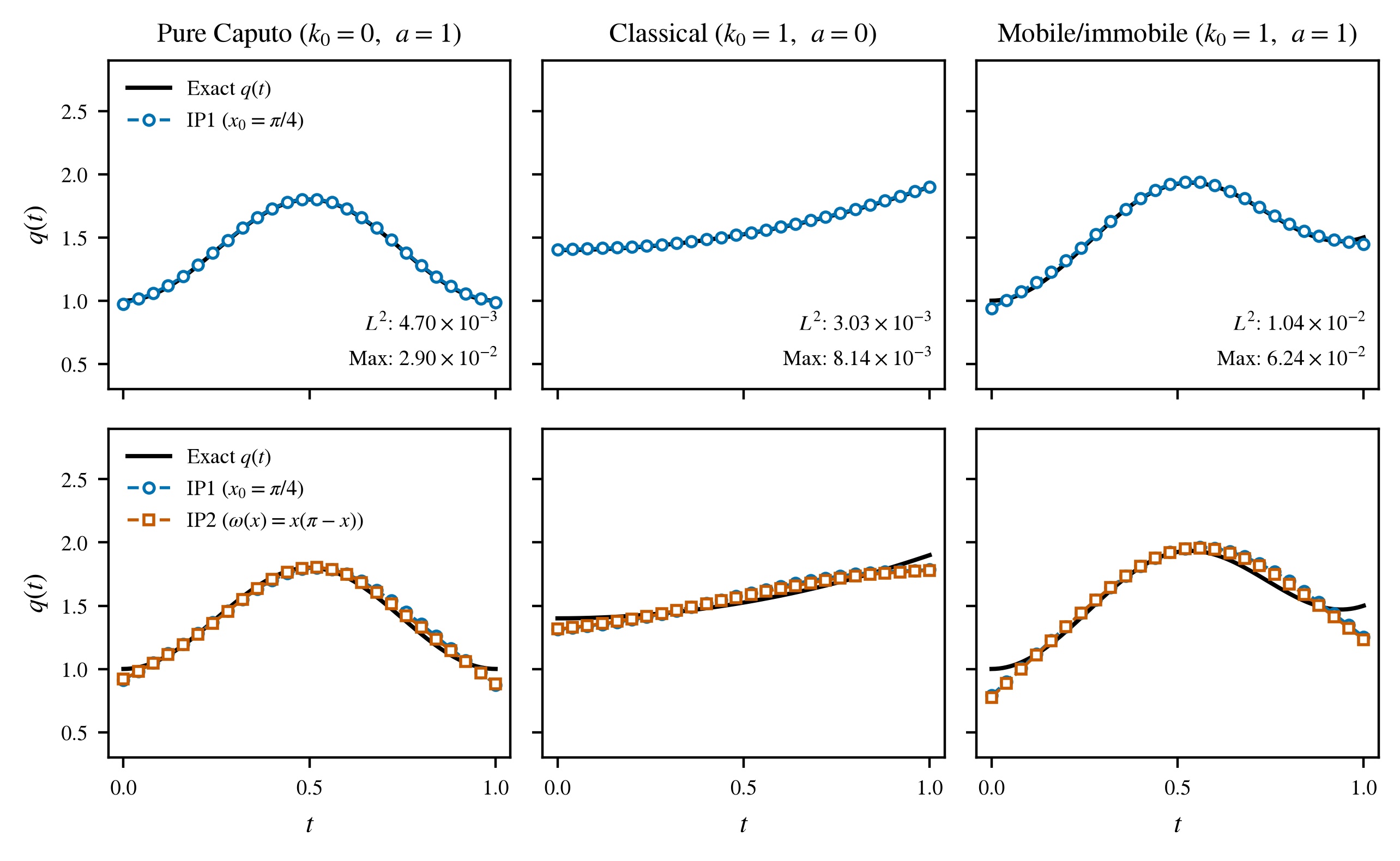}
  \caption{Example~3 (two spatial modes, $\alpha = 0.5$). Top row: $q(t)$ recovered from the exact pointwise data at $x_0 = \pi/4$ with $\lambda = 10^{-7}$. Bottom row: $q(t)$ recovered from the pointwise and the integral data with the same $5\%$ relative noise sequence and $\lambda = 10^{-6}\|h\|_{L^2(0,1)}^2$.}
  \label{fig:ip1_two_mode}
\end{figure}

We use $\alpha = 0.5$, $N_x = 60$, $N_t = 200$ and $K = 25$. For exact data and $\lambda = 10^{-7}$ (Figure~\ref{fig:ip1_two_mode}, top row) the relative $L^2$ (and maximum) errors of $q$ are $4.70\times 10^{-3}$ ($2.90\times 10^{-2}$) for pure Caputo, $3.03\times 10^{-3}$ ($8.14\times 10^{-3}$) for the classical case, and $1.04\times 10^{-2}$ ($6.24\times 10^{-2}$) for mobile/immobile. They are larger than the errors obtained in Example~2 from the integral observation of the same solution.

We then compare the two observations of this solution, $x_0 = \pi/4$ for IP1 and $\omega(x) = x(\pi-x)$ for IP2, under $5\%$ relative uniform noise. In both problems $\lambda = 10^{-6}\,\|h\|_{L^2(0,1)}^2$, so that the balance between misfit and penalty does not depend on the magnitude of the data. Table~\ref{tab:two_mode_noise} reports the relative $L^2$ errors over $100$ independent noise sequences, each used for both observations; one realization is shown in the bottom row of Figure~\ref{fig:ip1_two_mode}. The two observations lead to errors of the same order, and the integral observation is slightly more accurate on average.

\begin{table}[H]
  \centering
  \begin{tabular}{lccc}
    \hline
    Kernel & IP1, $x_0=\pi/4$ & IP2, $\omega(x)=x(\pi-x)$ & IP2 more accurate \\
    \hline
    Pure Caputo ($k_0=0$, $a=1$)     & $0.028 \pm 0.006$ & $0.022 \pm 0.005$ & 100 of 100 \\
    Classical ($k_0=1$, $a=0$)       & $0.022 \pm 0.008$ & $0.019 \pm 0.007$ & 88 of 100 \\
    Mobile/immobile ($k_0=1$, $a=1$) & $0.043 \pm 0.008$ & $0.039 \pm 0.007$ & 92 of 100 \\
    \hline
  \end{tabular}
  \caption{Example~3: relative $L^2$ error of $q$ (mean $\pm$ standard deviation over $100$ noise sequences) under $5\%$ relative noise, $\lambda = 10^{-6}\|h\|_{L^2(0,1)}^2$, $\alpha = 0.5$.}
  \label{tab:two_mode_noise}
\end{table}

\section{Concluding remarks}\label{sec:concl10}
Extending \cite{MaSun2023,FujishiroKian2016,DTR2026}, we have studied the determination of a time-dependent reaction coefficient in the multidimensional generalized subdiffusion equation with the Dirichlet Laplacian from pointwise and integral observations. The approach is based on (a) the representation of the solution through the completely monotone relaxation functions $S$ and $G$, (b) the bound $G\le l$ by the Sonine kernel, and (c) the observation functional $\Psi$ defined by its values on the Dirichlet eigenfunctions, which reduces both problems to one nonlinear Volterra equation. We proved local existence, uniqueness on the whole interval and conditional Lipschitz stability. The integral observation requires much less regularity than the pointwise one ($L^2(\Omega)$ versus $D(A^\gamma)$, $\gamma>1+d/4$), and for $\omega=X_m$ the problem is explicitly solvable.

For $d=1$ we constructed a finite-difference algorithm based on the L1 approximation of $D_t^{(k)}$. The coefficient is recovered by minimizing a Tikhonov functional with a second-order ($H^2$) stabilizer; its exact gradient is computed by a discrete adjoint method at the cost of one forward and one
backward solve, and $q$ is parametrized on a coarse time grid. Both observations are handled by the same algorithm. The numerical experiments for the Caputo derivative, the classical derivative and the mobile/immobile operator illustrate the performance of the method: for exact data the coefficient is
recovered with high accuracy, while for data with 5\% noise the unregularized reconstruction exhibits strong oscillations, which are suppressed by a suitable
choice of the regularization parameter; too large a parameter, however, oversmooths the coefficient. In a test with two spatial modes, where the regularization parameter was scaled with the squared norm of the data and the errors were averaged over $100$ noise sequences, the pointwise and the integral observations gave errors of the same order, the integral observation being slightly more accurate on average. In the present
experiments the regularization parameter was chosen manually, so its automatic selection for these problems deserves further study.



\begin{thebibliography}{99}

\bibitem{AdamsFournier2003}
R.~A. Adams, J.~J.~F. Fournier, \emph{Sobolev Spaces}, 2nd ed., Academic Press, Amsterdam, 2003.

\bibitem{Altybay2025} A.~Altybay, Numerical identification of a time-dependent coefficient in a time-fractional diffusion equation with integral constraints, \emph{Z. Angew. Math. Phys.} \textbf{77}(41) (2026) https://doi.org/10.1007/s00033-025-02653-0


\bibitem{BazhlekovBazhlekova2021}
I.~Bazhlekov, E.~Bazhlekova, Identification of a space-dependent source term in a nonlocal problem for the general time-fractional diffusion equation, \emph{J. Comput. Appl. Math.} \textbf{386} (2021), 113213.

\bibitem{Bazhlekova2018}
E.~Bazhlekova, Estimates for a general fractional relaxation equation and application to an inverse source problem, \emph{Math. Methods Appl. Sci.} \textbf{41} (2018), 9018--9026.

\bibitem{Bazhlekova2021}
E.~Bazhlekova, An inverse source problem for the generalized subdiffusion equation with nonclassical boundary conditions, \emph{Fractal Fract.} \textbf{5} (2021), 63.

\bibitem{BazhlekovaBazhlekov2020}
E.~Bazhlekova, I.~Bazhlekov, Transition from diffusion to wave propagation in fractional Jeffreys-type heat conduction equation, \emph{Fractal Fract.} \textbf{4} (2020), 32.

\bibitem{CannonLinWang1991}
J.~R. Cannon, Y.~Lin, S.~Wang, Determination of a control parameter in a parabolic partial differential equation, \emph{J. Austral. Math. Soc. Ser. B} \textbf{33} (1991), 149--163.

\bibitem{CenShinZhou2024}
S.~Cen, K.~Shin and Z.~Zhou, Determining a time-varying potential in time-fractional diffusion from observation at a single point, \emph{ Numer. Methods Partial Differ. Eq.} \textbf{40} (2024), e23136. https://doi.org/10.1002/num.23136


\bibitem{invheat2026}
D.~K. Durdiev, H.~Turdiev, D.~Durdiev, \texttt{invheat}: An open-source Python package for direct and inverse problems in classical and fractional heat equations, preprint, arXiv:2612.41076 (2026), \url{https://arxiv.org/abs/2612.41076}; software at \url{https://github.com/durdiev15/inverse_pde_solver}.
 

\bibitem{DurdievDurdiev2023}
D.~Durdiev, D.~Durdiev, An inverse problem of finding a time-dependent coefficient in a fractional diffusion equation, \emph{Turkish J. Math.} \textbf{47} (2023), 1437--1452.

\bibitem{DurdievRahmonov2026}
D.~K. Durdiev, A.~A. Rahmonov, A nonlocal problem for the time-fractional diffusion-wave equation, \emph{J. Adv. Anal. Appl.} \textbf{1} (2026), no.~1, 26--53, doi:10.66745/jaaa.v1i1.003.

\bibitem{DTR2026}
D.~K. Durdiev, H.~H. Turdiev, A.~A. Rahmonov, Inverse problem for the abstract diffusion-wave equation with Caputo fractional derivative, \emph{Lobachevskii J. Math.} \textbf{47} (2026), no.~10, 5004--5016, doi:10.1134/S1995080226616863.

\bibitem{DD25} D.~K. Durdiev,  \emph{Inverse Problems for Fractional Diffusion Equations,} Springer, Singapore, 2025

\bibitem{FujishiroKian2016}
K.~Fujishiro, Y.~Kian, Determination of time dependent factors of coefficients in fractional diffusion equations, \emph{Math. Control Relat. Fields} \textbf{6} (2016), no.~2, 251--269, doi:10.3934/mcrf.2016003.

\bibitem{Fujiwara1967}
D.~Fujiwara, Concrete characterization of the domains of fractional powers of some elliptic differential operators of the second order, \emph{Proc. Japan Acad.} \textbf{43} (1967), 82--86.

\bibitem{GripenbergLondenStaffans1990}
G.~Gripenberg, S.-O. Londen, O.~Staffans, \emph{Volterra Integral and Functional Equations}, Cambridge University Press, Cambridge, 1990.

\bibitem{Hanyga2020}
A.~Hanyga, A comment on a controversial issue: a generalized fractional derivative cannot have a regular kernel, \emph{Fract. Calc. Appl. Anal.} \textbf{23} (2020), 211--223, doi:10.1515/fca-2020-0008.

\bibitem{Ivanchov2003}
M.~Ivanchov, \emph{Inverse Problems for Equations of Parabolic Type}, VNTL Publishers, Lviv, 2003.

\bibitem{Janno2020}
J.~Janno, Determination of time-dependent sources and parameters of nonlocal diffusion and wave equations from final data, \emph{Fract. Calc. Appl. Anal.} \textbf{23} (2020), 1678--1701.

\bibitem{JannoKasemetsKinash2022}
J.~Janno, K.~Kasemets, N.~Kinash, Inverse problem to identify a space-dependent diffusivity coefficient in a generalized subdiffusion equation from final data, \emph{Proc. Estonian Acad. Sci.} \textbf{71} (2022), 3--15.

\bibitem{JinRundell2015}
B.~Jin, W.~Rundell, A tutorial on inverse problems for anomalous diffusion processes, \emph{Inverse Problems} \textbf{31} (2015), 035003.

\bibitem{JinShinZhou2023}
B.~Jin, K.~Shin, Z.~Zhou, Numerical recovery of a time-dependent potential in subdiffusion, \emph{Inverse Problems}, \textbf{40}(2) (2024)  025008. https://doi.org/10.1088/1361-6420/ad14a0

\bibitem{KinashJanno2019a}
N.~Kinash, J.~Janno, Inverse problems for a generalized subdiffusion equation with final overdetermination, \emph{Math. Model. Anal.} \textbf{24} (2019), 236--262.

\bibitem{KinashJanno2019b}
N.~Kinash, J.~Janno, An inverse problem for a generalized fractional derivative with an application in reconstruction of time- and space-dependent sources in fractional diffusion and wave equations, \emph{Mathematics} \textbf{7} (2019), 1138.

\bibitem{Kochubei2008}
A.~N. Kochubei, Distributed order calculus and equations of ultraslow diffusion, \emph{J. Math. Anal. Appl.} \textbf{340} (2008), 252--281.

\bibitem{Kochubei2011}
A.~N. Kochubei, General fractional calculus, evolution equations, and renewal processes, \emph{Integral Equations Operator Theory} \textbf{71} (2011), 583--600.

\bibitem{Luchko2011}
Yu.~Luchko, Initial-boundary-value problems for the generalized multi-term time-fractional diffusion equation, \emph{J. Math. Anal. Appl.} \textbf{374} (2011), 538--548.

\bibitem{LuchkoYamamoto2020}
Yu.~Luchko, M.~Yamamoto, The general fractional derivative and related fractional differential equations, \emph{Mathematics} \textbf{8} (2020), 2115.

\bibitem{MaSun2023}
W.~Ma, L.~Sun, Inverse potential problem for a semilinear generalized fractional diffusion equation with spatio-temporal dependent coefficients, \emph{Inverse Problems} \textbf{39} (2023), 015005.


\bibitem{FengYaoZhang2024} X.~Feng, Q.~Yao, Y.~Zhang, Inverse a time-dependent potential problem of a generalized time-fractional super-diffusion equation with a nonlinear source from a nonlocal integral observation, \emph{Commun. Nonlinear Sci. Numer. Simul.} \textbf{138} (2024), 108197, doi:10.1016/j.cnsns.2024.108197.


\bibitem{Prilepko2000}
A.~I. Prilepko, D.~G. Orlovsky, I.~A. Vasin, \emph{Methods for Solving Inverse Problems in Mathematical Physics}, Marcel Dekker, New York, 2000.

\bibitem{Pruss1993}
J.~Pr\"uss, \emph{Evolutionary Integral Equations and Applications}, Birkh\"auser, Basel, 1993.

\bibitem{SabzikarMeerschaertChen2015}
F.~Sabzikar, M.~M. Meerschaert, J.~Chen, Tempered fractional calculus, \emph{J. Comput. Phys.} \textbf{293} (2015), 14--28.

\bibitem{SakamotoYamamoto2011}
K.~Sakamoto, M.~Yamamoto, Initial value/boundary value problems for fractional diffusion-wave equations and applications to some inverse problems, \emph{J. Math. Anal. Appl.} \textbf{382} (2011), 426--447.

\bibitem{SchillingSongVondracek2010}
R.~Schilling, R.~Song, Z.~Vondra\v{c}ek, \emph{Bernstein Functions: Theory and Applications, 2nd ed.}, de Gruyter Studies in Mathematics 37, Walter de Gruyter, Berlin, 2012.

\bibitem{Schumer2003}
R.~Schumer, D.~A. Benson, M.~M. Meerschaert, B.~Baeumer, Fractal mobile/immobile solute transport, \emph{Water Resour. Res.} \textbf{39} (2003), 1296.

\bibitem{LthM1903}
M.~Lerch. Sur un point de la théorie des fonctions génératrices d’Abel. Acta Mathematica, 27, 339–351, (1903).


\bibitem{Toaldo2015}
B.~Toaldo, Convolution-type derivatives, hitting-times of subordinators and time-changed $C_0$-semigroups, \emph{Potential Anal.} \textbf{42} (2015), 115--140.

\bibitem{Thomee2006}
V.~Thom\'ee, \emph{Galerkin Finite Element Methods for Parabolic Problems}, 2nd ed., Springer, Berlin, 2006.

\bibitem{Zh24} Y.~Zhou, \emph{ Fractional Diffusion and Wave Equations: Well-posedness and Inverse
Problems}, Springer, Berlin, 2024.



\end{thebibliography}
\end{document}